\documentclass[12pt,preprint]{aastex}
\usepackage{amsmath}

\newcommand{\bdv}[1]{\mbox{\boldmath$#1$}}

\def\au{{\rm au}} 
 
\def\kms{{\rm km}\,{\rm s}^{-1}}
\def\masyr{{\rm mas}\,{\rm yr}^{-1}}
\def\kpc{{\rm kpc}}
\def\mas{{\rm mas}}
\def\anom{{\rm anom}}

\def\muas{\mu{\rm as}}

\def\pc{{\rm pc}}

\def\max{{\rm max}}
\def\min{{\rm min}}
\def\rel{{\rm rel}}

\def\hel{{\rm hel}}
\def\geo{{\rm geo}}
\def\e{{\rm E}}
\def\bpi{{\bdv\pi}}
\def\bxi{{\bdv\xi}}
\def\bmu{{\bdv\mu}}

\def\bgamma{{\bdv\gamma}}

\def\btheta{{\bdv\theta}}

\def\bv{{\bf v}}
\def\bD{{\bf D}}

\begin{document}
\title{Systematic KMTNet Planetary Anomaly Search. XIV. Complete Sample of 2022 Prime-Field Planets}
\author{\textsc{
Yoon-Hyun Ryu$^{1}$,
Andrew Gould$^{2}$,
Zhixing Li$^{3}$
Andrzej Udalski$^{4}$\\
and\\
Michael D. Albrow$^{5}$, 
Sun-Ju Chung$^{1}$,
Cheongho Han$^{6}$, 
Kyu-Ha Hwang$^{1}$,
Yang Huang$^{7}$,
Youn Kil Jung$^{1,8}$, 
In-Gu Shin$^{3}$, 
Yossi Shvartzvald$^{9}$, 
Jennifer C. Yee$^{10}$, 
Weicheng Zang$^{3}$,
Sang-Mok Cha$^{1,11}$, 
Dong-Jin Kim$^{1}$,
Seung-Lee Kim$^{1}$, 
Chung-Uk Lee$^{1}$, 
Dong-Joo Lee$^{1}$,
Yongseok Lee$^{1,11}$, 
Byeong-Gon Park$^{1}$, 
Richard W. Pogge$^{2,12}$\\
(The KMTNet Collaboration)\\
Przemek Mr{\'o}z$^{4}$
Jan Skowron$^{4}$,
Micha{\l} K. Szyma{\'n}ski$^{4}$,
Rados{\l}aw Poleski$^{4}$,
Igor Soszy\'nski$^{4}$,
Pawe{\l} Pietrukowicz$^{4}$,
Szymon Koz{\l}owski$^{4}$, 
Krzysztof Ulaczyk$^{4,13}$,
Krzysztof A. Rybicki$^{4}$,
Patryk  Iwanek$^{4}$,
Marcin Wrona$^{4,14}$,
Mariusz Gromadzki$^{4}$,
Mateusz J. Mr{\'o}z$^{4}$\\
(The OGLE Collaboration)\\
} }

\affil{$^{1}$Korea Astronomy and Space Science Institute, Daejeon
34055, Republic of Korea}

\affil{$^{2}$Department of Astronomy, Ohio State University, 140 W.
18th Ave., Columbus, OH 43210, USA}

\affil{$^{3}$Department of Astronomy, Westlake University, Hangzhou 310030, Zhejiang Province, China}

\affil{$^{4}$Astronomical Observatory, University of Warsaw, Al.~Ujazdowskie~4, 00-478~Warszawa, Poland}

\affil{$^{5}$University of Canterbury, Department of Physical and Chemical 
Sciences, Private Bag 4800, Christchurch 8020, New Zealand}

\affil{$^{6}$Department of Physics, Chungbuk National University,
Cheongju 28644, Republic of Korea}

\affil{$^{7}$School of Astronomy and Space Sciences, University of Chinese Academy of Sciences, 100049, Beijing, China}

\affil{$^{8}$National University of Science and Technology (UST), Daejeon 34113, Republic of Korea}

\affil{$^{9}$Department of Particle Physics and Astrophysics, 
Weizmann Institute of Science, Rehovot 7610001, Israel}

\affil{$^{10}$ Center for Astrophysics $|$ Harvard \& Smithsonian, 60 Garden
St., Cambridge, MA 02138, USA}

\affil{$^{11}$School of Space Research, Kyung Hee University, Yongin, Kyeonggi 17104, Republic of Korea}

\affil{$^{12}$Center for Cosmology and AstroParticle Physics, Ohio State University, 191 West Woodruff Ave., Columbus, OH 43210, USA}

\affil{$^{13}$Department of Physics, University of Warwick, Gibbet Hill
Road, Coventry, CV4~7AL,~UK}

\affil{$^{14}$Villanova University, Department of Astrophysics and Planetary
Sciences, 800 Lancaster Ave., Villanova, PA 19085, USA}














\begin{abstract}
  We complete the KMTNet AnomalyFinder search for microlensing planets
  among prime-field events from 2022.  We identify and analyze four new
  planetary events, KMT-2022-BLG-0010, KMT-2022-BLG-0997, KMT-2022-BLG-1106,
  and KMT-2022-BLG-1333.  Three of these four posed major challenges to
  analysis, which we thoroughly explore, while a fifth event is very likely
  planetary in nature but could not be decisively characterized due to a
  large data gap near peak.  The immediate goal is to increase the sample
  previously used to measure the planet-host mass-ratio function by a factor
  $\sim 3$ to $\sim 200$ planets from 2016-2023. 
  In addition, we conduct a pilot study on the ensemble
  of 2022 planets to understand the requirements for transforming
  the mass-ratio function to a planet-mass function by measuring
  the host masses via adaptive-optics imaging.  We give tentative
  recommendations, including the elimination of giant-star sources
  from the planet-mass function sample.  We suggest that the resulting
  sample can achieve 80\% to 95\% completeness, and argue that a
  majority of the measurements can be made with Keck,
  though some will require EELT.

\end{abstract}


\section{{Introduction}
\label{sec:intro}}

The Korea Microlensing Telescope Network (KMTNet, \citealt{kmtnet}) is
engaged in a long-term effort to measure the planet mass-ratio function
from the systematic, multi-year, analysis of microlensing events
from its three 1.6m telescopes, each equipped with $2^\circ\times 2^\circ$
cameras, located on three southern continents, CTIO in Chile (KMTC),
SAAO in South Africa (KMTS), and SSO in Australia (KMTA).  \citet{massrat}
presented the first statistical analysis from this effort which gave
indications for two planet populations (solid-dominated and
gas-dominated), based on 63 planets from the 2016--2019 seasons.  These
included all planets with planet/host mass ratios $q<2\times 10^{-4}$,
and planets with higher $q$ from 2018--2019.

The main immediate goal of this project is to complete the analysis
of all planets from the seven-year period 2016--2023 (excluding
the Covid-19 impacted year of 2020), from which we expect to roughly
triple the sample size to $\sim 200$, in order to test and refine
the results from \citet{massrat}.  The 2016-2019 seasons are now
complete, and substantial progress has been made on the 2021 and 2023
seasons.  In this paper we present a complete analysis of the
so-called ``prime fields'' for 2022.  These are planets observed in
one (or more) of the six overlapping fields BLG(01,02,03,41,42,43) which
are each observed at a nominal cadence of $\Gamma=2\,{\rm hr}^{-1}$,
implying a total cadence (from two overlapping fields) of
$\Gamma=4\,{\rm hr}^{-1}$ for most events.

All of the planetary candidates in this sample were identified in AnomalyFinder
\citep{af2,ob191053} searches of KMTNet events that were announced
either by the KMTNet AlertFinder \citep{alertfinder} as the 2022 season
progressed or by KMTNet EventFinder \citep{eventfinder} at the conclusion
of season.

The AnomalyFinder search yielded a total of 28 events with planetary
or possibly-planetary anomalies.  The general goal is to give a
complete analysis of any event with at least one competitive solution
with a ``planetary'' mass ratio, defined as $q<0.03$. To this end, all
events with $q<0.06$ based on pipeline pySIS reductions \citep{albrow09}
(or have an ambiguous analysis), are considered ``possibly planetary'' and
are rereduced using tender-loving care (TLC) pySIS \citep{yang24}.

Of these 28, nine had already been recognized as planetary by eye
and published, including
KMT-2022-BLG-(0874,0475,1480,2681,1787,1790,2076)
\citep{kb220874,kb220475,kb222681,kb221787,kb221790},
KMT-2022-BLG-0440 \citep{kb220440}, and
KMT-2022-BLG-1818 \citep{kb221818}, the last being a two-planet system.
And one other is clear planet that is in the process of publication,
KMT-2022-BLG-1923 (Terry et al., in preparation). Seven of these 28
anomalous events were found to be due 
to stellar binaries, with mass ratios well above the planetary range, i.e.
$q\ge 0.2$, including KMT-2022-BLG-(0734,0971,1063,1501,1655,2501,1303).
In two of the events the anomaly was due to a binary source rather than a
binary lens, KMT-2022-BLG-2342 
and KMT-2022-BLG-1568, while for three others, the apparent anomaly was due to
artifacts that disappeared in the re-reductions,
KMT-2022-BLG-(0738,1686,1695).  Finally, one anomalous event cannot
be explained by microlensing alone: KMT-2022-BLG-0270 is most
likely due to a stellar binary microlensing a variable star.  However,
as we are unable to remove the variable signal, it is difficult to
quantify this conclusion.


This left five anomalous events that are almost certainly planetary in
nature,
KMT-2022-BLG-0010,
KMT-2022-BLG-0997,
KMT-2022-BLG-1106,
KMT-2022-BLG-1333, and
KMT-2022-BLG-1481.

None of these five were previously identified in by-eye searches.  And
all five presented above-average challenges to their analysis, and in several
cases these challenges were extreme, to the extent that in one case,
KMT-2022-BLG-1481, we could not even qualitatively specify the nature of
planet (although we are convinced that it is a planetary event).

We do not believe that the absolute number of difficult cases is unusual
for a given year of prime-field planets.  However, what is more striking
is the concentration of problematic cases: all the events found solely by
AnomalyFinder were challenging.  This contrasts with 2018, the year
of the first systematic prime-field study of AnomalyFinder planets
\citep{2018prime}, in which four low mass-ratio, but otherwise prosaic,
planetary events that were identified only by AnomalyFinder were split
off from the 2018 analog to the present prime-field paper, mainly
to render it  more tractable.  By comparison, today very few
such prosaic planets are missed in by-eye searches, perhaps because
the previous pattern of AnomalyFinder identifications has
facilitated their recognition.






\section{{Observations}
\label{sec:obs}}

KMTNet \citep{kmtnet} observes
from three 1.6m telescopes that are equipped with
$(2^\circ\times 2^\circ)$ cameras at CTIO in Chile (KMTC),
SAAO in South Africa (KMTS), and SSO in Australia (KMTA), mainly
in the $I$ band, with 60 second exposures, but with 9\% of the 
observations in the $V$ band.
The data were initially reduced using pySIS \citep{albrow09}, a form of
difference image analysis (DIA, \citealt{tomaney96,alard98}).
As described in Section~\ref{sec:intro}, all light curves were re-reduced
using the TLC pySIS pipeline of \citet{yang24}, and
we manually examined the images during the anomaly
to rule out image artifacts as a potential explanation for the
light-curve deviations.  The event names, cadences, locations, and
alert dates are given in Table~\ref{tab:names}.

None of the events analyzed in this work were alerted by any other
microlensing team, most notably because OGLE remained shut down
for Covid-19 until early August 2022, i.e., after all five of the
events reported here had peaked.  However, during the investigation
of KMT-2022-BLG-0997, we realized that this event was still 0.5 mag
above baseline at the onset of OGLE observations, so we incorporated
OGLE data for this event to clarify the investigation.
See Section~\ref{sec:anal-kb220997}.  OGLE data were obtained using a
1.4 deg$^2$ camera on the 1.3m Warsaw Telescope at Las Campanas Observatory
in Chile.  The observations were mainly in $I$ band, with a cadence of
approximately $\Gamma=1\,{\rm hr}^{-1}$.

\section{{Light Curve Analysis}
\label{sec:anal}}

{\subsection{{Preamble}
\label{sec:anal-preamble}}

Our approach to analyzing events is identical to that described
in several earlier mass-production papers that report collections
of AnomalyFinder planets and planet candidates.  Here we repeat,
essentially verbatim, the ``preamble'' to the light-curve
analysis of one these papers, \citet{kb210712}, in order to permit
the reader direct access to the relevant formulae and descriptions.

All of the events in this paper can be analyzed to a first approximation
as 1L1S events, which are characterized by
three \citet{pac86} parameters,
$(t_0,u_0,t_\e)$, that is, the time of lens-source closest approach, the impact
parameter (normalized to the Einstein radius, $\theta_\e$), and the
Einstein-radius crossing time
\begin{equation}
t_\e = {\theta_\e\over\mu_\rel};
\qquad
\theta_\e =\sqrt{\kappa M \pi_\rel},
\qquad
\kappa\equiv {4G\over c^2\,\au}\simeq 8.14{\mas\over M_\odot}.
\label{eqn:thetae}
\end{equation}
Here, $M$ is the mass of the lens, $(\pi_\rel,\bmu_\rel)$ are the lens-source
relative parallax and proper motion, $\mu_\rel\equiv |\bmu_\rel|$,
and $n$L$m$S means ``$n$ lenses and $m$ sources''.

A 2L1S model always requires at least three additional parameters
$(s,q,\alpha)$, that is, the separation (normalized to $\theta_\e$)
and mass ratio of the two lens components, as well as the angle between
the line connecting these and the direction of $\bmu_\rel$.  
If there are finite-source effects due to the
source approaching or crossing caustic structures that are
generated by the lens, then
one must also specify $\rho\equiv \theta_*/\theta_\e$, where $\theta_*$
is the angular radius of the source.

For 1L2S models, which can generate featureless bumps that can be mistaken
for 2L1S ``planets'' \citep{gaudi98},  the minimal number of parameters is 6, 
including $(t_{0,1},t_{0,2})$ and $(u_{0,1},u_{0,2})$
for the two times of closest approach and impact parameters, respectively,
$t_\e$ for the Einstein timescale, and $q_F$, that is, the flux ratio
of the two sources in the $I$ band.  In many cases, one or both of the two 
normalized source radii must be specified, $\rho_1=\theta_{*,1}/\theta_\e$ and
$\rho_2=\theta_{*,2}/\theta_\e$.  More complex models involving orbital
motion of the binary-source system may also be needed.

If the microlens parallax effect can be detected (or constrained),
then one should include the microlens parallax vector 
\citep{gould92,gould00,gould04},
\begin{equation}
\bpi_\e = {\pi_\rel\over\theta_\e}\,{\bmu_\rel\over\mu_\rel},
\label{eqn:bpie}
\end{equation}
which is normally expressed in equatorial coordinates
$\bpi_\e=(\pi_{\e,N},\pi_{\e,E})$.  In these cases, one usually must also 
fit, at least initially, for the first derivatives in time of the lens 
angular position, $\bgamma=[(ds/dt)/s,d\alpha/dt]$, because
$\bpi_\e$ and $\bgamma$ can be correlated or even degenerate.
In these cases, we restrict such fits to $\beta<0.8$, where
\citep{eb2k5,ob05071b},
\begin{equation}
\beta\equiv {\kappa M_\odot{\rm yr}^2\over 8\pi^2}{\pi_\e\over\theta_\e}
\gamma^2\biggl({s\over \pi_\e +\pi_S/\theta_\e}\biggr)^3,
\label{eqn:beta}
\end{equation}
and where $\pi_S$ is the source parallax.

In our initial heuristic analyses, we often predict $s^\dagger_\pm$
and $\alpha$ from the morphology of the light curve
\citep{kb190253,kb211391},
\begin{equation}
s^\dagger_\pm = {\sqrt{4 +u_\anom^2}\pm u_\anom\over 2};
\qquad \tan\alpha = {u_0\over \tau_\anom},
\label{eqn:sdagger}
\end{equation}
under the assumption that the anomaly occurs when the source crosses
the binary axis.  Here, $u_\anom = \sqrt{\tau_\anom^2 + u_0^2}$,
$\tau_\anom = (t_\anom - t_0)/t_\e$, $t_\anom$ is the midpoint of the anomaly,
and the ``$\pm$'' refers to major/minor image perturbations.  If there
are two solutions, with normalized separation values $s_\pm$, 
as often occurs (see \citealt{zhang22} for a theoretical discussion of such 
degeneracies), we expect that the empirical quantity $s^\dagger=\sqrt{s_+ s_-}$
(without subscript)
will be approximately equal to the subscripted quantity from 
Equation~(\ref{eqn:sdagger}).

We also note that \citet{kb190253} showed that for minor-image perturbations,
the mass ratio can be estimated by
\begin{equation}
q = \biggl({\Delta t_{\rm dip}\over 4\, t_\e}\biggr)^2
{s\sin^2\alpha\over u_{\rm anom}} 
= \biggl({\Delta t_{\rm dip}\over 4\, t_\e}\biggr)^2
{s\over |u_0|}|\sin^3\alpha| ,
\label{eqn:qeval}
\end{equation}
where $\Delta t_{\rm dip}$ is the full width of the depression in the
light curve relative to the 1L1S model.

Finally we sometimes report the ``source self crossing time'',
$t_* \equiv \rho t_\e$.  We note that this is a derived quantity and is
not fit independently.

{\subsection{{KMT-2022-BLG-0010}\label{sec:anal-kb220010}}}

As seen in Figure~\ref{fig:0010lc}, KMT-2022-BLG-0010 is
characterized by an overall (apparently) flat light curve that is
interrupted by an 8-day double-horned profile, which is normally the
signature of the source entering and leaving a fairly large caustic.
Moreover, the detailed structure of the first ``horn'' shows the classic
form of a caustic entrance at $t=9659.9$.  While the  
caustic exit at $t\simeq 9668.2$ is not resolved by the data, there
is a clear rise in the light curve in the last few data points before
this time and an abrupt drop just after, leaving no doubt that the
exit has taken place.

{\subsubsection{{Heuristic Analysis}\label{sec:heuristic-kb220010}}}

The main conclusion that we can derive from inspection of the light curve is
that the source is heavily blended.  This follows from the fact that the
trough of the intra-caustic region falls to $I_{\rm trough}=17.63$
(at $t\sim 9666$), compared to the baseline  $I_{\rm base}=17.715$, i.e.,
a difference of only $\Delta F = 0.106$ (on an $I=18$ scale).
According to the theorem of \citet{wittmao95}, the minimum magnification
interior to a caustic is $A_\min \geq 3$, implying
$F_s \leq \Delta F/2 = 0.053$ or $I_S \geq 21.2$, which is at least
24 times fainter than the baseline.  Hence, at least 96\% of the baseline
light comes from the blend.  This heavy blending, combined with the fact that
the entire peak region of what would be the 1L1S underlying model lies
in a caustic trough, makes further heuristic analysis very difficult.
Therefore, we proceed to the grid search for 2L1S solutions.

{\subsubsection{{Light-Curve Analysis}\label{sec:static-kb220010}}}

This search yields only one solution, whose parameters are given in the
``Standard'' column of Table~\ref{tab:0010parms}.  This solution has
three parameters that are notable for their extreme values, i.e., the
very long timescale $t_\e=99\,$day, the very short source self-crossing time,
$t_*\equiv \rho t_\e = 22\,$min, and the very faint source flux, $I_S=24.2$.

The first of these would seem to imply that the parallax effect should
be detectable because Earth's orbit deviates substantially from
rectilinear motion during the $2\,t_\e\sim {\rm yr/2}$ that the event
is significantly magnified.  On the other hand, the third extreme
parameter, the faint source flux, implies that such a measurement,
which normally relies on the wings of the light curve, may be extremely
difficult.

We therefore cautiously undertake a parallax analysis.  In the end,
after a systematic investigation, we will conclude that we cannot reliably
probe this higher-order effect, and we will adopt the standard solution
as our ``final result''.  Nevertheless, we give an
overview of the investigation itself, not only for completeness, but also
because it helps give guidance to the interpretation of future late-time
adaptive optics (AO) observations, that could ultimately yield the planet
mass and system distance.  See Section~\ref{sec:adopted-kb220010}.

{\subsubsection{{Parallax Analysis}\label{sec:parallax-kb220010}}}

The last two columns of Table~\ref{tab:0010parms}
give the parameters for the two resulting
parallax solutions, which approximately obey the ``ecliptic degeneracy'',
with (approximately)
$(u_0,\pi_{\e,N},\alpha,d\alpha/dt) \leftrightarrow
-(u_0,\pi_{\e,N},\alpha,d\alpha/dt)$.

The parallax $\pi_\e\sim 3$ is extremely large.  If we scale the result
from Section~\ref{sec:cmd} by the $\sim 1\,$mag brighter source flux
of the parallax models, i.e.,
$\theta_*\rightarrow 0.25\,\muas$ (and thus,
$\theta_\e = \theta_*/\rho\sim 0.7\,\mas$), this would imply a
host mass $M=\theta_\e/\kappa \pi_\e \sim 0.03\,M_\odot$ and a distance,
$D_L=\au/(\theta_\e\pi_\e + \pi_s) \sim 0.45\,\kpc$. These values, in themselves,
are a priori very improbable.  Moreover,  the $\chi^2$ improvement is only
$\Delta\chi^2\sim 25$ for four degrees of freedom (dof).  While this would
be a robust detection under the assumption of Gaussian statistics, it is at
least as plausible that this is the result of truly tiny systematics
operating on an extremely faint $I_s\ga 23$ source that is buried
under a factor $\sim 100$ times brighter blend.

Before proceeding to our further investigation, we note that many of the
2L1S parameters are radically changed from the Standard to the Parallax
solutions.  For example, the timescale, $t_\e$, falls by about a factor two,
while the mass ratio, $q$, rises by a factor two.  The latter is particularly
serious because it is the most important output of the entire analysis and
propagates directly into measurements of the mass-ratio function
(e.g., \citealt{massrat}).  We return to this issue in
Section~~\ref{sec:adopted-kb220010}.
For the moment, we note from Table~\ref{tab:0010parms}, that the
three quantities, $t_q \equiv q t_\e$, $t_* \equiv \rho t_\e$, and
$t_f \equiv f_s t_\e$, which are often invariants in high-magnification
planetary events, vary very little between these three solutions.



{\subsubsection{{Xallarap Analysis}\label{sec:xallarap-kb220010}}}

To enhance (or undermine) confidence in a microlens-parallax result, one often
subjects the light curve to a xallarap analysis, in which the
deviations from the static model are attributed to orbital motion of the
source about an unseen companion, rather than being due to Earth's orbital
motion about the Sun.  In principle, one could allow the full set of
seven Kepler parameters to describe the source orbit, but in practice (given
the quality of the data), one usually restricts consideration to circular
orbits, and we follow that approach here.  Then, compared to a pure-parallax
fit, the xallarap model has three additional parameters, namely the period
$P_\xi$ and the orientation of the source orbital plane, $(\alpha,\delta)_\xi$.
If the light-curve deviations are due to pure parallax, then we expect the
xallarap fit to approximately return Earth's values, namely Earth's period,
$P_\xi=P_\oplus=1\,$yr and the ecliptic coordinates of the event,
$(\alpha,\delta)_\xi=(\lambda,\beta)_{\rm event}=(269.8,-5.3)$
\citep{poindexter05}.  Of course, with three extra degrees of freedom (dof),
one does not expect exact agreement, but rather some small ``improvement''
of the fit, with $\Delta\chi^2\sim {\rm dof} = 3$ (e.g., \citealt{gould03}).

Unfortunately, these expectations are only partially met.
Figure~\ref{fig:0010xal}
shows that the best-fit xallarap period is indeed $P_\xi \sim 1\,$yr.
However, it also shows that there is
$\Delta\chi^2 = \chi^2({\rm parallax})-\chi^2({\rm xallarap})\sim 47$, i.e.,
far larger than the expected value (dof=3), and indeed far larger than
the improvement of the parallax model relative to the static model that is
indicated in Table~\ref{tab:0010parms}, namely
$\Delta\chi^2 = \chi^2({\rm static})-\chi^2({\rm parallax})\sim 25$.

The immediate cause of this large $\Delta\chi^2=47$ improvement is that
the best-fit orbital plane is $(\alpha,\delta)_\xi\sim(225,-9)$, i.e.,
roughly $45^\circ$ from the ecliptic coordinates of the event.

Because of the large $\Delta\chi^2$, these discrepancies cannot be due
to ordinary statistical fluctuations.  The most likely explanations
are either that the source does have a companion (with a roughly 1-year period)
or that there are systematic errors in the data that are better modeled by
xallarap than parallax because the former has more degrees of freedom.

{\subsubsection{{Adopted Model and Ultimate Path Forward}\label{sec:adopted-kb220010}}}

In view of the clear evidence from the xallarap analysis that the parallax
solutions are due either to xallarap or (more likely) to low-level
systematic effects, we adopt the Standard solution from
Table~\ref{tab:0010parms}.

However, the process of this investigation has, in effect, also
raised the question of how secure is the measurement of the mass ratio,
$q=(4.8\pm 0.3)\times 10^{-3}$.  That is, while seemingly very precise,
there is another, equally precise measurement that is twice as large
(parallax, $u_0<0$).  While we have dismissed this solution as probably
due to systematics, the same systematics (if they are indeed present),
must also affect the Standard solution.

Our orientation is first to recommend that in any mass-ratio function
analysis, the error in $q$ should be treated cautiously.

However, we also note that this uncertainty in $q$ can ultimately be
resolved by late-time high-resolution imaging that separately resolves
the host and source, for example with the 39m European Extremely Large
Telescope (EELT), whose MICADO Adaptive Optics imager may achieve
first light circa 2030.  Table~\ref{tab:0010invar}
lists the three ``invariant'' quantities
$t_*\equiv \rho t_\e$, $t_q = q t_\e$, and $t_f\equiv f_s t_\e$ for four
different models,
i.e., the three shown in Table~\ref{tab:0010parms}, plus the xallarap model.
As would be expected from experience with other high-magnification planets,
these quantities do not vary much over this broad range of models, i.e.,
about 5\% for $t_*$, 20\% for $t_q$, and 15\% for $t_f$.
Hence, if future imaging yields the host-source relative proper motion
$\mu_\rel$ (from the observed separation divided by the elapsed time),
it would also
specify the angular radius of the source, $\theta_*=\mu_\rel t_*$, to 5\%
precision.

This means that there would be two paths toward determining $t_\e$, and
therefore $q = t_q/t_\e$.  The first path would be from the direct measurement
of the flux of the source, which will be separately resolved from the lens.
In order to relate this measurement to the ``$f_s$'' (in $t_f\equiv f_s t_\e$),
it would be necessary to infer the $I$ band flux from the infrared
(probably $K$-band) EELT measurement, which would have some uncertainty,
but perhaps less than 0.2 mag.  Then, $t_\e=t_f/f_s$.  The second approach
would be to estimate the source radius from the $\theta_*$ measurement
described in the previous paragraph: $r_* = D_S \theta_*$, where
$D_S$ is an assumed source distance.  Then, the source luminosity can be
estimated from isochrones, and finally this can be converted into a
flux using the same $D_S$ and the measured field extinction.

If both pieces of information are available, they can be combined
and/or used as a cross check.  But note also that even if the source 
has a much brighter companion (so that the source itself can never be
separately resolved and, thus, its $K$-band flux can never be directly
measured), $\mu_\rel$ can still ultimately be measured from the motion of the
companion relative to the host.  Therefore, the angular source radius
can still be determined: $\theta_*=\mu_\rel t_*$, and hence one path
toward a measurement of $q$ remains available.

Note that in 2030, i.e., after an elapsed time of $\Delta t=8\,$yr,
the host-source separation will be
\begin{equation}
  \Delta\theta =\mu_\rel\Delta t = {\theta_*\over t_*}\Delta t=
  31\,\mas\biggl({\theta_*\over 0.16\,\muas}\biggr)
  \biggl({\Delta t \over {\rm 8\,yr}}\biggr),
  \label{eqn:aosep}
\end{equation}
where we have used $t_*=22\,$min.  This is almost three times larger than
the diffraction limited full width at half maximum (FWHM) of EELT in $K$ band.

This exercise shows that while the main goal of late-time imaging
is to measure the host mass and distance, it can in some cases also better
constrain key parameters that are normally extracted from the light curve
alone.

{\subsection{{KMT-2022-BLG-0997}\label{sec:anal-kb220997}}

Figure~\ref{fig:0997lc} shows an otherwise standard 1L1S light curve
with \citet{pac86} parameters $(t_0,u_0,t_\e)=(9734,0.28,156\,{\rm day})$,
superposed by a moderately complex anomaly that lasts $\sim 10$ days,
9688--9698.
The anomaly consists of a broad dip, but with a much shorter
bump that is located at the beginning of dip.  The simplest interpretation is
that the dip is created  by the source crossing behind the central
caustic that is generated by a minor image ($s<1$) planetary perturbation,
but hits one of the two planetary caustics
just before it enters the dip region.
Under this interpretation, $\Delta t_{\rm dip}=10.2\,$day and $t_\anom=9692.9$.

{\subsubsection{{Heuristic Analysis}\label{sec:heuristic-kb220997}}}

These parameters imply $\tau_\anom=-0.285$, $u_\anom=0.385$, and thus
\begin{equation}
\alpha = -44^\circ;
\qquad
s^\dagger_- = 0.823;
\qquad
q = 3.8\times 10^{-4}.
\label{eqn:kb22_0997_heur}
\end{equation}

{\subsubsection{{Static Analysis}\label{sec:static-kb220997}}}

The grid search yields only one solution, whose parameters are shown
in the ``Standard'' column of Table~\ref{tab:0997parms}.  The parameters
$(s,q,\alpha)$ are in good agreement with
Equation~(\ref{eqn:kb22_0997_heur}).  The main issue of concern is
that the very long timescale ($t_\e=156\,$day) almost certainly
implies that the microlens parallax effect should be detectable.  We
therefore add four parameters
($\pi_{\e,N},\pi_{\e,E},ds/dt,d\alpha/dt$) and redo the fits.

{\subsubsection{{Parallax (PO) Analysis}\label{sec:parallax-kb220997}}}

The results are shown in Table~\ref{tab:0997parms},
with the parallax measurement illustrated
in Figure~\ref{fig:0997par}.  As is almost always the case, there
are two solutions that obey $(u_0,\alpha)\leftrightarrow -(u_0,\alpha)$.
Note that the parallax effect is very strongly detected at $\Delta\chi^2=190$
for four additional degrees of freedom (dof).

Although the strong parallax signal is expected, as a matter of due diligence
we test for xallarap, just as we did in the case of KMT-2022-BLG-0010, and
for the same reason: parallax can be either mimicked or corrupted by
xallarap.

{\subsubsection{{Xallarap (XO) Analysis}\label{sec:xallarap-kb220997}}}

Therefore, we next set the parallax parameters to zero, and
fit for a pure xallarap signal (but also including the two lens orbital-motion
parameters).  Assuming a circular orbit, this adds
seven parameters to the standard 2L1S fit.  If the light-curve distortions
that were modeled as parallax in Section~\ref{sec:parallax-kb220997} were
in fact due to parallax, we would expect that the best fit xallarap period
would be consistent with $P=1\,$yr and orbital plane would be consistent
with the ecliptic coordinates of the event.

However, the results shown in Figure~\ref{fig:0997xal} do not conform to
this expectation. Figure~\ref{fig:0997xal} 
shows that the best fit period is $P=1.4\,$yr,
while the value of $\chi^2(P=1.4\,{\rm yr})\simeq 33100$ represents
a $\Delta\chi^2\sim 165$ relative to the parallax model from
Table~\ref{tab:0997parms}.  Clearly, the xallarap effects are at least
as strong as the parallax effect.  Nevertheless, the very long timescale of
the event implies that the parallax effect may be strong enough to be detected,
even in the presence of xallarap.

{\subsubsection{{Parallax + Xallarap (XPO) Analysis}\label{sec:xpo-kb220997}}}

Therefore, we attempt to fit simultaneously for parallax and xallarap by adding
11 parameters to the standard 2L1S model, namely the two parallax parameters,
$\bpi_\e$, the two linearized orbital-motion parameters, $\bgamma$, as well
as the seven xallarap parameters for a full elliptical orbit,
$(\bxi,P,\alpha_s,\delta_s,\epsilon_s,\phi_s)$.
The results are shown in Table~\ref{tab:0997xal}.

From a purely mathematical point of view,
the solutions in Table~\ref{tab:0997xal}
look reasonable.  For example, the joint parallax-xallarap fit has substantially
lower $\chi^2$ than either parallax-only or xallarap-only.
However, the mass implied for the source companion is somewhat unsettling.

This mass can be approximately estimated
by using Kepler's Third Law and Newton's Third Law, and by approximating
the source orbit as circular (given the very low values of $\epsilon_S$
for both solutions).  That is,
$[M_S(1+q_c)/M_\odot](P/{\rm yr})^2=[\hat r_\e |\bxi|(1+q_c^{-1})/\au]^3$
where $M_S$ is the source mass, $\hat r_\e = D_S\theta_\e = D_S\theta_*/\rho$
is the Einstein radius
projected on the source plane, and $q_c$ is the ratio of the companion
mass to the source mass.  This yields,
\begin{equation}
  {q_c^3\over(1+q_c)^2} = X \equiv
  \biggl({M_S\over M_\odot}\biggr)^{-1}
  \biggl({P\over {\rm  yr}}\biggr)^{-2}
  \biggl[{\theta_*/\rho\over \pi_S} |\bxi|\biggr]^{3}
  \label{eqn:qceval}
\end{equation}

First we note that for the two XPO solutions,
 $\theta_{*,+}=0.820\,\muas$ and $\theta_{*,-}=0.707\,\muas$
(because these models have slightly different $I_S$
values from the fiducial one adopted in Section~\ref{sec:cmd}). 
Then, adopting $\pi_S=125\,\muas$
and using
$(1000\rho,P/{\rm yr},|\bxi|)_+ =(1.643,2.114,1.100)$ and
$(1000\rho,P/{\rm yr},|\bxi|)_- =(1.681,1.292,1.165)$ for the two
solutions given in Table~\ref{tab:0997xal}, we evaluate,
\begin{equation}
  X_+ = 19.0\biggl({M_S\over M_\odot}\biggr)^{-1}
  ;\qquad
  X_- = 36.1\biggl({M_S\over M_\odot}\biggr)^{-1}.
  \label{eqn:xeval}
\end{equation}

Because Equation~(\ref{eqn:qceval}) is a cubic equation, it can in principle
be solved in closed form.  However, in the limit $X\gg 1$, the solution tends
toward $q_c \rightarrow X + 2$, i.e.,
\begin{equation}
  M_{c,+} \rightarrow 19\,M_\odot + 2\,M_S;
  \quad
  M_{c,-} \rightarrow 36\,M_\odot + 2\,M_S.
  \label{eqn:qceval2}
\end{equation}
That is, in either case, the companion is a black hole (BH).
This is worrisome because
the frequency of BH companions to solar-mass stars with similar orbits,
in the solar neighborhood, as derived from the examples of Gaia BH1 and
Gaia BH2 \citep{bh1,bh2} is $\sim {\cal O}(10^{-6})$.  By contrast,
xallarap has been investigated to the level required to detect a BH in
only a few dozen events.  In principle, we could be extremely lucky, or
BHs could be far more common in the Galactic bulge than they are locally.
However, it is also possible that minor systematics are generating the illusion
of a BH.

We therefore carry out a standard test to search for systematic effects,
namely we construct cumulative distributions functions for
$\Delta\chi^2 = \chi^2({\rm PO}) - \chi^2({\rm XPO})$, i.e., the improvement
obtained by adding xallarap to the parallax-plus-orbital-motion fit.
See Figure~\ref{fig:0997poxpo}.  The figure shows that, qualitatively,
and even semi-quantitatively, the different observatories all contribute
to $\Delta\chi^2$ with the same pattern.  However, KMTC42 contributes at
a level roughly five times larger than the other KMTNet light curves, i.e.,
by roughly the sum of their individual contributions.  Review of
the TLC reduction notes shows that KMTC42 (as well as KMTS42) may have
been affected by a weak bleed.  While not a ``smoking gun'' (because KMTS42
does not share KMTC42's ``enhanced'' sensitivity), this does increase
the sense of concern.

{\subsubsection{{Parallax + Slope (SPO) Analysis}\label{sec:slope-kb220997}}}

We therefore employ another test for systematics: we introduce
a linear term in the baseline flux, i.e.,
$F_i(t) = A(t)f_{s,i} + f_{b,i} + df/dt_{b,i}(t-t_0)$.
The physical motivation is that the proper motion of a nearby star
can bring it gradually into the aperture of the source.  And the
slope can differ for each observatory based on differences in typical
seeing and other effects.  Thus, there are 11 additional parameters relative
to a Standard 2L1S model, i.e., two for parallax, two for orbital motion,
and seven for the individual-observatory slopes.

The fit parameters are shown in Table~\ref{tab:0997spo}, and the corresponding
$\Delta\chi^2=\chi^2({\rm PO}) - \chi^2({\rm SPO})$ is shown in
Figure~\ref{fig:0997pospo}.  We find  that the slope + parallax + orbit (SPO)
analysis qualitatively agrees with the PO analysis in terms of basic
parameters, while reducing $\chi^2$ by a similar amount to the XO analysis
(actually $\Delta\chi^2=25$ lower).  For example, the PO ($u_0>0$)
and both SPO solutions have $t_\e\sim 100\,$day, $\rho\sim 1.1\times 10^{-3}$,
$\log q\sim -3.4$, and $I_S=19.5$.  Figure~\ref{fig:0997pospo} shows that the
contributions to the [PO$-$SPO] improvement is relatively coherent among
observatories.  The major point of concern here is that
Table~\ref{tab:0997spo} shows that OGLE has a positive slope, while all
six of the KMTNet observatory/field combinations have negative slopes.
However, in light of the fact that the OGLE data start being taken two
months after peak, it is hard to give this fact concrete interpretation.

Finally, because we have not identified a physical origin for the slope
interpretation, it must be regarded as an ad hoc solution to the
inconsistencies revealed by the comparison between the PO and XPO solutions.

{\subsubsection{{Final Recommendation}\label{sec:rec-kb220997}}}

Finally, we adopt the SPO $(u_0<0)$ solution.  It has 
$\Delta\chi^2=-34$ compared to the SPO $(u_0>0)$ solution and also
has substantially better $\chi^2$ than any of the PO or XPO solutions.
Moreover, the xallarap tests show that the PO solutions are impacted
by systematics, while the XPO solutions predict massive BH companions
to the source that are ``unexpected'' at the level of $p\sim 10^{-5}$.

A significant concern is that we have not identified the physical origin
of the long term slope in the apparent source flux.  Nevertheless, this
solution can ultimately be tested by late-time imaging, which would
directly yield the $\bmu_{\rel,\hel}$, i.e. the vector heliocentric
lens-source relative proper motion.  The model predicts
$\theta_\e=0.75\pm 0.08\,\mas$, $\pi_\e=0.22\pm 0.02$, so
$M\sim 0.4\,M_\odot$, $D_L\sim 3.5\,\kpc$, and $\mu_{\rel,\rm geo}=3\,\masyr$
in the northwest direction.  Thus, $K_{L,0}\sim 19.1$, implying a
source/lens flux ratio of $(f_S/f_L)_K\sim 6$.
Hence, it is plausible that such a measurement could be made at first light
for EELT, when the source-lens separation will be $\Delta\theta\sim 25\,\mas$,
i.e., 1.8 FWHM.




{\subsection{{KMT-2022-BLG-1106}\label{sec:anal-kb221106}}}

As seen in Figure~\ref{fig:1106lc}, KMT-2022-BLG-1106 is basically a
1L1S ($t_0=9737.2$, $u_0=0.005$, $t_\e=27\,$day) light curve that is
sharply interrupted by a sudden drop in flux by almost a factor 2
(during which it still retains the form of the overall post-peak
decline), and which is bracketed by two classic caustic crossings,
i.e., first an exit and then an entrance.  This form is the signature
of the source passing ``behind'' (opposite the planet) a central
caustic, where the two images of the underlying 1L1S geometry are
nearly equally magnified, but where one of them (i.e., the ``minor
image'') is almost completely annihilated by a planet that lies projected
on that minor image.  Such regions
are flanked by a pair of planetary caustics, which accounts for the
fact that the caustic exit precedes the caustic entrance.

{\subsubsection{{Heuristic Analysis}\label{sec:heuristic-kb221106}}}

Applying our standard approach, we note that
$\Delta t_{\rm dip}=0.23\,$day and $t_\anom=9737.5$.
These parameters imply $\tau_\anom=+0.011$, $u_\anom=0.0122$, and thus
\begin{equation}
\alpha = 204^\circ;
\qquad
s^\dagger_- = 0.994;
\qquad
q = 6\times 10^{-5}.
\label{eqn:kb22_1106_heur}
\end{equation}

{\subsubsection{{Light-Curve Analysis}\label{sec:static-kb221106}}}

The grid search returns only one solution, whose parameters are shown
in Table~\ref{tab:1106parms} and whose geometry is illustrated in
Figure~\ref{fig:1106lc}.  The value of $\alpha$ is in excellent
agreement with the heuristic prediction.  The value of $s$ is slightly
below the predicted $s^\dagger$ and therefore could be labeled
``$s_-$'', in which case, according to
Section~\ref{sec:anal-preamble}, one might expect another solution
with $s_+ = (s^\dagger)^2/s_-=1.009$.  In fact, in the initial grid
searches there is a $\chi^2$ minimum near this value, but the refined
fit fails to yield a good match to the data.  The fundamental reason,
as pointed out by \citet{zhang22}, is that the caustic-geometry
symmetry leading to the $s_\pm$ degeneracy is broken for acute
trajectories, i.e., those that are far from $\alpha=\pm 90^\circ$.
This acute trajectory also accounts for the modest ``failure'' of the
mass-ratio prediction: the actual value of $q$ is 1.4 times the prediction.
The $s_-$ trajectory always passes closer to the host position than
the two triangular caustics, whose separation (analytically given by
\citealt{han06}) is the mathematical basis of
Equation~(\ref{eqn:qeval}).  And, as can be seen from
Figure~\ref{fig:1106lc}, this generally underestimates the duration of
the ``dip'' (and overestimates it for $s_+$), which enters
Equation~(\ref{eqn:qeval}) quadratically.  However, in the present
case, the acute trajectory heightens this effect.

The mass ratio $q=8.4\times 10^{-5}$ is near the first (super-Earth/ice-giant)
bump in the mass-ratio function found by \citet{massrat}.  Despite its
low value, $t_*$ is measured to a precision of just 5\%,
$t_*\equiv \rho t_\e = 23.2\pm 1.3\,$min.  This is partly due to the
high total cadence ($\Gamma= 6.7\,{\rm hr}^{-1}$) of the KMTS observations
from three fields, partly to the fact that both caustics
were well-observed, and partly to the fact that the acute trajectory extended
the caustic-crossing time by a factor $|\csc\alpha|\sim 2.4$.

Anticipating the result from Section~\ref{sec:cmd},
$\theta_*\simeq 0.30\,\muas$, which implies
$\mu_\rel=\theta_*/t_*=6.8\,\masyr$ and $\theta_\e=\mu_\rel t_\e = 0.5\,\mas$.
These are rather typical values, which will help constrain the Bayesian analysis
in Section~\ref{sec:phys}, but do not by themselves specify either the mass
or the distance.

{\subsubsection{{Parallax Analysis}\label{sec:parallax-kb221106}}}

However, an unusual feature of the light curve led us to hope that the microlens
parallax $\bpi_\e$ might be measurable in spite of the relatively short
timescale, $t_\e\sim 27\,$day, and the extreme faintness of the source, which
makes it difficult to probe the wings of the light curve where the parallax
effects are most pronounced.  If this had been possible, then the lens mass and
distance would have been measurable.
Even though this effort proved to be a failure, we report on it because the
method could possibly be applied in other cases.

As pointed out by \citet{gmb94}, even events with relatively short Einstein
timescales can yield one-dimensional (1-D) parallax ``measurements'', with the
short axis of the parallax contours being aligned to Earth's instantaneous
acceleration at the peak of the event.  See Figure~3 of \citet{mb03037}
and Figure~4 of \citet{ob03175} for early examples of this effect.
Usually, little note is taken because 1-D parallax measurements do not
by themselves constrain $\pi_\e$ and so do not yield mass or distance
measurements.

However, \citet{gould99} advocated combining such 1-D annual-parallax
measurements with 1-D parallax information from another effect, in
his case Earth-satellite observations.  The idea was that the two 1-D
contours would intersect in a small region, leading to an unambiguous
measurement of $\bpi_\e$.  This approach was directly realized by \citet{smc001}
and subsequently in the rather unexpected incarnations of very late-time
satellite observations (e.g., Figure~2 of \citealt{kojima1c}).
\citet{ob03175} advocated yet another combination: 1-D annual parallax
with 1-D proper motion measurements from late-time high-resolution
imaging, which was then systematically investigated by \citet{gould14}.

Here we attempt a new version of these approaches: combining 1-D annual
parallax with 1-D terrestrial parallax measurements.  Terrestrial
parallax measurements, based on contemporaneous observations from two
Earth-bound observatories \citep{holz96}, are difficult and rare
\citep{ob07224,ob08279,gould13}, fundamentally because the short
inter-observatory baseline, $|\bD_\perp|\sim R_\oplus$, implies that
the event must evolve extremely rapidly to yield a detectable
photometric difference between the observers.  For example, if the
projected velocity, $\tilde \bv\equiv \bpi_\e(\au/\pi_\e^2)/t_\e$,
is perfectly aligned with $\bD_\perp$, and the event is evolving
at $dI/dt$, then the magnitude difference will be
\begin{equation}
  \Delta I = {D_\perp\over \tilde v}{dI\over dt}=
0.009\biggl({D_\perp\over R_\oplus}\biggr)
\biggl({dI/dt\over 1\,{\rm mag/hr}}\biggr)
\biggl({\tilde v\over 200\,\kms}\biggr)^{-1},
  \label{eqn:dI}
\end{equation}
which is of order or less than typical photometric errors.  In principle,
one could arrange to make a large number of measurements and/or use
especially precise instruments, but in practice, these opportunities
arise without warning.  For this reason, \citet{gould97} advocated
extreme magnification events, $A_\max\gg 1$, for which (near, but not at,
maximum)
$dI/dt \simeq A/t_\e \simeq 2\,{\rm mag/hr}(A/1000)/(t_\e/20\,{\rm d})$.

However, soon after, \citet{graff02} recognized that caustic crossings also
generically give rise to extremely rapid flux variations, which can be of
order $dI/dt \sim \sin\psi/(\rho t_\e) = \sin\psi/t_*$, where $\psi$ is the
angle between the source trajectory and the normal to the caustic.
They also realized that, barring special circumstances, parallactic-view
observations of caustic crossings would yield only 1-D parallax measurements.
This is because the magnification pattern is essentially invariant under small
translations that are parallel to the caustic.  Hence, one effectively measures
only the component of $\tilde\bv$ that is normal to the caustic.
In their case, they advocated making parallactic-view measurements of
two successive caustic crossings, e.g, entrance and exit, for which the
orientation of the caustic ``walls'' (and hence the measured component of
$\tilde \bv$) would be different.  Therefore, given that maintaining terrestrial
parallax conditions for such long intervals is essentially impossible, they
advocated using a satellite for the parallactic view.

In the case of KMT-2022-BLG-1106, we saw the potential to combine a 1-D
annual parallax measurement \citep{gmb94}
with a 1-D parallactic-view caustic-crossing measurement, as originally
advocated by \citet{graff02}, but based on terrestrial parallax
rather than satellite parallax.  This possibility arose because the
caustic entrance at $t\sim 9737.6$ was observable from both South Africa
(blue points) and Chile (red points), both of which were observing at
high cadence.  Unfortunately, due to adverse weather conditions KMTC
yielded only one viable observation. As can be seen from the residuals panel
of Figure~\ref{fig:1106lc}, this point also has a relatively large error bar.
Hence, this novel parallax measurement proved impossible.


{\subsection{{KMT-2022-BLG-1333}\label{sec:anal-kb221333}}}

The analysis of KMT-2022-BLG-1333 (see Figure~\ref{fig:1333lc})
is broadly similar to that of KMT-2022-BLG-0997.
In particular, the form of the anomaly is the same:
a broad dip that is initiated by a well-localized bump.  This leads to
a similar conjecture for its cause: the dip is generated by the source
crossing the de-magnified region
behind the central caustic that is generated by a minor image
($s<1$) planetary perturbation, while the bump is caused by the source
intersecting one of the two planetary caustics just before it enters
the demagnified region.  The underlying 1L1S light curve
has parameters $(t_0,u_0,t_\e)=(9755.4,0.55,22.6\,{\rm day})$,
while the dip is characterized by
$\Delta t_{\rm dip}=5.0\,$day and $t_\anom=9765.5$.
%




{\subsubsection{{Heuristic Analysis}\label{sec:heuristic-kb221333}}}

These parameters imply $\tau_\anom=0.45$, $u_\anom=0.71$, and thus
\begin{equation}
\alpha = 231^\circ;
\qquad
s^\dagger_- = 0.71;
\qquad
q = 1.8\times 10^{-3}.
\label{eqn:kb22_1333_heur}
\end{equation}

{\subsubsection{{Light-Curve Analysis}\label{sec:static-kb221333}}}

The two best-fit models are illustrated in Figure~\ref{fig:1333lc},
and their parameters are given in Table~\ref{tab:1333parms}.
These are in
qualitative agreement with Equation~(\ref{eqn:kb22_1333_heur}),
especially given the difficulty of estimating $\Delta t_{\rm dip}$
and $t_\anom$ by eye in the presence of the bump.
Nevertheless, Table~\ref{tab:1333parms} gives rise to several concerns that
require further investigation.

The most important concern is that both solutions imply
relatively small Einstein radii $\theta_\e=\theta_*/\rho$ and
lens-source relative proper motions $\mu_\rel=\theta_\e/t_\e$.
Here $\theta_*$ is the angular radius of the source, which
we estimate in Section~\ref{sec:cmd} to be
$\theta_* \simeq 1.15\times 10^{(19.58-I_S)/5}\muas$, that is,
$1.15\,\muas$ and $0.89\,\muas$, respectively.  These imply
$(\theta_\e,\mu_\rel)_A\simeq(33\,\muas,0.54\,\masyr)$ and
$(\theta_\e,\mu_\rel)_B\simeq(100\,\muas,1.30\,\masyr)$, respectively.
On the other hand, an incorrect (that is, high) measurement of $\rho$
would naturally produce both effects simultaneously.

We focus first on Local A, which is both more extreme and
has a substantially better fit, $\Delta\chi^2=11.2$.  If the
host is a star, $M\geq 0.08$, then this would require
$\pi_\rel=\theta_\e^2/\kappa M<1.67\,\muas$, or
$D_{LS}\equiv D_S-D_L \simeq (D_S^2/\au)\pi_\rel<115\,\pc$, which
is possible but unlikely.  Similarly, the fraction of
microlensing events with proper motions less than the low value
of $\mu_\rel=0.54\,\masyr$ is
$p=(\mu_\rel/\sigma)^3/6\sqrt{\pi}\rightarrow 5.5\times 10^{-4}$, where
$\sigma\sim 3\,\masyr$ is the 1-dimensional proper-motion dispersion of
Galactic-bulge stars.  However, \citet{gould22} showed empirically that
for the subsample of events that have detectable planets and measurable
$\mu_\rel$, the probability is
substantially higher, $p=(\mu_\rel/\sigma)^2/4\rightarrow 8\times 10^{-3}$,
but this is still very low.  Of course, improbable things do happen,
but here we have two improbable things with completely independent
physical causes: low $\theta_\e=\sqrt{\kappa M\pi_\rel}$ would be caused
by low mass and/or low $D_{LS}$, while low $\mu_\rel$ would have a
purely kinematic origin.

The case of Local B shows the same issues, although substantially less
severe.  For example, the kinematic probability inferred from the
\citet{gould22} result would be 5\%.
But again, if not for the question of improbable parameters, we would have
regarded Local A as ``highly preferred''.

This leads us to consider other possible solutions from the grid search.
The lowest-$\chi^2$ solution that is not shown in Table~\ref{tab:1333parms}
is Local C,
with $(s,q)\sim (1.36,0.0027)$.  Being a major-image anomaly, it gives
a good fit to the short ``bump'', but completely fails to reproduce the
long ``dip'' and consequently has a worse fit by $\Delta\chi^2>300$.
Moreover, it has similar $\theta_\e$ and $\mu_\rel$ to Local A.
The next best is Local D, which has a resonant topology, also fails
to reproduce the dip, and has values of $\theta_\e$ and $\mu_\rel$ that
are intermediate between Locals A and B.  We conclude that the
true geometry is approximately given by either Local A or B.

We therefore explore the possibility that one of these two geometries
might be modified by a lower value of $\rho$.  Figure~\ref{fig:1333rho},
shows scatter plots from the Markov chain Monte Carlo (MCMC) in the
$\Delta\chi^2$ versus $\rho$ plane.  For Local A, a substantially
lower $\rho$ can be achieved only at a very high $\Delta\chi^2$ cost.
By contrast, for Local B, even $\rho=0$ requires only $\Delta\chi^2=4$,
that is, less than half the amount by which Local B is already disfavored.

We conclude that we cannot make a strong case for either of these
solutions over the other.  Fortunately, from the standpoint of
making a mass-ratio function measurement (the immediate driver for
the present work), the impact of this ambiguity is small:  from
Table~\ref{tab:1333parms}, the difference between the two solutions is small
$\Delta\log q = 0.08\pm 0.08$, $\Delta\log s = 0.06\pm 0.01$.
At a later stage, one may hope to measure the planet mass function,
but before this can be done, the mass of the host must be measured
by resolving the lens and source via late-time high-resolution
imaging.  But by this very process, one will also measure $\mu_\rel$
(and very plausibly $I_S$), and so very likely one will be able
to both distinguish between the two classes of solutions and
further refine the parameter measurements.

{\subsection{{KMT-2022-BLG-1481}\label{sec:anal-kb221481}}}

Figure~\ref{fig:1481lc} shows what at first sight appears to be a
partially covered high-magnification 1L1S event.
In particular, despite dense coverage on the rising side, there are only a
handful of data points (all from KMTA) on the falling side.
(As the reader may have noted, these points are ``missing'' from the Figure.
See below for the explanation).  There were
actually many more KMTA observations during this time interval, but these
were nearly all drastically impacted by scattered light and could not
be recovered.  The last two KMTC points on the night of the peak
may constitute a ``rising feature'', but if so they are without major
statistical significance.  Overall, it is therefore not surprising that
by-eye inspections failed to notice KMT-2022-BLG-1481 as a potentially
planetary event.

It was, however, so identified by the AnomalyFinder search, which then
prompted our systematic investigation.  This investigation led us to
consider several classes of solutions, which included planets
spanning a range of Jovian and super-Jovian mass ratios,
$-3.6\la \log q \la -2.6$.

Here we document the various models and describe how we attempted to
decide among them.  Our ultimate failure to clearly distinguish among
these radically different solutions will lead us to suggest that
this event should not be included in statistical samples.

As usual, we began with 2L1S models.  There are three classes of such
models, which we dub ``Wide'', ``Close A'' and ``Close B'', whose
geometries are presented in Figure~\ref{fig:1481lc}. As shown in
Table~\ref{tab:1481parms}, Close B has by far the best $\chi^2$,
with $\Delta\chi^2\geq 166$ relative to the other two solutions, which
have roughly equal $\chi^2$ to each other.  The reason for this
superiority is clear from the first three geometry insets\footnote{For the
``2L1S (Wide)'' model, one should consider only the magenta trajectory in
the third inset and the corresponding magenta light curve in the main panel.}
in Figure~\ref{fig:1481lc}:  all three explain
the main peak of the light curve by an interaction of the source with a
central caustic, but only Close B attempts to fit the low-amplitude
bump at $t\sim 9806$.  It can do so because, in this model, the source
passes close to one of the two outlying (``planetary'') caustics that
are features of close solutions.  However, from Figure~\ref{fig:1481base}, it
is clear that Close B actually does a very poor job of fitting this feature.
Indeed, it would be fairer to say that Close B ``exploits'' the presence
of this feature, rather than actually fits it.

Before proceeding, we note
that none of the models can fit the two-point apparent rise in the KMTC
data at the end of the night of the peak. While these two points
have low statistical significance, inspection of the images reveals
no reason to actually reject them.  We also note that we could not display the
surviving post-peak KMTA data (five points) at $9770.17\la t\la 9770.20$,
because their flux normalization (i.e.,
determination of $f_S$) was model-dependent, so the several models could not be
shown simultaneously against the same data points.  The reason for this is 
clear from the top panel of Figure~\ref{fig:1481lc}: there are no significantly
magnified KMTA points on the rising side of the light curve.  Hence,
using the standard approach of normalizing different data sets by fitting
them to a common model, the KMTA
normalization could only be set by this group of points near $t\sim 9770.185$.
This is a far deeper problem than a cosmetic issue of ``incomplete display'':
it means that the five data points would have no discriminatory power
between models.

The main shortcoming of all these models is that they fail to
adequately account for the low-amplitude bump at $t\sim 9806$, i.e., $\sim 36$
days after the main peak.  This feature is dominated by KMTC data, but it is
also supported (albeit somewhat more weakly) by KMTS data.
See Figure~\ref{fig:1481base}, which shows the KMTC and KMTA data, binned by
day, together with curves representing various models.
Such isolated
bumps can, in general, be accommodated either by augmenting the original 2L1S
model with an additional source (2L2S) or an additional lens (3L1S).
We explore these in turn.

Therefore, we investigated other classes of models. First, we considered
2L2S models, whose parameters are shown Table~\ref{tab:14812L2S}.

Next, we considered 3L1S models, which are likewise expected to easily
accommodate an otherwise ``extraneous'' bump.  The parameters for the
best fit among these models are given in Table~\ref{tab:14813L1S}, and
this model is shown in as a gold curve in
Figure~\ref{fig:1481lc}.  To the eye, the 3L1S model fits the
``extraneous bump'' about as well as the 2L2S model, and in contrast
to 2L2S, it also fits the post-peak KMTC rise.  Nevertheless, the
slight differences between these models over the whole of the light
curve evidently disfavor 3L1S enough to be overall $\Delta\chi^2=164$
worse than 2L2S.

As shown in Figure~\ref{fig:1481lc}, the best fit 2L2S and 3L1S models
differ dramatically during the data gap
caused by the corruption of KMTA data, including a roughly 1~magnitude
difference near the five ``surviving'' points (not shown) at $t\sim 9770.185$.
And, while we do not show the others to avoid clutter, the
various 2L2S models shown
in Table~\ref{tab:14812L2S} are each distinguished from one another by
differences of at least several tenths of a magnitude.  Hence, we attempted
to normalize the KMTA data by the method of photometric alignment using
neighboring field stars. In the papers that pioneered this technique
\citep{mb07192c,mb11293}, there was an additional complication that the
aligned dataset was in a different passband from the primary dataset.  We
do not face that difficulty here, but we do have to account for the fact that
among the five points, two are from one field pointing, KMTA03, and the other
three are from a different pointing, KMTA43,
and these can (and do) have different
zero points by several tenths of a magnitude.  This issue does not pose
a problem of principle, but as a practical matter, we find that each
(very small) data set spans a range of $\sim 0.9\,$mag.  The most likely
explanation is that, although the scattered light was not severe enough
to obviously blemish the images to the extent of forcing their removal,
it still corrupted them significantly.  And because each data set is extremely
small, there is no way to find patterns that might indicate which data points
are ``right'' and which are ``wrong.''  Hence, we were unable to apply this
approach.

In summary, the main planetary anomaly, which occurs near
the peak of this high-magnification event, lacks distinguishing light-curve
features, such as a clear caustic crossing, or even an isolated bump or dip,
as occurs for the overwhelming majority of high-magnification planetary
events.  None of the simplest (2L1S) models are consistent with the
smooth bump that occurs $\sim 36\,$day after the peak.  The 2L2S and 3L1S
models that would take account of this late-time bump differ radically
in their predictions for the post-peak light curve, but there is a data gap
due to a scattered light problem.  Nominally, the best 2L2S light curve
is highly preferred over 3L1S, but this preference is without distinguishing
features and relies on the combined effect of many hundred of data points,
each of very low significance.  Hence, although we are reasonably confident
that lens star hosts a giant planet, we cannot reliably characterize it.

\section{{Source Properties}
\label{sec:cmd}}

Our evaluation of the source properties exactly follows the goals
and procedures of previous ``mass production'' papers.
In this introduction, we therefore repeat, essentially verbatim, the
corresponding introduction from Section 4.1 of \citet{kb210712}.  
In particular (as in Section~\ref{sec:anal-preamble}), we seek to
document all procedures and notation without referring the reader to
other papers.  

We analyze the color-magnitude diagram (CMD) of each
event, primarily to measure $\theta_*$ and so to determine
\begin{equation}
\theta_\e = {\theta_*\over\rho};
\qquad
\mu_\rel = {\theta_\e\over t_\e}.
\label{eqn:thetae_murel}
\end{equation}
We follow the method of \citet{ob03262}.  We first find the offset
of the source from the red clump
\begin{equation}
\Delta[(V-I),I] = [(V-I),I]_S - [(V-I),I]_{\rm cl}.
\label{eqn:deltacmd}
\end{equation}
We adopt  $(V-I)_{\rm cl,0}=1.06$ from \citet{bensby13} and evaluate
$I_{\rm cl,0}$ from Table~1 of \citet{nataf13}, based on the Galactic
longitude of the event, which yields the  dereddened color and magnitude
of the source,
\begin{equation}
[(V-I),I]_{S,0} = [(V-I),I]_{\rm cl,0} + \Delta[(V-I),I].
\label{eqn:cmd0}
\end{equation}
Next, we transform from $V/I$ to $V/K$ using the $VIK$ color-color 
relations of \citet{bb88}, and we apply the color/surface-brightness relations
of \citet{kervella04a,kervella04b} to obtain $\theta_*$.
After propagating the
measurement errors, we add 5\% to the error in quadrature to take account
of systematic errors due to the method as a whole.

To obtain $[(V-I),I]_S$, we always begin with pyDIA reductions \citep{pydia},
which put the light curve and field-star photometry on the same system.
For all five events analyzed in this
paper, there is calibrated OGLE-III field-star photometry \citep{oiiicat}.
In all cases, we therefore transform $[(V-I),I]_S$ to the OGLE-III
system.


The CMDs are show in Figure~\ref{fig:cmd}.

The elements of these calculations are summarized in
Table~\ref{tab:cmd}.   
In all cases, the source
flux is that of the best solution.  Under the assumption of fixed
source color, $\theta_*$ scales as $10^{-\Delta I_S/5}$ for the other solutions,
where $\Delta I_S$ is the difference in source magnitudes, as given
in the Tables of Section~\ref{sec:anal}.
The inferred values (or limits
upon) $\theta_\e$, and $\mu_\rel$ are given in the 
individual events subsections below, where we also discuss other
issues, when relevant.

{\subsection{{KMT-2022-BLG-0010}\label{sec:cmd-kb220010}}}

As discussed in Section~\ref{sec:anal-kb220010}, the ``Standard''
solution has been adopted, so this is also used for the CMD analysis.
As can be seen from Table~\ref{tab:cmd}, the source has an extremely
faint calibrated $V\sim 26.7$ magnitude.  Hence, the $(V-I)$ color
could only be measured from extremely magnified points.  This was
done separately for KMTC43 and KMTA43.  The two results were consistent
at $1\,\sigma$, so they were averaged together to produce the result
shown in Table~\ref{tab:cmd}.

In general, the blended light can be important for two reasons.  First,
it can place an upper limit of the light coming from the lens and hence
can be a constraint on the mass of the lens.  Second, the blend may play
a direct or indirect role in the event itself as a companion to either
the source or the lens.  In the present case, these two potential
roles are played by two distinct stars, as we now describe.

The first point is that the KMTNet alert system works by fitting the sequence of
difference images to a microlensing model at the position of every star in
its master catalog of stars.  If (as is often the case) there are two
or more stars near to the lens position, the automatic program will be
confronted with several similar candidate events, and will choose only one
for review by the operator.  In the present case, it chose the ``wrong''
catalog star, i.e., the one listed in Table~\ref{tab:names}, which (it turns
out) is $\sim 800\,\mas$ from the lens, whereas the catalog contains
another star that is only $\sim 300\,\mas$ from the lens.  This is not
uncommon.

It is this closer star that places limits on the lens flux, and so
we examine it first.  We carry out astrometric measurements 
in the KMTC43 and KMTA43 fields and find that the lens lies
$\Delta\btheta(E,N) = (-270,+20)\,\mas$ relative to this star.  Referencing
this star's position in the underlying OGLE-III catalog, we can specify the lens
position as\hfil\break
(RA,Dec)$_{J2000}$=(17:58:53.23,$-$28:43:35.02), which could
be useful for future follow-up photometric and astrometric studies.

Of more immediate interest, OGLE-III lists this nearby star as
$[(V-I),I]_{\rm blend}= (1.81, 18.03)$, which we show as a green point in
the CMD.  (In principle, we should
subtract the source light from these numbers, but the source is so much
fainter than the blend that we just ignore this tiny correction).  Hence, in
Section~\ref{sec:phys-kb220010}, we will impose a limit $I_L>18.03$.

We refer to the original catalog star, the one on which the alert was
triggered, as the ``baseline object'', to distinguish it from the blend
star.  Again, its color and magnitude are taken directly from the
OGLE-III catalog, and we show it as a magenta point on the CMD.
Considering only this CMD  position (1.7 mag
fainter and 0.4 mag bluer than the clump), it would most likely lie in
the foreground, although a bulge location could not be ruled out.
However, this object also has a {\it Gaia} DR3 entry
\begin{equation}
  \pi_{\rm base} = 0.73\pm 0.26\,\mas;
  \qquad
  \bmu_{\rm base}(E,N) = (-2.02,-5.39)\pm (0.56,0.36)\,\masyr,
  \label{eqn:gaiabase}
\end{equation}
with a RUWE=1.25.  Naively, this $2.8\,\sigma$ parallax ``measurement'' would
confirm that the blend is, indeed, in the foreground, as already suggested by
its CMD position.  Nevertheless, it remains possible that it lies in the bulge
and just has an unusually large (but hardly impossible) fluctuation in its
$\pi_{\rm base}$ {\it Gaia}
measurement.  Moreover, its proper motion is very similar to that of
SgrA*, $\bmu_{\rm SgrA*}(E,N) = (-3.1,-5.6)\,\masyr$, implying that is
quite typical of bulge stars.

Further, we should note that the lens itself is very likely to be
in the foreground.  For example, in the ``Standard'' model,
$\theta_\e = \theta_*/\rho\simeq 1\,\mas$, implying that
$\pi_\rel = \theta_\e^2/\kappa M \simeq 125\,\muas(M_\odot/M)$, i.e.,
$D_L = \au/(\pi_\rel + \pi_S) \la 4\,\kpc$, assuming $M< 1\,M_\odot$.
Thus, it would be a very striking coincidence for an unrelated
random field star with both photometric and astrometric measurements
compatible with being in the foreground, to lie projected near a microlens that
also is in the foreground.  In brief, the blend could plausibly be 
a companion to the lens.

In particular, its $\sim 800\,\mas$ separation would be quite
compatible with such a scenario.  For example,
at $D_L=2.5\,\kpc$, this would correspond to a projected separation of
$a_\perp = 2000\,\au$ or an inferred period of $\log(P/{\rm yr})\sim 5$,
which is near the peak of the distribution that is shown in Figure~7 of
\cite{dm91}.

We discuss the prospects for testing this hypothesis in
Section~\ref{sec:phys-kb220010}.

{\subsection{{KMT-2022-BLG-0997}\label{sec:cmd-kb220997}}}

We have adopted the SPO ($u_0<0$) model.  See Table~\ref{tab:0997spo}.
There are no special comments for this event, beyond following the
general procedures from the introduction to this section.

{\subsection{{KMT-2022-BLG-1106}\label{sec:cmd-kb221106}}}

Using our standard procedures, we are able to precisely estimate
$I_{S,0}=22.07\pm 0.05$, as tabulated in Table~\ref{tab:cmd}.  However,
this is not true for the source color, primarily due to the faint source
($I_S=23.11$) and its corresponding late type (probably M1).  Hence,
we found only four $V$ data points that were sufficiently magnified to
contribute to a measurement of $(V-I)$.  One data point in KMTC04 yielded
$(V-I)_S=3.07\pm 0.38$, while three points in KMTS03 yielded
$(V-I)_S=3.39\pm 0.42$.  As these are formally consistent at $1\,\sigma$,
we could combine them to yield $(V-I)_S=3.21\pm 0.28$, which would be
a very weak measurement, ultimately implying $(V-I)_{S,0}=2.38\pm 0.29$.

However, under the assumption that the source is in the bulge, its
dereddened $I_{S,0}$ corresponds to $M_I\simeq 7.5$, making it an M1 dwarf,
which would have a color slightly blueward of this $1\,\sigma$ range.
Therefore we assign a dereddened color $(V-I)_{S,0}=2.00\pm 0.15$ and
propagate this number backward to ``fill in'' the entry in Table~\ref{tab:cmd}
for $(V-I)_S$.

{\subsection{{KMT-2022-BLG-1333}\label{sec:cmd-kb221333}}}

Recall from Section~\ref{sec:anal-kb221333}} that there were
two solutions, which we labeled ``A'' and ``B''.  Topologically, these
differed by the source passing on opposite sides of one of the
two triangular minor-image caustics.  See the insets
to Figure~\ref{fig:1333lc}.  Model A was favored by $\Delta\chi^2=11.2$,
but after extensive investigation, we concluded that both solutions must
be considered.  The solutions differed in $q$ by only 20\%, which is the
same order as the error in $q_A$.  On the other hand, they differed by
factor $\sim 4$ in $\rho$.  Hence, they may ultimately be distinguished
by late-time high-resolution imaging.

In Figure~\ref{fig:cmd}, the positions of solutions A and B are labeled.
They are slightly redward of the clump centroid and are respectively
3.8 and 4.35 magnitudes below it.  Either of these values would be
somewhat unusual if these stars were located in the bulge because the
main populations at this color are the subgiant branch (2 mag below the clump)
and the main sequence (5.5 mag below it).  We therefore conducted several
checks to confirm these measurements, including using four different
observatory/field combinations and two different software packages.
But these results remained stable.  Hence, the star may be intrinsically unusual
or lie closer or farther than bulge.  In any case, the angular size
estimate depends essentially only on the dereddened color and
flux, so the main conclusions are not impacted by such possibilities.

Table~\ref{tab:cmd} presents the calculation of
$\theta_{*,A}=1.148\pm 0.173\,\muas$.  According to Table~\ref{tab:1333parms},
the B solution is fainter by 0.56 mag.  Thus, its stellar radius is smaller by
$\theta_{*,B} = 10^{-0.56/5}\theta_{*,A}=0.887\pm 0.134\,\muas$. 

Combining these results with the values for $\rho$ and $t_\e$ from
Table~\ref{tab:1333parms}, we obtain
\begin{equation}
  \theta_\e = 0.0329\pm 0.0061\,\mas; \quad
  \mu_\rel = 0.532\pm 0.099\,\masyr,
  \qquad {\rm (Local\ A)},
  \label{eqn:solA}
\end{equation}
and
\begin{equation}
  \theta_\e = 0.098\pm 0.046\,\mas; \quad
  \mu_\rel = 1.28\pm 0.059\,\masyr, 
  \qquad {\rm (Local\ B)}.
  \label{eqn:solB}
\end{equation}

However, as shown by Figure~\ref{fig:1333rho}, Local B is also
consistent at the $2\,\sigma$ level with much smaller values of $\rho$,
and, hence, much bigger values of $\theta_\e$ and $\mu_\rel$.  See
Section~\ref{sec:phys-kb221333}.

{\subsection{{KMT-2022-BLG-1481}\label{sec:cmd-kb221481}}}

As discussed in Section~\ref{sec:anal-kb221481}, we were unable to
choose from, or even rank order, the planetary models.  For purposes
of this section, we use the Wide($u_{0,2}<0$) model, which has the
lowest $\chi^2$.

\section{{Physical Parameters}
\label{sec:phys}}

Only one of the four planets and one candidate planet has sufficient
information to precisely specify the host mass and distance, namely
KMT-2022-BLG-0997 (Section~\ref{sec:phys-kb220997}).

For any given solution, we can incorporate
Galactic-model priors into standard Bayesian techniques to obtain estimates
of the host mass $M_{\rm host}$ and distance $D_L$, 
as well as the planet mass $M_{\rm planet}$ 
and planet-host projected separation $a_\perp$.
See \citet{ob180567} for a description of the Galactic model and Bayesian
techniques.

We tabulate the posterior estimates and uncertainties for $M_{\rm
  host}$, $M_{\rm planet}$, $D_{L}$, and $a_\bot$ for the four planets
in Table~\ref{tab:physall}, and we show the posterior distributions
for the host mass and distance in Figure~\ref{fig:hist}.

{\subsection{{KMT-2022-BLG-0010}\label{sec:phys-kb220010}}}

We have adopted the ``Standard'' solution.  There are three
constraints, $t_\e=99.1\pm 3.7\,$day,
$\theta_\e=\theta_*/\rho= 1.03\pm 0.14\,\mas$, and $I_L>18.03$.
The first comes
directly from Table~\ref{tab:0010parms}, while the second combines
entries from Tables~\ref{tab:0010parms} and \ref{tab:cmd}.  The third
is explained in detail in Section~\ref{sec:cmd-kb220010}.
As mentioned in Section~\ref{sec:cmd-kb220010}, the
large Einstein radius, by itself, strongly favors a foreground disk lens.

The results of the Bayesian analysis are illustrated in Figure~\ref{fig:hist}
and tabulated in Table~\ref{tab:physall}.
The most important point is that,
as anticipated in Section~\ref{sec:cmd-kb220010}, the lens most
likely lies far in foreground, which raises the possibility that
the ``baseline object'' (magenta point in Figure~\ref{fig:cmd}) is a common
proper motion companion to the host.

Testing this hypothesis need not wait for separate resolution of the
source and lens, which will require EELT and, in any case, will be
fairly difficult due to the faintness of the source, $K_{S}\sim 21.5$.
The lens is likely to be much brighter, an expectation that we will
quantify in Section~\ref{sec:table}.  Therefore, until they separate, the
motion of the joint lens-source light will be dominated by the lens.
The lens lies $\sim 300\,\mas$ from the nearest
catalog star and so could be resolved by Keck today.  Two such epochs,
separated by a year or two could determine whether the ``baseline
object'' is indeed a common proper motion companion to the host, in
which case, a spectrum of the companion would strongly constrain its
distance and composition, which would in turn yield the mass,
distance, and metallicity of the host.

In the meantime, we note that the planet is likely to be a super-Jupiter,
in an orbit similar to Jupiter itself, after scaling to the mass of the
host.

{\subsection{{KMT-2022-BLG-0997}\label{sec:phys-kb220997}}}

We have adopted the SPO $(u_0<0)$ solution.  Therefore, there are three
constraints, $t_\e=91.4\pm 1.5\,$day,
$\bpi_\e(N,E) = (0.130,-0.179)\pm (0.107,0.010)$, and
$\theta_\e=\theta_*/\rho= 0.75\pm 0.08\,\mas$,
The first and second come
directly from Table~\ref{tab:0997spo}, while the third combines
entries from Tables~\ref{tab:0997spo} and \ref{tab:cmd}.  Regarding the
parallax constraint, we take account of the correlations between
the two components as derived from the MCMC.

Figure~\ref{fig:hist} and Table~\ref{tab:physall} show that the Bayesian estimates
of the lens parameters are tightly constrained.
Indeed, the mass and distance are nearly identical to what
would be obtained from a frequentist analysis from the values of
$\pi_\e=0.221\pm 0.016$ and $\theta_\e=0.75\pm 0.08\,\mas$.  That is,
$M\rightarrow 0.42\pm 0.06\,M_\odot$ and $D_L\rightarrow 3.5\pm 0.3\,\kpc$.
This close agreement only holds because the fractional parallax errors
are small (see e.g., \citealt{mb09387}, for a detailed analysis of
the opposite case).
The planet mass is near the root-mean-square of Neptune and Saturn, and
in this sense it is intermediate between ice and gas giants.

On the other hand, it will be important to test these results with
high-resolution AO followup because the model that we adopted
[SPO ($u_0<0$)] incorporates a slope in the source flux that lacks
an identifiable physical cause.

To help pave the way for such a test, we estimated the dereddened
$K$-band lens flux as part of the Bayesian analysis and find a
$2\,\sigma$ range of $K_{L,0}= 19.1\pm 1.0$.  By comparison,
from Table~\ref{tab:cmd} (and applying the color-color relations
of \citealt{bb88}), the dereddened source flux is
$K_{S,0}= 17.1$.  Hence, at $2\,\sigma$ the contrast ratio between the host
and the source is
$R=10^{(K_L-K_S)/2.5} < 10^{(K_{L,0}-K_{S,0})/2.5}=10^{(2\pm 1)/2.5}$.  This range
should be accessible to EELT at first light when the separation will
be $\Delta\theta\sim 25\,\mas$.

{\subsection{{KMT-2022-BLG-1106}\label{sec:phys-kb221106}}}

We have adopted the ``Standard'' solution.  Therefore, there are two
constraints, $t_\e=27.3\pm 1.7\,$day and
$\theta_\e=\theta_*/\rho= 0.514\pm 0.065\,\mas$.  The former comes
directly from Table~\ref{tab:1106parms}, while the latter combines
entries from Tables~\ref{tab:1106parms} and \ref{tab:cmd}.

From Figure~\ref{fig:hist} and Table~\ref{tab:physall},
we find that the planet and host mass estimates cover fairly broad ranges,
centered on those of an early M dwarf and an ice giant planet, respectively.

{\subsection{{KMT-2022-BLG-1333}\label{sec:phys-kb221333}}}

The main issue for the Bayesian analysis of KMT-2022-BLG-1333 is that
Local A has a significantly better fit than Local B
($\Delta\chi^2=11.2$), but also has a predicted $\mu_\rel=0.53\pm 0.10\,\masyr$
that is well-constrained to be improbably low.  See
Section~\ref{sec:cmd-kb221333}.
On the other hand,
while at first sight Local B also has a relatively low $\mu_\rel$,
consideration of the $\rho$ distributions presented in Figure~\ref{fig:1333rho}
shows that it is compatible with much smaller $\rho$ (hence much larger
$\mu_\rel = \theta_*/(\rho t_\e)$) at low cost in $\chi^2$.

Our objective in this section is therefore to determine both how this greater
compatibility with more typical values of $\mu_\rel$ affects the
Bayesian posteriors of Local B and whether it substantially increases
the probability that this is the correct solution (relative to Local A).

To achieve this goal, we enforce the two Bayesian priors slightly differently
for the two solutions.  For both solutions we assume Gaussian errors for
the timescale measurements from Table~\ref{tab:1333parms}, i.e.,
$t_\e=22.56\pm 0.94$d for Local A, and
$t_\e=27.98\pm 1.14$d for Local B.

However, the treatments differ regarding $\theta_\e$.  For Local A, each
trial solution is weighted by $w_{\theta_\e} = \exp(-\Delta\chi^2/2)$ where
$\Delta\chi^2=(\theta_{\e,\rm trial}-\theta_{\e,\rm best})^2/\sigma_{\theta_\e}^2$ and
where $\theta_{\e,\rm best}$ and $\sigma_{\theta_\e}$ are given by
Equation~(\ref{eqn:solA}).  Note that $\sigma_{\theta_\e}$ takes account of 
the error contributions from both $\theta_*$ and $\rho$.

On the other hand, for Local B, we use the same formula for
$w_{\theta_\e} = \exp(-\Delta\chi^2/2)$, but its argument, $\Delta\chi^2$,
is calculated differently.  That is $\Delta\chi^2 = \Delta\chi^2(\rho)$, which
is the envelope function of the scatter plot shown in Figure~\ref{fig:1333rho},
where $\rho=\theta_{*,\rm best}/\theta_{\e,\rm trial}$, and
$\theta_{*,\rm best}=0.887\,\muas$, as given in Section~\ref{sec:cmd-kb221333}.
Notice that this procedure ignores the error in $\theta_{*,B}$ but this
is appropriate because this error
is only $\sim 15\%$ compared to the factor $\sim 2$
changes in $\rho$ that can occur with only a cost of $\Delta\chi^2=2$.

The last two columns of Table~\ref{tab:physall} provide one answer
to the question of whether the $\chi^2$ preference of Local A is
outweighed by its low $\mu_\rel$: formally it is not.  Nevertheless,
the information entering the relative Galactic-model probabilities
(penultimate column) is almost purely statistical in character in that it
is based on well measured physical and kinematic distributions.  On the
other hand, $\Delta\chi^2$ is potentially impacted by difficult-to-track-down
systematic errors.

Therefore, we do not choose between these two solutions
but simply present them both.  Ultimately, they may be distinguished
by late time imaging.  That is, if the median mass and distance estimates
for Local B are approximately correct, then it will have
$\mu_\rel\sim 4.5\,\masyr$ and so a lens-source separation of
$\Delta\theta\sim 36\,\mas$ in 2030, i.e., more than 2 FWHM on EELT.
Hence, it should be possible to resolve the lens and source despite their
relatively high contrast ratio, as we quantify in
Section~\ref{sec:table}.
On the other hand, if Local A is correct and the
host is a substellar object, it will not be visible with any instrument that
we can even imagine today.

{\subsection{{KMT-2022-BLG-1481}\label{sec:phys-kb221481}}}

Because we cannot confirm this event as planetary, nor even
advance a secure argument for the likely parameters of this
system, we do not undertake a Bayesian analysis.

\section{{Discussion}
\label{sec:discuss}}

\subsection{{Does the Fault Lie in our Stars, or Ourselves?}
\label{sec:fault}}

As set out in Section~\ref{sec:intro}, the immediate goal of the present
work is to push toward the complete analysis of the 2021-2023 KMTNet
AnomalyFinder sample, which will enable a measurement of the
planet mass-ratio function based on a roughly 3-fold larger sample than
the initial such AnomalyFinder measurement by \citet{massrat}.
According to our standard procedures, this will require two ``final sample''
papers for each year, i.e., one for the ``prime'' and one for the
``subprime'' fields.
By this metric, this 2022 prime-field analysis, together with the
2021 prime-field analysis of \citet{2021prime}, mark one-third completion
of our goal.  In fact, as we will indicate shortly, nine subprime planets
have already been published from 2022, while another 12
have already been published from 2021.  And many individual planets
have been published from 2023 as well.  Hence, in terms of planets
published and analyzed, we are probably about three-quarters complete.

Nevertheless, the point that we wish to emphasize here is that these
``final sample'' papers present challenges that are out of proportion
to the number of planets published, and this is becoming more so with
time.  This is not because the intrinsic frequency  of difficult events
is increasing, but rather because by-eye searchers are becoming more adept
at recognizing the relatively subtle, but nevertheless easier to
analyze, events that previously were only found by AnomalyFinder.
The concentration of challenging events in the present work tends to confirm
that the most difficult cases continue to evade by-eye searches.

This effect may have broader implications
in the era of {\it Roman}, whose first microlensing observations
are set to begin in February 2027.  One may hope that the ``better''
(or, at least, ``more uniform'') data from space will sharply
curtail the fraction of difficult cases that require intensive human
effort, or perhaps completely eliminate them.  In this wonderful future,
``The Rise of the Machines'', now augmented by AI, will free
astronomers from having to deal with this concentrated refuse of
difficult planetary events.

Of course, no one can really know until we start to see the data.
But in our experience, these difficulties are not
primarily due to data problems but rather to the events themselves.  And thus,
we speculate that to first order, the same level of effort will
be required.  Moreover, the cost of trying to evade this work by,
for example, skimping on (or just not carrying out) AnomalyFinder-style
searches, is extremely high.  Prior to AnomalyFinder, we ourselves (as well
as other groups) were convinced that few planets were escaping notice
in by-eye searches.  As a result, several completely wrong conclusions
were published about the supposed infrequency of low-mass-ratio planets.
In brief, we should ``cast away illusions; prepare for struggle'', rather
than waiting for these problems to arrive, unannounced, on our doorstep.

\subsection{{Toward the Planet Mass Function}
\label{sec:massfunction}}

While the near-term goal is improving the planet mass-ratio function,
it is not too early to focus on the longer-term goal of measuring the
planet mass function, which requires measuring host masses for a
``complete sample'' of microlensing planets.  The vast majority of such
measurements will be carried out by late-time AO imaging, when the
lens and source are sufficiently separated to resolve them.
Although this is a recognized goal, there is relatively little concrete
preparation for this task because it appears to require either new,
extremely large telescopes or very long wait times with current telescopes
\citep{gould22}.  We exploit the opportunity afforded by this final-sample paper
to make a more concrete assessment and indicate the path forward.

\subsubsection{{New format of planet-sample table}
\label{sec:table}}

As with all previous final-sample papers, we present a list of all
the planets in the paper's ``final sample'', i.e., in this case,
the prime-field planets from 2022 (Table~\ref{tab:all2022events}).
However, with the previous paragraph in
mind, we somewhat change the format of this table to focus on the task
of late-time imaging.  As usual, in Columns 2 and 3, we give the
$\log q$ and $s$ of the best solution, i.e., the most fundamental
characteristics of the planetary system.  However, the remaining four
numerical columns are different.  Columns 4 and 5 give the estimated
dereddened $K$-band magnitudes of the source and lens, while
column 6 gives the difference of these two.  And column 7 gives an
estimate of the lens-source relative proper motion $\mu_\rel$.
Regarding the source, $K_{S,0}$ is derived from $[(V-I),I]_{S,0}$
(as reported in the discovery papers) and the $VIK$ color-color relations
of \citet{bb88}.  For the lens (host), $K_{L,0}$ is derived from the
median Bayesian estimates of $M_{\rm host}$
and $D_L$, and a $K$-band mass-luminosity relation \citep{benedict16}.
When the
finite-source effects are sufficiently strong and well-measured to
yield a proper-motion measurement, we report that number as given
in the discovery paper.  In almost all other cases,  we give a
Bayesian estimate of $\mu_\rel$ (in boldface).  Sometimes, the discovery
papers report a Bayesian estimate of $\mu_\rel$.  If not,  we construct
our own ``Bayesian estimate'' from
$\mu_{\rel,\rm bayes} = \theta_{\e,\rm bayes}/t_\e$, where
$\theta_{\e,\rm bayes}$ is derived from the median Bayesian estimates of
$M_{\rm host}$, $D_L$, and the assumption that
$D_S=\max(D_L+1\,\kpc,8.3\,\kpc)$.  Spot checking some cases for which
there are true Bayesian estimates, we find that this procedure yields
a good approximation.  For almost all events that lack $\mu_\rel$ measurements,
the discovery papers give a lower limit on $\mu_\rel$.  Usually, these
limits are too weak to be relevant, but on the rare occasions that this
limit is strong, we put it in the table in place of the Bayesian estimate
and mark it with a ``$>$'' symbol.  In general, when there are multiple
competing solutions, Table~\ref{tab:all2022events} reports the one
with the lowest $\chi^2$.  However, for the case of KMT-2022-BLG-1333,
we report ``Local B'' because ``Local A'' would be invisible
(see Table~\ref{tab:physall}).

In contrast to the usual practice for the first of the two final-sample
papers, we include in Table~\ref{tab:all2022events} a list of the
published planets from the subprime fields, despite the fact that this subsample
is not yet complete.  We do so in order to facilitate the discussion
further below.

Figure~\ref{fig:muk} plots the Bayesian estimates of
$\Delta K_0=K_{L,0} - K_{S,0}$ against $\mu_\rel$, as tabulated in
Table~\ref{tab:all2022events}.  Prime (circles) and subprime (stars) events are
distinguished by point type.  Measured (red), Bayesian (blue) and lower-limit
(green) proper motions are distinguished by color.

\subsubsection{{``Envelope function'' for AO mass measurements}
\label{sec:envelope}}

In order to assess when, and with what telescope, each of these events
is likely to become accessible to an AO mass measurement, we conduct
an empirical study of the 17 such measurements of a team led by
J.-P.\ Beaulieu and D.P.\ Bennett that were
carried out with the Keck telescope in $K$ band over the course of a decade.
For each event,
we plot in Figure~\ref{fig:res} (open circles), the lens-source contrast ratio
(expressed as a magnitude difference) against the lens-source
separation (normalized by the FWHM), all as reported in these 17 papers.

We identify the six events marked in red as tracing the upper envelope of this
distribution, i.e., the approximate boundary between lens-source pairs that
are accessible to mass measurements and those that are inaccessible.
In order to understand this boundary concretely, we study each of these
six events, namely (in order of contrast ratio),
OGLE-2012-BLG-0563 \citep{ob120563b},
OGLE-2012-BLG-0950 \citep{ob120950b},
MOA-2009-BLG-319 \citep{mb09319b},
MOA-2010-BLG-328 \citep{mb10328b},
OGLE-2016-BLG-1195 \citep{ob161195b}, and
MOA-2011-BLG-262 \citep{mb11262b}.

We find that all six of these measurements are supported by some form
of relatively compelling evidence, but with important qualitative differences.
In general, the main concern is that the PSF can vary
across the field, so that (in principle) subtracting a field star PSF
from the target  image can leave point-like residuals even if there
is no second source of light that is displaced from the source.

In the case of OGLE-2012-BLG-0563, the main counter-evidence to this scenario
is that the source-lens image is clearly elongated.  Further confirmation 
is provided by a near simultaneous {\it HST} image, which yields a similar
separation and is not subject to the problem of variable PSFs.  Regarding
OGLE-2012-BLG-0950, the case is exactly the same: elongated image and
confirmation by {\it HST}.  Note that for both of these events, the source passes
far from the caustic, so there is no unambiguous light-curve measurement of
$\mu_\rel$.

For MOA-2009-BLG-319, there were three AO epochs: 2015, 2018, 2019.
We are focusing here on the first because the closest-separation
measurement is what can help define the envelope function.
It yields $\mu_{\rel,\hel}=6.13\pm 1.28\,\masyr$, which agrees with the
light-curve based {\it geocentric} $\mu_{\rel,\rm geo}=6.60\pm 0.88\,\masyr$ to
well within $1\,\sigma$.  This situation is not changed by the small
correction from heliocentric to geocentric.  From the standpoint of
validating the envelop function, this is strong confirmation, although
the relatively large error would propagate to a more uncertain mass
measurement than one might desire.
In the event, the Beaulieu-Bennett team chose to carry out subsequent
measurements, which (as expected) dramatically reduced the measurement
errors.

For MOA-2010-BLG-328, data were taken on two successive nights, and the
second source appears semi-resolved in the second-night stacked image.
The derived proper motion is consistent with the light-curve based values
from the discovery paper, although the situation is somewhat clouded
by the existence of multiple models, each with somewhat different
predicted $\mu_\rel$.
Finally, the authors obtained
confirmation from {\it HST}.

The last two events are closer to the margin of detectability.

For OGLE-2016-BLG-1195, there were three epochs: 2020, 2021, and 2023,
but the second epoch had very large errors, so we ignore it here.
The $\mu_{\rel,\hel}$ was marginally inconsistent between the first and
third epoch at $2.4\,\sigma$.  The weighted mean ($11\,\masyr$) was basically
consistent with the light-curve based measurement
$\mu_{\rel,\geo}\simeq 9$--10$\,\masyr$, which depends somewhat on the data
set and analysis.  In addition, a second source is apparent in the 2023
images.  So, overall, this is a secure detection.  However, the question
here is whether the 2020 measurement can, by itself, be used to define
the envelop function.  The authors did not consider the possibility of
publishing results based on this measurement alone because, at the time,
they were analyzing the wrong source star \citep{ob161195b}.  Hence, we
try to reconstruct such a hypothetical decision process here.  In our
view, this could have been published as a ``tentative detection'' based on the
fact the light-curve predicted $\mu_\rel$ was unusually large and was
qualitatively confirmed by the AO measurement.  The caveat would have
been that, according to the internal errors of the AO measurement, the
discrepancy was of order $4\,\sigma$, which would be unacceptable
under the assumption of Gaussian statistics, but is hardly uncommon in
practical microlensing work.  In practice, this would have led to what
the authors did anyway, obtain additional data in 2023, under conditions
that would be ``farther from the envelope function''.

The last event, MOA-2011-BLG-262, presents fundamentally the same issues
and ultimately leads to the same conclusion.  The Keck image has a hint of
a second source, but not sufficient to justify a secure claim of detection.
However, the measured proper motion $\mu_{\rel,\hel}=11.12\pm 0.66\,\masyr$
is in excellent agreement with the (unusually large) light-curve based
$\mu_{\rel,\geo}=11.6\pm 0.9\,\masyr$.  This comparison easily survives the
small correction from heliocentric to geocentric.  Hence, the
balance of evidence is that the measurement is real, although at this
point it cannot be claimed as a secure detection.  The authors conclude
in their penultimate paragraph that ``an additional epoch of high-resolution
data ... would provide a definitive confirmation of the lens and
rule out scenarios where the signal is due to a source
companion, lens companion, or an unrelated star'', i.e., exactly as
we advocated for the previous event.

In brief, we conclude that insofar as an ``envelope'' can be defined by
six cases, the solid curve in Figure~\ref{fig:res} is a good representation
of it.  In some cases, the security of the detections depended on agreement
with light-curve based $\mu_\rel$ (which are not always available), and in
other cases the detections required cautionary warnings of various types.
But this is the nature of a mathematical boundary to a real, experimental
process.  We proceed to use the ``red line'' in Figure~\ref{fig:res} as a
guide to analyzing future prospects for measuring the planet mass function,
which, in any case, are subject to much larger uncertainties than the
``finite width'' of this boundary.

\subsubsection{{Application of ``envelope function'' to Keck and EELT}
\label{sec:envapp}}

Figure~\ref{fig:muk} illustrates the impact of this envelope function
for different telescopes, as it evolves over time.
For example, the solid curves show the sensitivity of
Keck (cyan) and EELT (magenta) for 2030 observations of the 2022 KMTNet
AnomalyFinder planets that are reported in Table~\ref{tab:all2022events}.
That is, assuming that these Bayesian estimates of $\Delta K_0$ and
the estimated (or measured) $\mu_\rel$ are correct, about seven of the
host masses would be measurable by Keck and another eight by
EELT\footnote{For purposes of this diagram, we adopt FWHM$=65\,\mas$ for
Keck, which is the mean of the 17 cases analyzed in Section~\ref{sec:envelope},
FWHM$=64.4\pm 11.3\,\mas$.  Having no empirical information about EELT
performance, we use a similar increase with respect to the diffraction limit,
namely FWHM$=17\,\mas$.}.
We discuss the fate of the remaining seven hosts further below.

The main immediate impact of this method of evaluating host-mass
measurability will not be on 2022 events, but on those found in the
earlier 2016-2019 seasons which have had a substantially longer time
for the lens and source to separate.  A thorough study of this much larger
(and more favorably separated) sample is beyond the scope of the present
work and will be the subject of a separate study.  But the general
impact can be judged from the dashed curves in Figure~\ref{fig:muk}, which
show the envelope functions for 2036.  This 14 year time lapse is the
same that would apply to 2016 events observed in 2030.  That is, if there
were a similar set of AnomalyFinder planets from 2016, then 10 would
be observable by Keck and only five additional ones would require
EELT.  Hence, full evaluation of this much larger 2016-2019 sample may show
that a substantial majority of measurable masses can be obtained by Keck.

We now turn to the ``inaccessible'' seven events, which (in $\mu_\rel$
order) are KMT-2022-BLG-(0954,1013,1480,1787,1852,0303,0732).  We
examine these under the assumption that the Bayesian estimates of the
contrast ratios are correct, in order to explore the issues of
assembling a large, relatively complete, sample.  The final decisions
on these issues will have to be made on the basis of practical
experience with a larger sample, particularly from 2016-2019.

The first point to note (from Table~\ref{tab:all2022events})
is that four of these seven events,
KMT-2022-BLG-(1480,1787,0303,0732), have giant-star sources, with
the faintest among them, KMT-2022-BLG-1480, being at the base
of the giant branch.

An obvious ``solution'' to the problem posed by these inaccessible events
would be to eliminate all events with giant sources, i.e., above the
base of the giant branch.  Table~\ref{tab:all2022events} shows that
this cut, at least within the context of our simplified investigation,
would be very efficient: no accessible events would be eliminated.
Further, within the framework of a purely-AO mass-measurement program,
there is nothing much that can be done about it: these events are lost in
any case.

On the other hand, while none of the 2022 giant-source events are
of special interest, this is not true of other seasons.
For example, the source star of OGLE-2016-BLG-0007 \citep{massrat},
which has the lowest mass ratio in the entire AnomalyFinder sample,
$\log q=-5.17$, lies well above the clump.  It has an expected contrast ratio
$(K_L-K_S)_0=6.5$ and proper motion $\mu_\rel = 3.6\,\masyr$, which would
place it right in the cluster of ``inaccessible'' points in
Figure~\ref{fig:muk}.

Hence, one might try to think of other methods to recover these
giant-source events, or perhaps a subset of them that satisfy
additional objective criteria, such a low mass ratio.  In particular, they
might be accessible to VLTI Gravity+.  It is important to think about
this now for two reasons.  First, VLTI Gravity+ will not be
operational indefinitely.  But second, and more fundamentally,
this interferometer will not be efficient at detecting sources outside
the PSF of the individual 8.2m telescopes, i.e., 67 mas.  In the
case of OGLE-2016-BLG-0007, the separation has already reached 40 mas.

Finally, we turn to the other three, non-giant, inaccessible events,
KMT-2022-BLG-(0954,1013,1852), with, respectively, $K_{S,0}=(18.3,17.4,16.0)$.
Hence, they have high contrast ratios primarily because their Bayesian
lens estimates are distant low-mass stars, i.e., having respective
$(M_{\rm host}/M_\odot,D_L/\kpc)$ pairs of (0.09,7.9), (0.18,7.7), (0.32,6.3).
These are the same two properties, i.e., low $\pi_\rel$ and low $M$,
that give rise to
low $\theta_\e=\sqrt{\kappa M\pi_\rel}$.  This is not, in itself,
suspicious: in a sample of dozens of planetary events, there are likely to
be some that are distant with low-mass hosts.

What is suspicious, however, is the combination of these low $\theta_\e$
values with the low proper motions of the first two of these three events,
$\mu_\rel = (0.6,1.4)\,\masyr$.  The fraction of events occurring in nature
below these values are $\sim 10^{-3}$ and $\sim 10^{-2}$, respectively,
although \citet{gould22} showed that for planetary events with recovered
values of $\mu_\rel$, the fractions are substantially higher, i.e.,
$\sim 10^{-2}$ and $\sim 6\times 10^{-2}$, respectively.  The reason
for suspicion is that, while low $\theta_\e$ and low $\mu_\rel$ have
completely independent physical causes, the false appearance of both
can be generated by an incorrect (too high) measurement of $\rho$, i.e.,
$\theta_\e = \theta_*/\rho$, $\mu_\rel=\theta_*/\rho t_\e$.

In fact, a more detailed look at both events gives reason for caution.
KMT-2022-BLG-0954 was published in a paper \citep{kb220954},
that is specifically focused
on events with multiple interpretations, including for this event, a
degeneracy between a solution with a  measured (large) $\rho$ and a
solution with only a lower limit on $\rho$.  The former is preferred by
$\Delta\chi^2=18$, which is normally sufficient.  The two solutions
differ in $\log q$ by 0.74, so it will have to be decided whether to include
it in the statistical sample for a mass-ratio function paper.  But for
a planet mass-function paper, it will be necessary to attempt to image it.
As with KMT-2022-BLG-1333 (Section~\ref{sec:phys-kb221333}), if the lens
is not detected, it will tend to confirm the high-$\rho$ solution.  Otherwise
there will be a mass measurement.

The situation is somewhat similar for KMT-2022-BLG-1013.
It is part of a paper dedicated to ``partially covered signal'' events
\citep{kb220371}.  In this case, all of the solutions have relatively
large $\rho$, but these are derived from light-curve anomalies that
lack the sharp features that usually accompany caustic crossings.
Hence, they are explained by large source size ($\rho$), which ``washes out''
these features.  Mathematically, this is a completely reasonable approach,
but perhaps there is some other explanation for the smooth appearance of
the anomalies.  With a $\Delta\chi^2=29$
preference over the next best solution, further investigation would
likely be beyond the scope of an effort to assemble a sample for
a mass-ratio function study, but would, again, automatically be investigated
as part of the process of imaging all events to measure the planet masses.

The third event, KMT-2022-BLG-1852, has an, obvious, sharp caustic-crossing
feature that should allay any suspicions, which, in any case,
are much less severe.

\subsubsection{{Summary of planet-mass-function pilot study}
\label{sec:pilot}}

In brief, we have shown that all giant-source events ($\sim 15\%$ of
the parent sample) should probably be eliminated from AO-imaging based
samples for measuring the planet mass function, although targeted
re-selection of high-value events, based on objective criteria, might be
possible using more expensive resources.

The great majority ($\sim 85\%$) of the remainder (excluding
any dark lenses), are accessible to AO mass measurements, either by
current 10m telescopes (e.g., Keck), or by future extremely large telescopes
(e.g., EELT).  For 14-year wait times (such as from 2016 to a projected
2030 first light on EELT), about 2/3 of these could be observed by
Keck, and only 1/3 would require EELT.

In our study, there was only one planetary host (6\%) with an
unambiguously low probability of AO detection.  For two others, such
an imaging effort would resolve the question of whether the large
normalized source radii ($\rho$) returned by the light curve model are
real, in which case the imaging will fail. Otherwise there will be a
mass measurement.

These results argue for a much larger study, which is now being
undertaken.


\acknowledgments

This research has made use of the KMTNet system
operated by the Korea Astronomy and Space Science Institute
(KASI) at three host sites of CTIO in Chile, SAAO in South
Africa, and SSO in Australia. Data transfer from the host site to
KASI was supported by the Korea Research Environment
Open NETwork (KREONET). This research was supported by KASI
under the R\&D program (project No. 2025-1-830-05) supervised
by the Ministry of Science and ICT.
The OGLE project has received funding from the Polish National Science
Centre grant OPUS-28 2024/55/B/ST9/00447 awarded to AU.
W.Z. and H.Y.acknowledge support by the National Natural Science Foundation of China (Grant No. 12133005).
%
%
J.C.Y. acknowledges support from U.S. NSF Grant No. AST-2108414 and U.S. NASA Grant No. 80NSSC25K7146. 
Work by C.H. was supported by the grants of National Research Foundation of Korea (2019R1A2C2085965 and 2020R1A4A2002885). 
J.C.Y. acknowledges support from a Scholarly Studies grant from the Smithsonian Institution.
Y.H. was supported by the National Natural Science Foundation of China
under grant No. 12422303.

The OGLE project has received funding from the Polish National Science Centre grant OPUS-28 2024/55/B/ST9/00447 to AU.

 \begin{deluxetable}{lrrrrrr}
 \tablecolumns{7} \tablewidth{0pc}
 \tablecaption{\textsc{Event Names, Cadences, Alerts, and Locations}}
 \tablehead{\colhead{Name} & 
\colhead{$\Gamma\,({\rm hr}^{-1})$} &
\colhead{Alert Date} &
\colhead{RA$_{\rm J2000}$} &
\colhead{Dec$_{\rm J2000}$} &
\colhead{$l$} &
\colhead{$b$} }
 \startdata
KMT-2022-BLG-0010 & 6.0 & 23 Mar 2022 & 17:58:53.18 & $-$28:43:34.72 & $+1.66$ & $-2.39$\\ 
\hline
KMT-2022-BLG-0997 & 4.0 & 27 May 2022 & 17:53:31.74 & $-$29:43:40.51 & $+0.21$ & $-1.89$\\ 
\hline
KMT-2022-BLG-1106 & 3.0 & 07 Jun 2022 & 18:02:35.49 & $-$29:00:06.80 & $+1.83$ & $-3.24$\\ 
\hline
KMT-2022-BLG-1333 & 4.0 & 27 Jun 2022 & 17:59:09.45 & $-$28:20:35.02 & $+2.03$ & $-2.25$\\ 
\hline
KMT-2022-BLG-1481 & 4.0 & 11 Jul 2022 & 18:00:00.46 & $-$27:47:11.62 & $+2.60$ & $-2.14$\\ 
\hline
 \enddata
 \tablecomments{The coordinates given here are for the nearest catalog 
   stars (i.e., baseline objects).
}
 \label{tab:names}
 \end{deluxetable}

\begin{deluxetable}{lccc}
	\tablecolumns{4} \tablewidth{0pc} \tablecaption{\textsc{Microlens Parameters for KMT-2022-BLG-0010}} 
	\tablehead{ \colhead{} & \colhead{}& \multicolumn{2}{c}{Parallax + Orbital motion models} \\
		\cline{3-4} 
		\colhead{Parameters} & \colhead{Standard}&	\colhead{PO ($u_0>0$)}&\colhead{PO ($u_0<0$)} 
		} \startdata
  $\chi^2/\rm{dof}$             &14454.547/14433             &14429.498/14430            &14429.103/14430 \\
  $t_0-2459660$                 &0.374 $\pm$ 0.017           &0.370 $\pm$ 0.021          &0.382 $\pm$ 0.022 \\
  $u_0$ $(10^{-2})$             &0.717 $\pm$ 0.029           &1.798 $\pm$ 0.120          &-2.103 $\pm$ 0.108 \\
  $t_{\rm E}$ $(\rm{days})$     &99.056 $\pm$ 3.700          &47.388 $\pm$ 2.921         &41.096 $\pm$ 1.823 \\
  $s$                           &0.861 $\pm$ 0.006           &1.034 $\pm$ 0.009          &1.049 $\pm$ 0.012 \\
  $q$ $(10^{-3})$               &4.842 $\pm$ 0.348           &8.272 $\pm$ 0.696          &9.607 $\pm$ 0.862 \\
  log $q$ (mean)                &-2.316 $\pm$ 0.032          &-2.084 $\pm$ 0.037         &-2.018 $\pm$ 0.040 \\
  $\alpha$ $(\rm{rad})$         &0.106 $\pm$ 0.006           &-0.081 $\pm$ 0.023         &0.082 $\pm$ 0.021 \\
  $\rho$ $(10^{-4})$            &1.522 $\pm$ 0.062           &3.352 $\pm$ 0.231          &3.855 $\pm$ 0.207 \\
  $\pi_{\rm{E},\it{N}}$         &...                         &2.449 $\pm$ 0.223          &$-2.973_{-0.435}^{+0.354}$  \\
  $\pi_{\rm{E},\it{E}}$         &...                         &1.826 $\pm$ 0.300          &$2.289_{-0.264}^{+0.398}$ \\
  $\pi_{\rm{E}}$ (mean)         &...                         &3.080 $\pm$ 0.289          &3.815 $\pm$ 0.472 \\
  $ds/dt$ $(\rm{yr}^{-1})$      &...                         &$-5.568_{-0.312}^{+0.414}$ &-5.769 $\pm$ 0.642 \\
  $d\alpha/dt$ $(\rm{yr}^{-1})$ &...                         &2.753 $\pm$ 0.666          &$-2.699_{-0.594}^{+0.768}$ \\
  $I_S$ [KMTC(02)]              &24.226 $\pm$ 0.040          &23.263 $\pm$ 0.069         &23.103 $\pm$ 0.049 \\
  $I_B$ [KMTC(02)]              &17.718 $\pm$ 0.001          &17.722 $\pm$ 0.001         &17.723 $\pm$ 0.001 \\
  $t_*$ $(\rm{minutes})$        &21.72 $\pm$ 0.82            &22.83  $\pm$ 0.70          &22.83  $\pm$ 0.71  \\
  $t_q$ $(\rm{hours})$          &11.54  $\pm$ 0.97           &9.35  $\pm$ 0.68           &9.47  $\pm$ 0.68  \\
  $t_f$ $(\rm{hours})$          &7.69  $\pm$ 0.14            &8.93 $\pm$ 0.15           &8.97  $\pm$ 0.16  \\
  $\beta$ $(\theta_*\equiv0.175\muas)$   &...                &$0.697_{-0.092}^{+0.066}$  &0.581 $\pm$ 0.144 \\
\enddata
\tablecomments{$t_*\equiv\rho t_\e$. $t_q\equiv q t_\e$ and $t_f\equiv f_s t_\e$ are derived quantities and
are not fit independently.}
\label{tab:0010parms}
\end{deluxetable}

\begin{deluxetable}{lcccc}
	\tablecolumns{5} \tablewidth{0pc} \tablecaption{\textsc{KMT-2022-BLG-0010: Three Invariant Parameters}} 
	\tablehead{ \colhead{Models} & \colhead{$t_{\rm E}$ (days)} &\colhead{$t_*$ (minutes)}&\colhead{$t_q$ (hours)} &\colhead{$t_f$ (hours)}
		} \startdata
  Standard             &99.1 $\pm$ 3.7 &21.7 $\pm$ 0.8 &11.5 $\pm$ 1.0 &7.7 $\pm$ 0.1\\
  PO ($u_0>0$)         &47.4 $\pm$ 2.9 &22.8 $\pm$ 0.7 &9.4 $\pm$ 0.7  &8.9 $\pm$ 0.2 \\
  PO ($u_0<0$)         &41.1 $\pm$ 1.8 &22.8 $\pm$ 0.7 &9.5 $\pm$ 0.7  &9.0 $\pm$ 0.2\\
  Xallarap             &69.3 $\pm$ 3.3 &22.9 $\pm$ 0.7 &9.4 $\pm$ 0.6  &8.9 $\pm$ 0.2 \\
  
\enddata
\label{tab:0010invar}
\end{deluxetable}

\begin{deluxetable}{lccc}
	\tablecolumns{4} \tablewidth{0pc} \tablecaption{\textsc{Microlens Parameters for KMT-2022-BLG-0997}} 
	\tablehead{ \colhead{} & \colhead{}& \multicolumn{2}{c}{Parallax + orbital motion models} \\
		\cline{3-4} 
		\colhead{Parameters} & \colhead{Standard}&	\colhead{$u_0>0$}&\colhead{$u_0<0$} 
		} \startdata
  $\chi^2/\rm{dof}$             &36952.846/36368       &36765.764/36364              &36748.058/36364              \\
  $t_0-2459730$                 &4.162 $\pm$ 0.109     &5.325 $\pm$ 0.137            &5.568 $\pm$ 0.122          \\
  $u_0$                         &0.274 $\pm$ 0.004     &0.462 $\pm$ 0.010            &$-0.465_{-0.016}^{+0.011}$          \\
  $t_{\rm E}$ $(\rm{days})$     &156.533 $\pm$ 1.846   &103.313 $\pm$ 1.596          &$100.197_{-2.454}^{+1.836}$         \\
  $s$                           &0.824 $\pm$ 0.002     &0.771 $\pm$ 0.004            &0.754 $\pm$ 0.007          \\
  $q$ $(10^{-4})$               &3.668 $\pm$ 0.054     &4.324 $\pm$ 0.203            &7.597 $\pm$ 1.054         \\
  log $q$ (mean)                &-3.436 $\pm$ 0.006    &-3.365 $\pm$ 0.020           &-3.123 $\pm$ 0.061         \\
  $\alpha$ $(\rm{rad})$         &5.473 $\pm$ 0.004     &5.422 $\pm$ 0.010            &0.702 $\pm$ 0.042          \\
  $\rho$ $(10^{-3})$            &1.034 $\pm$ 0.041     &1.203 $\pm$ 0.081            &1.701 $\pm$ 0.166                     \\
  $\pi_{\rm{E},\it{N}}$         &...                   &0.004 $\pm$ 0.009            &-0.006 $\pm$ 0.015          \\
  $\pi_{\rm{E},\it{E}}$         &...                   &-0.114 $\pm$ 0.007           &-0.125 $\pm$ 0.009         \\
  $\pi_{\rm{E}}$                &...                   &0.115 $\pm$ 0.007            &0.126 $\pm$ 0.008 \\
  $ds/dt$ $(\rm{yr}^{-1})$      &...                   &0.294 $\pm$ 0.020            &0.169 $\pm$ 0.044 \\
  $d\alpha/dt$ $(\rm{yr}^{-1})$ &...                   &0.065 $\pm$ 0.085            &-1.262 $\pm$ 0.370          \\
  $I_S$ [KMTC(02)]              &20.384 $\pm$ 0.021    &19.597 $\pm$ 0.035           &$19.587_{-0.054}^{+0.038}$         \\
  $I_B$ [KMTC(02)]              &19.796 $\pm$ 0.012    &20.855 $\pm$ 0.109           &$20.883_{-0.115}^{+0.199}$         \\
  $t_*$ $(\rm{hours})$          &3.884 $\pm$ 0.151     &2.987 $\pm$ 0.206            &4.086 $\pm$ 0.388          \\
  $\beta$ $(\theta_*\equiv0.75\muas)$   &...           &0.043 $\pm$ 0.005            &0.299 $\pm$ 0.134          \\
\enddata
\label{tab:0997parms}
\end{deluxetable}

\begin{deluxetable}{lcc}
\tablecolumns{3} \tablewidth{0pc} \tablecaption{\textsc{Microlens Parameters for KMT-2022-BLG-0997}} \tablehead{
\colhead{}            &\colhead{Xallarap($u_0>0$)}  &\colhead{Xallarap($u_0<0$)}\\
\colhead{}           &\colhead{Parallax}           &\colhead{Parallax}\\
\colhead{Parameters} &\colhead{Orbital motion}     &\colhead{Orbital motion}} \startdata
  $\chi^2/\rm{dof}$             &36356.948/36357            &36379.805/36357\\
  $t_0-2459730$                 &5.692 $\pm$ 0.086          &5.715 $\pm$ 0.097\\
  $u_0$                         &0.590 $\pm$ 0.010          &$-0.495_{-0.018}^{+0.023}$\\
  $t_{\rm E}$ (days)            &82.892 $\pm$ 0.888         &87.764 $\pm$ 3.005\\
  $s$                           &0.706 $\pm$ 0.004          &0.733 $\pm$ 0.004\\
  $q$ $(10^{-4})$               &$9.467_{-0.209}^{+0.259}$  &7.844 $\pm$ 0.460\\
  log $q$ (mean)                &-3.023 $\pm$ 0.011         &-3.109 $\pm$ 0.029 \\
  $\alpha$ $(\rm{rad})$         &$5.565_{-0.005}^{+0.006}$  &$0.740_{-0.018}^{+0.022}$\\
  $\rho$ $(10^{-3})$            &1.643 $\pm$ 0.199          &1.681 $\pm$ 0.127 \\
  $\pi_{\rm{E},\it{N}}$         &0.212 $\pm$ 0.009          &-0.090 $\pm$ 0.034\\
  $\pi_{\rm{E},\it{E}}$         &-0.181 $\pm$ 0.012         &0.352 $\pm$ 0.051\\
  $\pi_{\rm{E}}$                &0.279 $\pm$ 0.013          &0.364 $\pm$ 0.045\\
  $ds/dt$ $(\rm{yr}^{-1})$      &0.163 $\pm$ 0.018          &0.152 $\pm$ 0.034 \\
  $d\alpha/dt$ $(\rm{yr}^{-1})$ &1.063 $\pm$ 0.049          &0.016 $\pm$ 0.138\\
  $\xi_{\it{N}}$                &-0.127 $\pm$ 0.025         &0.349 $\pm$ 0.040\\
  $\xi_{\it{E}}$                &1.093 $\pm$ 0.060          &1.112 $\pm$ 0.052\\
  $\alpha_s$                    &221.396 $\pm$ 12.104       &266.056 $\pm$ 19.056\\
  $\delta_s$                    &7.830 $\pm$ 0.738          &-13.522 $\pm$ 0.611\\
  ellipticity                   &$0.032_{-0.020}^{+0.025}$  &$0.006_{-0.004}^{+0.010}$\\
  phase                         &0.315 $\pm$ 0.032          &0.288 $\pm$ 0.053\\
  period (yr)                   &2.114 $\pm$ 0.060          &1.292 $\pm$ 0.023\\
  $I_S$ [KMTC(02)]              &19.137 $\pm$ 0.031         &$19.463_{-0.061}^{+0.076}$ \\
  $I_B$ [KMTC(02)]              &(Fb=-0.062 $\pm$ 0.011)    &(Fb=0.036 $\pm$ 0.016)    \\
  $t_*$ $(\rm{hours})$          &3.270 $\pm$ 0.398          &3.544 $\pm$ 0.285\\
  $\beta$ $(\theta_*\equiv0.75\muas)$ &0.156 $\pm$ 0.015    &$0.007_{-0.002}^{+0.005}$ \\
\enddata
\label{tab:0997xal}
\end{deluxetable}

\begin{deluxetable}{lcc}
	\tablecolumns{3} \tablewidth{0pc} \tablecaption{\textsc{SPO parameters for KMT-2022-BLG-0997}} 
	\tablehead{ \colhead{Parameters} & 	\colhead{$u_0>0$}&\colhead{$u_0<0$} 
		} \startdata
  $\chi^2/\rm{dof}$                                &36366.168/36357              &36332.046/36357              \\
  $t_0-2459730$                                    &5.017 $\pm$ 0.146            &5.163 $\pm$ 0.126           \\
  $u_0$                                            &$0.495_{-0.025}^{+0.012}$    &-0.539 $\pm$ 0.012          \\
  $t_{\rm E}$ $(\rm{days})$                        &$98.944_{-1.689}^{+3.779}$   &91.390 $\pm$ 1.540         \\
  $s$                                              &$0.764_{-0.004}^{+0.007}$    &0.755 $\pm$ 0.005           \\
  $q$ $(10^{-4})$                                  &4.209 $\pm$ 0.200            &$3.543_{-0.384}^{+0.296}$          \\
  log $q$ (mean)                                   &-3.377 $\pm$ 0.022           &-3.456 $\pm$ 0.039          \\
  $\alpha$ $(\rm{rad})$                            &5.399 $\pm$ 0.013            &$0.920_{-0.016}^{+0.020}$           \\
  $\rho$ $(10^{-3})$                               &1.178 $\pm$ 0.087            &0.998 $\pm$ 0.107                      \\
  $\pi_{\rm{E},\it{N}}$                            &-0.039 $\pm$ 0.011           &0.130 $\pm$ 0.015          \\
  $\pi_{\rm{E},\it{E}}$                            &-0.121 $\pm$ 0.012           &-0.179 $\pm$ 0.010          \\
  $\pi_{\rm{E}}$                                   &0.128 $\pm$ 0.013            &0.221 $\pm$ 0.016  \\
  $ds/dt$ $(\rm{yr}^{-1})$                         &0.349 $\pm$ 0.025            &0.423 $\pm$ 0.023  \\
  $d\alpha/dt$ $(\rm{yr}^{-1})$                    &0.033 $\pm$ 0.084            &$0.150_{-0.128}^{+0.183}$           \\
  $I_S$ [KMTC(02)]                                 &$19.486_{-0.040}^{+0.088}$   &19.341 $\pm$ 0.038         \\
  $I_B$ [KMTC(02)]                                 &$21.309_{-0.378}^{+0.241}$   &(Fb=0.011 $\pm$ 0.010)         \\
  $t_*$ $(\rm{hours})$                             &2.814 $\pm$ 0.229            &2.188 $\pm$ 0.240         \\
  $\beta$ $(\theta_*\equiv0.75\muas)$              &$0.058_{-0.007}^{+0.009}$    &$0.075_{-0.012}^{+0.029}$           \\
  $fslope$ [KMTC(02)] $(10^{-3})$ $(\rm{yr}^{-1})$ &-1.349 $\pm$ 0.083           &-1.983 $\pm$ 0.129          \\
  $fslope$ [KMTC(42)] $(10^{-3})$ $(\rm{yr}^{-1})$ &-2.572 $\pm$ 0.080           &-3.194 $\pm$ 0.127          \\
  $fslope$ [KMTS(02)] $(10^{-3})$ $(\rm{yr}^{-1})$ &-2.305 $\pm$ 0.068           &-2.814 $\pm$ 0.105          \\
  $fslope$ [KMTS(42)] $(10^{-3})$ $(\rm{yr}^{-1})$ &-1.897 $\pm$ 0.075           &-2.465 $\pm$ 0.116          \\
  $fslope$ [KMTA(02)] $(10^{-3})$ $(\rm{yr}^{-1})$ &-6.692 $\pm$ 0.051           &-7.067 $\pm$ 0.077          \\
  $fslope$ [KMTA(42)] $(10^{-3})$ $(\rm{yr}^{-1})$ &-4.973 $\pm$ 0.046           &-5.319 $\pm$ 0.070          \\
  $fslope$ [OGLE] $(10^{-3})$ $(\rm{yr}^{-1})$     &1.818 $\pm$ 0.014            &1.779 $\pm$ 0.015         \\
\enddata
\label{tab:0997spo}
\end{deluxetable}

\begin{deluxetable}{lc}
\tablecolumns{2} \tablewidth{0pc} \tablecaption{\textsc{Microlens Parameters for KMT-2022-BLG-1106}} \tablehead{\colhead{Parameters} & \colhead{Standard model}} \startdata
  $\chi^2/\rm{dof}$             &7839.217/7841              \\
  $t_0-2459730$                 &7.175 $\pm$ 0.003          \\
  $u_0$ $(10^{-3})$             &5.388 $\pm$ 0.495          \\
  $t_{\rm E}$ $(\rm{days})$     &27.273 $\pm$ 1.740         \\
  $s$                           &0.979 $\pm$ 0.001          \\
  $q$ $(10^{-5})$               &8.400 $\pm$ 1.066  \\
  log $q$ (mean)                &-4.077 $\pm$ 0.058         \\
  $\alpha$ $(\rm{rad})$         &3.579 $\pm$ 0.020          \\
  $\rho$ $(10^{-4})$            &5.912 $\pm$ 0.596          \\
  $I_S$ [KMTC(03)]              &23.006 $\pm$ 0.075         \\
  $I_B$ [KMTC(03)]              &20.796 $\pm$ 0.008         \\
  $t_*$ $(\rm{hours})$          &0.387 $\pm$ 0.021         \\
  
\enddata
\label{tab:1106parms}
\end{deluxetable}

\begin{deluxetable}{lcc}
\tablecolumns{3} \tablewidth{0pc} \tablecaption{\textsc{Microlens Parameters for KMT-2022-BLG-1333}} \tablehead{\colhead{Parameters} & \colhead{Local A} & \colhead{Local B}} \startdata
  $\chi^2/\rm{dof}$             &9881.933/9882              &9893.133/9882             \\
  $t_0-2459750$                 &5.361 $\pm$ 0.080          &5.117 $\pm$ 0.074           \\
  $u_0$                         &0.550 $\pm$ 0.035          &0.386 $\pm$ 0.023           \\
  $t_{\rm E}$ $(\rm{days})$     &22.558 $\pm$ 0.935         &27.978 $\pm$ 1.135          \\
  $s$                           &0.692 $\pm$ 0.014          &0.790 $\pm$ 0.010           \\
  $q$ $(10^{-3})$               &$2.930_{-0.431}^{+0.542}$  &2.455 $\pm$ 0.262           \\
  log $q$ (mean)                &-2.531 $\pm$ 0.070         &-2.610 $\pm$ 0.045          \\
  $\alpha$ $(\rm{rad})$         &3.875 $\pm$ 0.016          &3.791 $\pm$ 0.014          \\
  $\rho$ $(10^{-2})$            &3.493 $\pm$ 0.388          &$0.909_{-0.457}^{+0.370}$   \\
  $I_S$ [KMTC(03)]              &19.582 $\pm$ 0.107         &20.140 $\pm$ 0.087          \\
  $I_B$ [KMTC(03)]              &20.054 $\pm$ 0.109         &20.624 $\pm$ 0.090  \\
  $t_*$ $(\rm{hours})$          &18.947 $\pm$ 2.130         &6.120 $\pm$ 2.854   \\
  
\enddata
\label{tab:1333parms}
\end{deluxetable}

\begin{deluxetable}{lccc}
\tablecolumns{4} \tablewidth{0pc} \tablecaption{\textsc{Static models for KMT-2022-BLG-1481}} \tablehead{\colhead{Parameters} & \colhead{Wide} & \colhead{Close A} & \colhead{Close B}} \startdata
  $\chi^2/\rm{dof}$             &8311.922/7825              &8317.141/7825               &8145.714/7825   \\
  $t_0-2459760$                 &$9.825_{-0.006}^{+0.008}$  &$9.929_{-0.021}^{+0.028}$   &9.762 $\pm$ 0.003           \\
  $u_0$ $(10^{-3})$             &3.754 $\pm$ 0.809          &5.595 $\pm$ 0.704           &3.892 $\pm$ 0.246       \\
  $t_{\rm E}$ $(\rm{days})$     &$36.379_{-6.001}^{+8.481}$ &29.225 $\pm$ 2.908          &51.400 $\pm$ 1.549         \\
  $s$                           &1.369 $\pm$ 0.021          &$0.772_{-0.017}^{+0.023}$   &0.689 $\pm$ 0.007  \\
  $q$ $(10^{-3})$               &$0.825_{-0.187}^{+0.245}$  &1.774 $\pm$ 0.257           &2.994 $\pm$ 0.288       \\
  log $q$ (mean)                &-3.084 $\pm$ 0.111         &-2.754 $\pm$ 0.064          &-2.524 $\pm$ 0.041  \\
  $\alpha$ $(\rm{rad})$         &-0.319 $\pm$ 0.042         &0.001 $\pm$ 0.055           &3.296 $\pm$ 0.006    \\
  $\rho$ $(10^{-4})$            &3.487 $\pm$ 2.205          &$2.213_{-1.332}^{+1.706}$   &16.831 $\pm$ 0.866 \\
  $I_S$ [KMTC(03)]              &23.854 $\pm$ 0.229         &23.436 $\pm$ 0.119          &24.231 $\pm$ 0.049     \\
  $I_B$ [KMTC(03)]              &20.804 $\pm$ 0.011         &20.833 $\pm$ 0.010          &20.795 $\pm$ 0.003\\
  $t_*$ $(\rm{hours})$          &0.311 $\pm$ 0.182          &$0.157_{-0.094}^{+0.119}$   &2.076 $\pm$ 0.057\\
   
\enddata
\label{tab:1481parms}
\end{deluxetable}

\begin{deluxetable}{lccccc} \rotate
  \tablecolumns{6} \tablewidth{0pc}
  \tablecaption{\textsc{2L2S models for KMT-2022-BLG-1481}}
  \tablehead{\colhead{Parameters} &
    \colhead{Wide ($u_{0,2}>0$)} &
    \colhead{Wide ($u_{0,2}<0$)} &
    \colhead{Close A ($u_{0,2}>0$)} &
    \colhead{Close A ($u_{0,2}<0$)} &
    \colhead{Close B}}
  \startdata
  $\chi^2/\rm{dof}$             &7821.879/7821               &7812.065/7821              &7826.556/7821                &7826.283/7821              &8031.579/7821\\
  $t_{0,1}-2459760$             &$9.888_{-0.018}^{+0.028}$   &$9.896_{-0.010}^{+0.015}$  &9.900 $\pm$ 0.008            &9.899 $\pm$ 0.008          &9.851 $\pm$ 0.017\\
  $u_{0,1}$ $(10^{-3})$         &8.767 $\pm$ 1.113           &$10.186_{-0.853}^{+1.100}$ &8.167 $\pm$ 0.503            &8.216 $\pm$ 0.501          &$1.661_{-0.198}^{+0.246}$\\
  $t_{\rm E}$ $(\rm{days})$     &19.481 $\pm$ 1.952          &17.252 $\pm$ 1.287         &22.050 $\pm$ 1.176           &21.938 $\pm$ 1.106         &88.371 $\pm$ 4.218\\
  $s$                           &1.320 $\pm$ 0.023           &1.307 $\pm$ 0.019          &0.755 $\pm$ 0.009            &0.754 $\pm$ 0.009          &0.800 $\pm$ 0.008\\
  $q$ $(10^{-3})$               &2.164 $\pm$ 0.397           &$2.480_{-0.278}^{+0.346}$  &2.344 $\pm$ 0.217            &2.362 $\pm$ 0.218          &$0.955_{-0.117}^{+0.157}$\\
  log $q$ (mean)                &-2.666 $\pm$ 0.081          &-2.603 $\pm$ 0.054         &-2.631 $\pm$ 0.042           &-2.627 $\pm$ 0.040         &-3.014 $\pm$ 0.061\\
  $\alpha$ $(\rm{rad})$         &$-0.214_{-0.054}^{+0.075}$  &$-0.208_{-0.029}^{+0.037}$ &$-0.125_{-0.008}^{+0.012}$   &$-0.126_{-0.008}^{+0.011}$ &$3.248_{-0.005}^{+0.007}$\\
  $\rho_1$ $(10^{-4})$          &7.372 $\pm$ 3.643           &9.564 $\pm$ 3.748          &4.317 $\pm$ 2.526            &4.342 $\pm$ 2.496           &2.547 $\pm$ 0.317\\
  $t_{0,2}-2459760$             &48.260 $\pm$ 0.381          &47.990 $\pm$ 0.303         &48.452 $\pm$ 0.344           &48.470 $\pm$ 0.322         &9.687 $\pm$ 0.010\\
  $u_{0,2}$                     &$0.159_{-0.028}^{+0.035}$   &$-0.207_{-0.046}^{+0.027}$ &$0.128_{-0.018}^{+0.025}$    &-0.128 $\pm$ 0.019         &0.002 $\pm$ 0.001\\
  $\rho_2$ $(10^{-2})$          &$2.624_{-0.783}^{+0.499}$   &3.644 $\pm$ 2.802          &$4.972_{-3.430}^{+7.290}$    &$6.156_{-2.675}^{+2.075}$  &0.037 $\pm$ 0.004\\
  $q_F$                         &0.458 $\pm$ 0.067           &$0.536_{-0.061}^{+0.086}$  &$0.374_{-0.041}^{+0.052}$    &0.374 $\pm$ 0.051          &$0.252_{-0.030}^{+0.039}$\\
  $I_S$ [KMTC(03)]              &22.596 $\pm$ 0.157          &$22.381_{-0.147}^{+0.105}$ &22.721 $\pm$ 0.075           &22.716 $\pm$ 0.074         &24.806 $\pm$ 0.054\\
  $I_B$ [KMTC(03)]              &20.983 $\pm$ 0.035          &$21.038_{-0.028}^{+0.046}$ &20.958 $\pm$ 0.015           &20.959 $\pm$ 0.015         &20.788 $\pm$ 0.002\\
  $I_{S,2}$ [KMTC(03)]          &23.859 $\pm$ 0.231          &$23.529_{-0.239}^{+0.165}$ &24.137 $\pm$ 0.162           &24.131 $\pm$ 0.168         &26.541 $\pm$ 0.135\\
  $t_{*,1}$ $(\rm{hours})$      &0.346 $\pm$ 0.166           &$0.393_{-0.168}^{+0.135}$  &0.228 $\pm$ 0.134            &0.229 $\pm$ 0.133          &0.540 $\pm$ 0.046\\
  $t_{*,2}$ $(\rm{hours})$      &11.986 $\pm$ 3.192          &15.046 $\pm$ 11.451        &$26.436_{-18.233}^{+39.967}$ &31.910 $\pm$ 13.035        &0.787 $\pm$ 0.075 \\
  
\enddata
\label{tab:14812L2S}
\end{deluxetable}

\begin{deluxetable}{lc}
  \tablecolumns{2} \tablewidth{0pc}
  \tablecaption{\textsc{3L1S model for KMT-2022-BLG-1481}}
  \tablehead{\colhead{Parameters} &
    \colhead{} }
  \startdata
  $\chi^2/\rm{dof}$             &7976.296/7822               \\
  $t_{0}-2459760$               &9.864 $\pm$ 0.007   \\
  $u_{0}$                       &0.033 $\pm$ 0.003           \\
  $t_{\rm E}$ $(\rm{days})$     &$10.304_{-0.557}^{+0.701}$          \\
  $s_1$                         &3.956 $\pm$ 0.214           \\
  $q_1$ $(10^{-3})$             &0.247 $\pm$ 0.069           \\
  $\alpha$ $(\rm{rad})$         &0.081 $\pm$ 0.010  \\
  $\rho$ $(10^{-4})$            &53.902 $\pm$ 6.258           \\
  $s_{2}$                       &0.775 $\pm$ 0.021          \\
  $q_{2}$ $(10^{-3})$           &9.491 $\pm$ 1.311  \\
  $\psi$ $(10^{-2})$            &3.173 $\pm$ 0.032   \\
  $I_S$ [KMTC(03)]              &21.979 $\pm$ 0.118          \\
  $I_B$ [KMTC(03)]              &21.164 $\pm$ 0.055          \\
  $t_{*}$ $(\rm{hours})$        &$1.347_{-0.152}^{+0.121}$           \\
\enddata
\label{tab:14813L1S}
\end{deluxetable}

\begin{deluxetable}{lcccc}
	\tablecolumns{5} \tablewidth{0pc} \tablecaption{\textsc{Parallax+orbital motion models for KMT-2022-BLG-1481}} 
	\tablehead{ \colhead{Parameters} & \colhead{Wide ($u_0>0$)}&	\colhead{Wide ($u_0<0$)}&\colhead{Close B ($u_0>0$)} &\colhead{Close B ($u_0<0$)}
		} \startdata
  $\chi^2/\rm{dof}$                    &7893.015/7821              &7890.050/7821               &7887.575/7821               &7896.803/7821  \\
  $t_0-2459760$                        &9.922 $\pm$ 0.007          &9.856 $\pm$ 0.006           &9.802 $\pm$ 0.005           &9.848 $\pm$ 0.007 \\
  $u_0$ $(10^{-3})$                    &6.284 $\pm$ 0.238          &-5.867 $\pm$ 0.307          &8.967 $\pm$ 0.757           &-7.505 $\pm$ 0.761\\
  $t_{\rm E}$ $(\rm{days})$            &26.605 $\pm$ 0.523         &$26.540_{-0.967}^{+1.248}$  &26.047 $\pm$ 1.326          &$29.634_{-1.963}^{+2.742}$ \\
  $s$                                  &1.346 $\pm$ 0.020          &1.351 $\pm$ 0.029           &0.696 $\pm$ 0.010           &0.757 $\pm$ 0.009    \\
  $q$ $(10^{-3})$                      &1.997 $\pm$ 0.137          &1.306 $\pm$ 0.110           &7.100 $\pm$ 0.762           &4.868 $\pm$ 0.660  \\
  log $q$ (mean)                       &-2.699 $\pm$ 0.029         &-2.883 $\pm$ 0.037          &-2.148 $\pm$ 0.046          &-2.314 $\pm$ 0.057 \\
  $\alpha$ $(\rm{rad})$                &-0.080 $\pm$ 0.014         &0.293 $\pm$ 0.021           &3.488 $\pm$ 0.019           &2.539 $\pm$ 0.027 \\
  $\rho$ $(10^{-4})$                   &$2.009_{-1.336}^{+2.221}$  &$5.927_{-4.838}^{+7.315}$   &38.437 $\pm$ 2.381          &33.763 $\pm$ 2.879\\
  $\pi_{\rm{E},\it{N}}$                &$1.054_{-0.190}^{+0.237}$  &-5.114 $\pm$ 0.296          &$-2.209_{-0.154}^{+0.248}$  &2.464 $\pm$ 0.276  \\
  $\pi_{\rm{E},\it{E}}$                &-2.462 $\pm$ 0.155         &-3.241 $\pm$ 0.279          &-4.344 $\pm$ 0.257          &-4.971 $\pm$ 0.323  \\
  $ds/dt$ $(\rm{yr}^{-1})$             &4.162 $\pm$ 0.310          &3.680 $\pm$ 0.442           &-0.765 $\pm$ 0.224          &-0.944 $\pm$ 0.198\\
  $d\alpha/dt$ $(\rm{yr}^{-1})$        &$1.940_{-0.286}^{+0.360}$  &-6.944 $\pm$ 0.500          &-2.703 $\pm$ 0.426          &$7.470_{-0.428}^{+0.319}$ \\
  $I_S$ [KMTC(03)]                     &23.362 $\pm$ 0.034         &23.438 $\pm$ 0.050          &23.345 $\pm$ 0.069          &23.483 $\pm$ 0.096    \\
  $I_B$ [KMTC(03)]                     &20.868 $\pm$ 0.005         &20.849 $\pm$ 0.006          &20.868 $\pm$ 0.007          &20.860 $\pm$ 0.007    \\
  $t_*$ $(\rm{hours})$                 &$0.128_{-0.085}^{+0.142}$  &$0.390_{-0.319}^{+0.427}$   &2.402 $\pm$ 0.071           &2.402 $\pm$ 0.060  \\
  $\beta$ $(\theta_*\equiv0.3\muas)$   &$0.284_{-0.184}^{+0.288}$  &0.716 $\pm$ 0.541           &0.066 $\pm$ 0.017           &$0.441_{-0.053}^{+0.071}$      \\
\enddata
\label{tab:1481par}
\end{deluxetable}

\begin{deluxetable}{lrrrrr}
\tablecolumns{7} \tablewidth{0pc}
\tablecaption{\textsc{CMD Parameters for Five 2022 Planet Candidates}}
\tablehead{\colhead{Parameter} &
\colhead{KB220010} &
\colhead{KB220997} &
\colhead{KB221106} &
\colhead{KB221333} &
\colhead{KB221481}} 
\startdata
$(V-I)_{\rm s}$    & 2.47$\pm$0.12 & 1.91$\pm$0.04   & 2.83$\pm$0.15  & 2.31$\pm$0.08 & 2.68$\pm$0.08\\ 
$(V-I)_{\rm cl}$   & 2.04$\pm$0.04 & 2.50$\pm$0.04  & 1.89$\pm$0.03 & 2.26$\pm$0.04 & 2.56$\pm$0.03\\ 
$(V-I)_{\rm cl,0}$  & 1.06           & 1.06         & 1.06           & 1.06          & 1.06 \\
$(V-I)_{\rm s,0}$   & 1.49$\pm0.13$ & 0.47$\pm$0.06 & 2.00$\pm$0.15& 1.11$\pm$0.09 & 1.18$\pm$0.09\\ 
$I_{\rm s}$        & 24.28$\pm$0.04 & 19.25$\pm$0.04 & 23.11$\pm$0.02 &19.49$\pm$0.11 & 22.29$\pm$0.12\\ 
$I_{\rm cl}$       & 15.60$\pm$0.05 & 16.10$\pm$0.04 & 15.42$\pm$0.04 &15.70$\pm$0.05 &16.15$\pm$0.04\\ 
$I_{\rm cl,0}$     & 14.38          & 14.43         & 14.38          & 14.37         & 14.36\\ 
$I_{\rm s,0}$      & 23.06$\pm$0.07 & 17.58$\pm$0.06 & 22.07$\pm$0.05 & 18.16$\pm$0.12 &20.50$\pm$0.13\\
$\theta_*$ ($\muas$)& 0.157$\pm$0.021&$0.747\pm$0.059&0.304$\pm$0.025& 1.148$\pm$0.173&0.424$\pm$0.042\\ 
\enddata
\tablecomments{Event names are abbreviations, e.g., KB220010 for KMT-2022-BLG-0010.
$[(V-I),I]_S$ and $[(V-I),I]_{\rm cl}$ are based on calibrated OGLE-III
photometry for all five events.
}
\label{tab:cmd}
\end{deluxetable}

\begin{deluxetable}{lccccccc}
\tablecolumns{8} 
\tablewidth{0pc}\tablecaption{\textsc{Physical properties}} 
\tablehead{\colhead{Event} & \multicolumn{4}{c}{Physical Properties} & \colhead{} &
\multicolumn{2}{c}{Relative Weights}\\
\cline{7-8} \colhead{Models}&\colhead{$M_{\rm host}$ $[M_\sun]$} &\colhead{$M_{\rm planet}$} 
&\colhead{$D_{\rm L}$ [kpc]} &\colhead{$a_\bot$ [au]} &  &
\colhead{Gal.Mod.} & \colhead{$\chi^2$}} \startdata
 KB220010  \\
 Standard &0.64 $\pm$ 0.28  &3.23 $\pm$ 1.41 $[M_J]$  &3.33 $\pm$ 1.24  &$2.70_{-0.85}^{+0.68}$   &&--- &---\\[1ex]
 \cline{1-8}\\[-1ex]
  KB220997  \\
 SPO ($u_0<0$) &$0.42_{-0.06}^{+0.08}$  &$0.15_{-0.02}^{+0.03}$ $[M_J]$  &$3.57_{-0.31}^{+0.43}$  &$2.00_{-0.22}^{+0.15}$   &&--- &---\\[1ex]
  \cline{1-8}\\[-1ex]
 KB221106  \\
 Standard &0.54 $\pm$ 0.30  &15.01 $\pm$ 8.27 $[M_\earth]$  &$5.79_{-1.69}^{+1.02}$  &$2.66_{-0.75}^{+0.60}$   &&--- &---\\[1ex]
   \cline{1-8}\\[-1ex]
 KB221333  \\
 Local A &$0.03_{-0.01}^{+0.05}$  &$0.09_{-0.04}^{+0.15}$ $[M_J]$  &7.85 $\pm$ 0.83  &0.22 $\pm$ 0.04   &&0.057 &1.000\\
 Local B &$0.39_{-0.25}^{+0.38}$  &$1.01_{-0.64}^{+0.98}$ $[M_J]$  &$6.25_{-1.85}^{+1.16}$  &1.69 $\pm$ 0.71   &&1.000 &0.004\\
         
 \enddata
 \label{tab:physall}
\end{deluxetable}

\begin{deluxetable}{lccrrrrl}
\tablecolumns{8} \tablewidth{0pc}
\tablecaption{\textsc{KMT AnomalyFinder Planets for 2022}}
\tablehead{\colhead{Event Name} & 
\colhead{$\log q$} &
\colhead{$s$} &
\colhead{$K_{S,0}$} &
\colhead{$K_{L,0}$} &
\colhead{$\Delta K_{0}$} &
\colhead{$\mu_\rel$} &
\colhead{Reference}
}
\startdata
MB22249$^A$&$-4.12$ & 1.09 & 17.82 & 19.46 &$   1.64$ &{\bf  2.0}  & \citet{kb220874} \\
KB221106  &$-4.08$ & 0.98 & 20.15 & 19.46 &$  -0.68$ &$  6.8$     & This Work        \\
KB220440  &$-4.06$ & 0.64 & 17.91 & 18.42 &$   0.51$ &$> 5.0$     & \citet{kb220440} \\
KB220475  &$-3.75$ & 0.94 & 16.35 & 20.36 &$   4.02$ &$  6.9$     & \citet{kb220475} \\
KB220997  &$-3.45$ & 0.76 & 17.08 & 19.10 &$   2.02$ &$  3.0$     & This Work        \\
KB221480  &$-3.37$ & 1.02 & 15.30 & 22.41 &$   7.11$ &$  1.9$     & \citet{kb220475} \\
KB221923 & $-3.25$ & $0.54$ &17.56&        &      &$>6.0$& Terry+ in prep\\
MB22563$^B$&$-3.09$ & 0.89 & 17.48 & 20.04 &$   2.57$ &{\bf  6.6}  & \citet{kb222681} \\
KB221818c &$-2.94$ & 0.20 & 16.64 & 18.70 &$   2.07$ &$  3.5$     & \citet{kb221818} \\
KB222076  &$-2.90$ & 1.14 & 18.58 & 18.69 &$   0.11$ &$  6.5$     & \citet{kb221790} \\
KB221790  &$-2.55$ & 0.98 & 18.13 & 19.49 &$   1.36$ &$  4.2$     & \citet{kb221790} \\
KB221333  &$-2.61$ & 0.79 & 16.74 & 20.49 &$   3.76$ &{\bf  4.5}  & This Work        \\
KB221818b &$-2.32$ & 0.70 & 16.64 & 18.70 &$   2.07$ &$  3.5$     & \citet{kb221818} \\
KB220010  &$-2.32$ & 0.86 & 21.33 & 17.70 &$  -3.64$ &$  3.8$     & This Work        \\
KB221787  &$-1.82$ & 0.70 & 14.13 & 20.70 &$   6.57$ &$  2.4$     & \citet{kb221787} \\
\hline
MB22033$^C$&$-4.14$ & 0.90 & 15.69 & 17.09 &$   1.40$ &{\bf  5.8}  & \citet{mb22033 } \\
KB220954  &$-3.64$ & 1.30 & 18.31 & 24.04 &$   5.73$ &$  0.6$     & \citet{kb220954} \\
KB220371  &$-3.41$ & 0.94 & 19.12 & 19.41 &$   0.30$ &$  1.4$     & \citet{kb220371} \\
KB220303  &$-2.88$ & 1.61 & 13.69 & 20.71 &$   7.02$ &$  2.8$     & \citet{kb220303} \\
KB221013  &$-2.80$ & 1.07 & 17.42 & 22.38 &$   4.96$ &$  1.4$     & \citet{kb220371} \\
KB220732  &$-2.70$ & 0.81 & 13.57 & 19.78 &$   6.21$ &$  8.3$     & \citet{kb221787} \\
MB22091$^D$&$-2.36$ & 1.00 & 16.85 & 17.70 &$   0.84$ &$> 6.6$     & \citet{mb22091 } \\
KB221551  &$-2.28$ & 0.88 & 16.36 & 19.84 &$   3.49$ &$  6.9$     & \citet{kb221551} \\
KB221852  &$-2.06$ & 0.67 & 15.99 & 20.91 &$   4.92$ &$  2.8$     & \citet{kb221787} \\
\hline
\enddata
\tablecomments{Event names are abbreviations for, e.g.,
  MOA-2022-BLG-249 and KMT-2022-BLG-1106.  Prime field planets (above the
  line) are complete, but Subprime field planets are not. KB221818b,c is
  a two-planet system.
A: KB220874.
B: KB222681.
C: KB220118.
D: KB220114.
}
\label{tab:all2022events}
\end{deluxetable}

\clearpage

\begin{figure}
\plotone{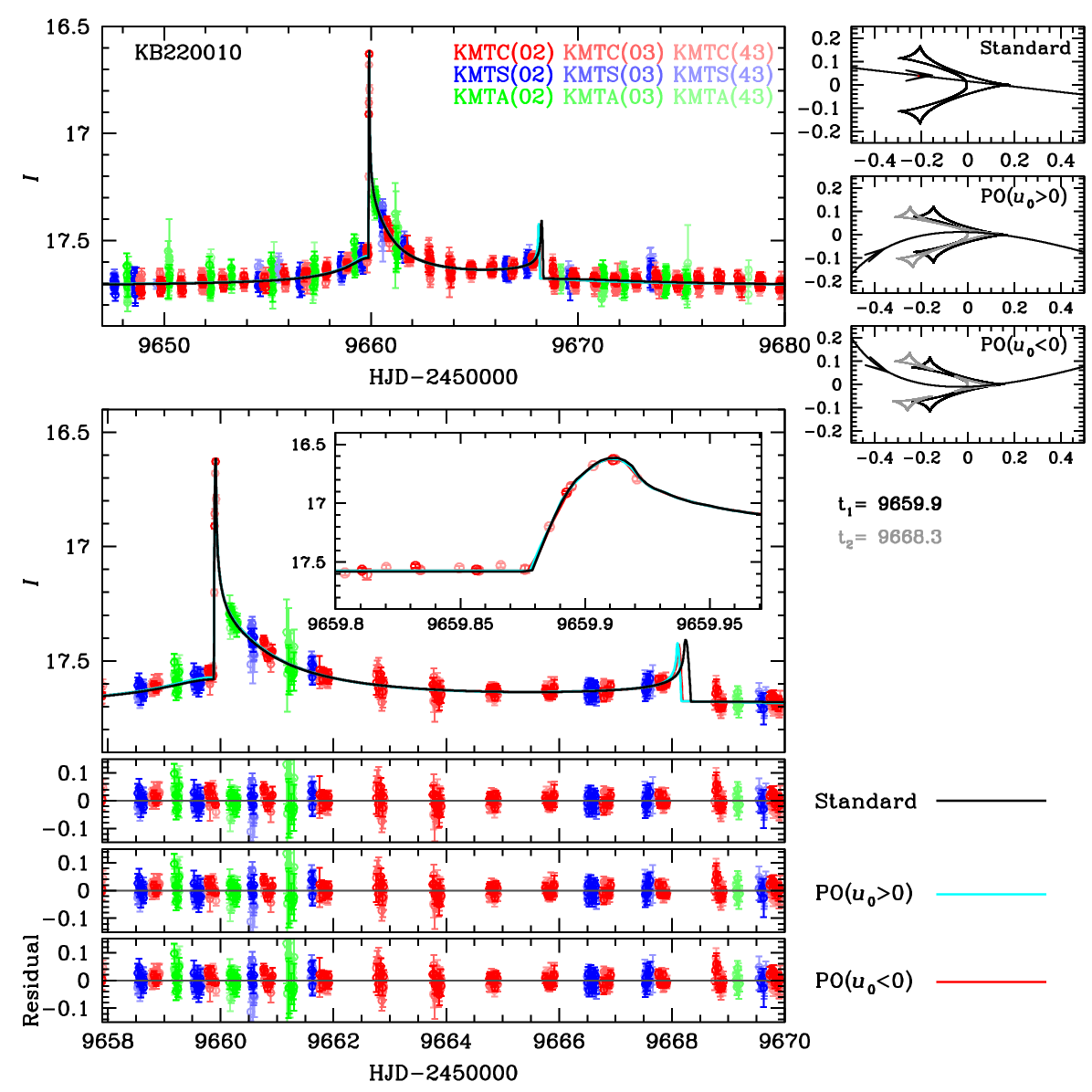}
\caption{Light curve and models for KMT-2022-BLG-0010.  
}
\label{fig:0010lc}
\end{figure}

\begin{figure}
\plotone{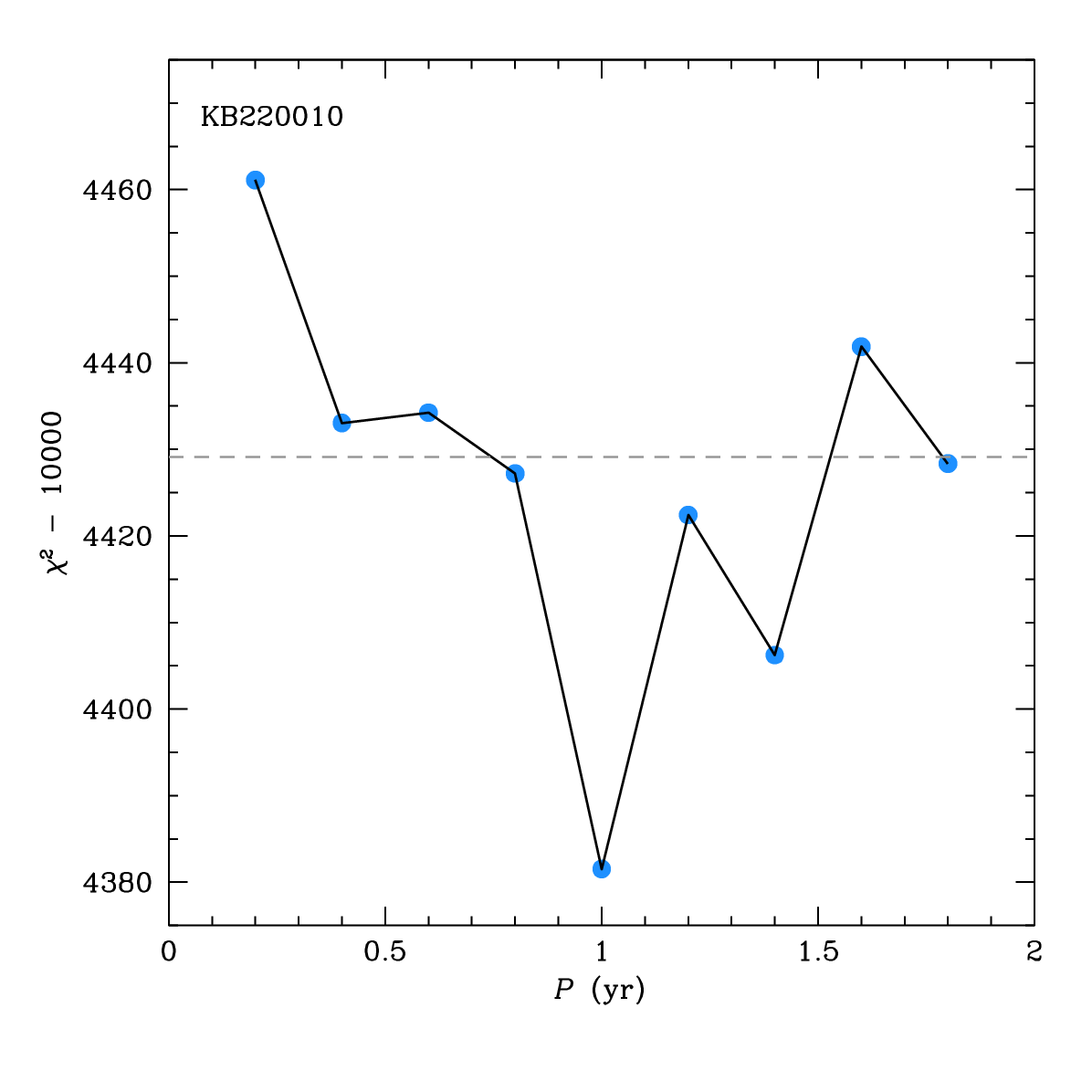}
\caption{$\chi^2$ as a function of xallarap period, $P_\xi$ for
  KMT-2022-BLG-0010.  The dashes line shows $\chi^2$(parallax).
}
\label{fig:0010xal}
\end{figure}

\begin{figure}
\plotone{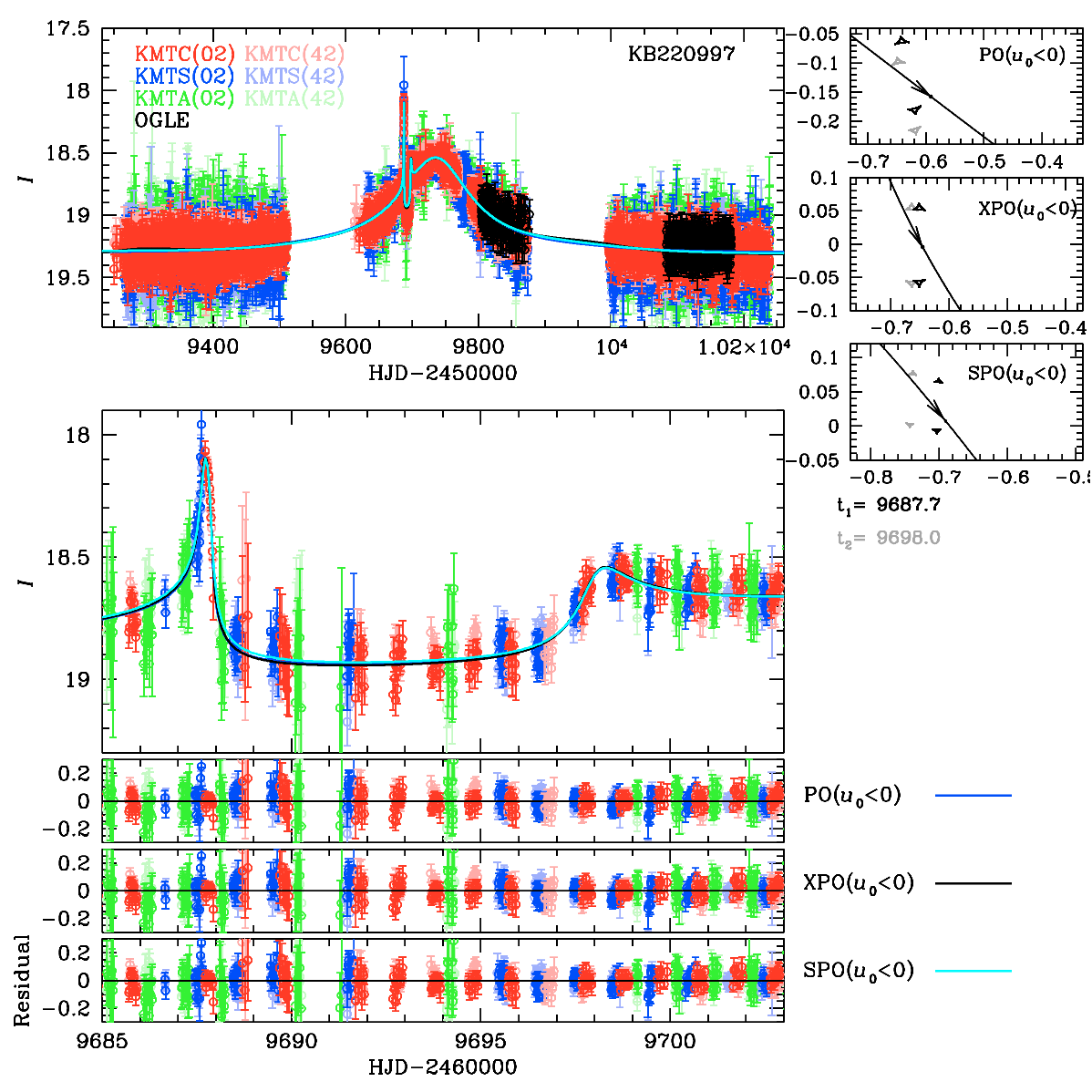}
\caption{Light curve and models for KMT-2022-BLG-0997.
  We show only the three $u_0<0$ models to avoid clutter and because this
  subset contains the ultimately adopted (SPO) model.
}
\label{fig:0997lc}
\end{figure}

\begin{figure}
\plotone{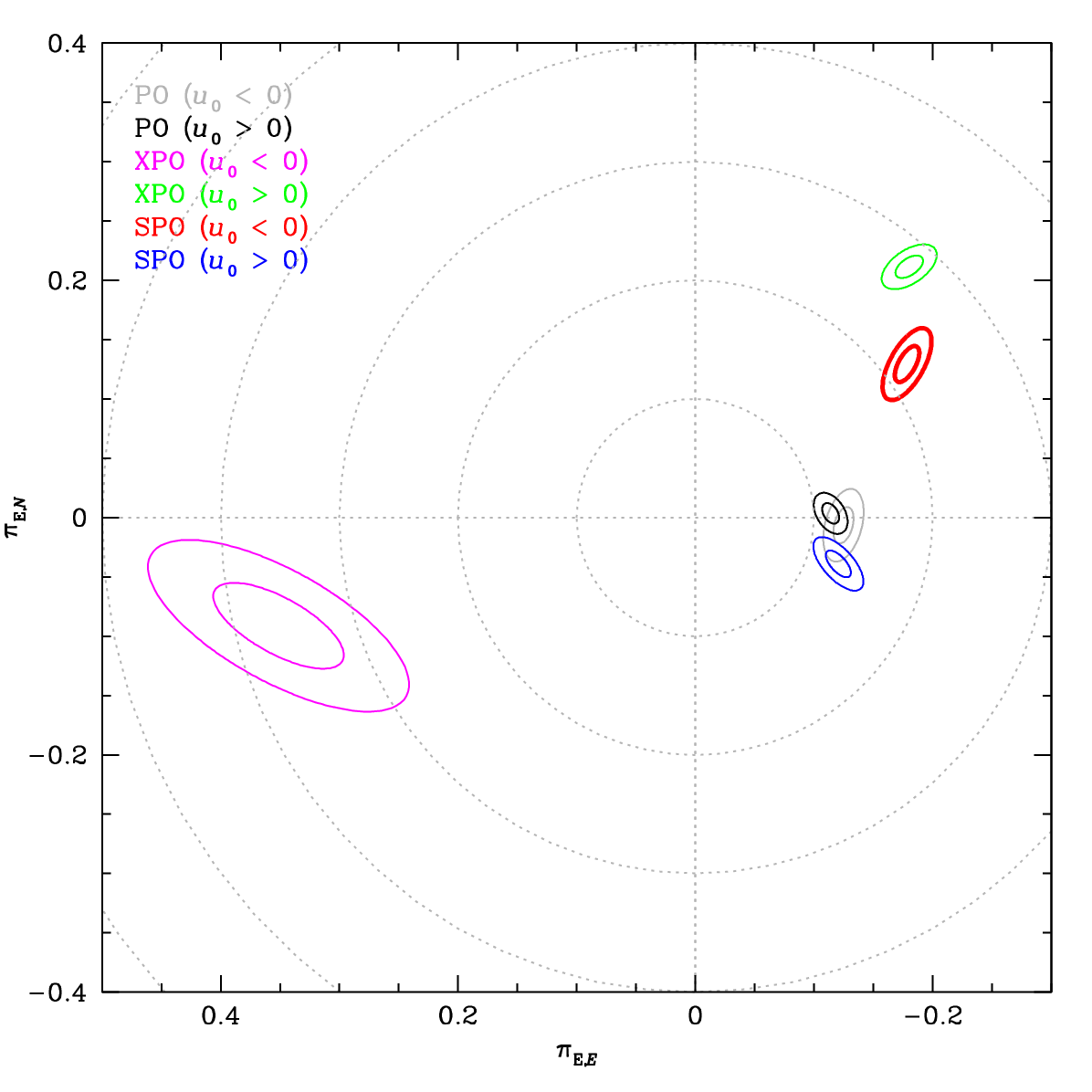}
  \caption{Microlens parallax ($\bpi_\e$) measurement for KMT-2022-BLG-0997
    for the three classes of models (PO, XPO, and SPO) and both chiralities
    ($u_0>0$ and $u_0<0$).  Parallaxes are represented by 1-$\sigma$ and
    2-$\sigma$ Gaussian contours rather than the traditional scatter plots
    to allow all six to be depicted on the same parameter plane.  The
    adopted solution is shown in boldface (red).
}
\label{fig:0997par}
\end{figure}

\begin{figure}
\plotone{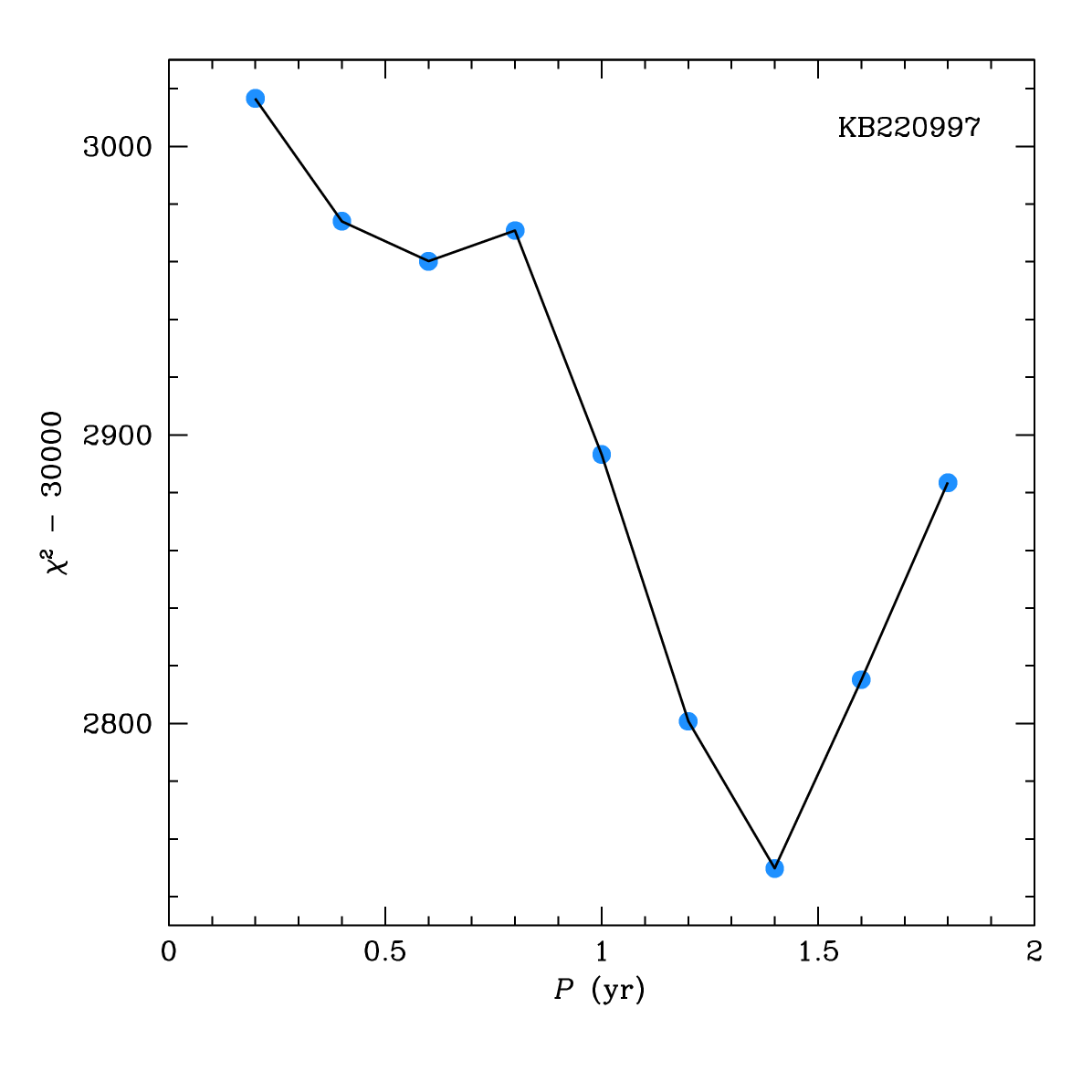}
  \caption{Xallarap versus Period for KMT-2022-BLG-0997.
}
\label{fig:0997xal}
\end{figure}

\begin{figure}
\plotone{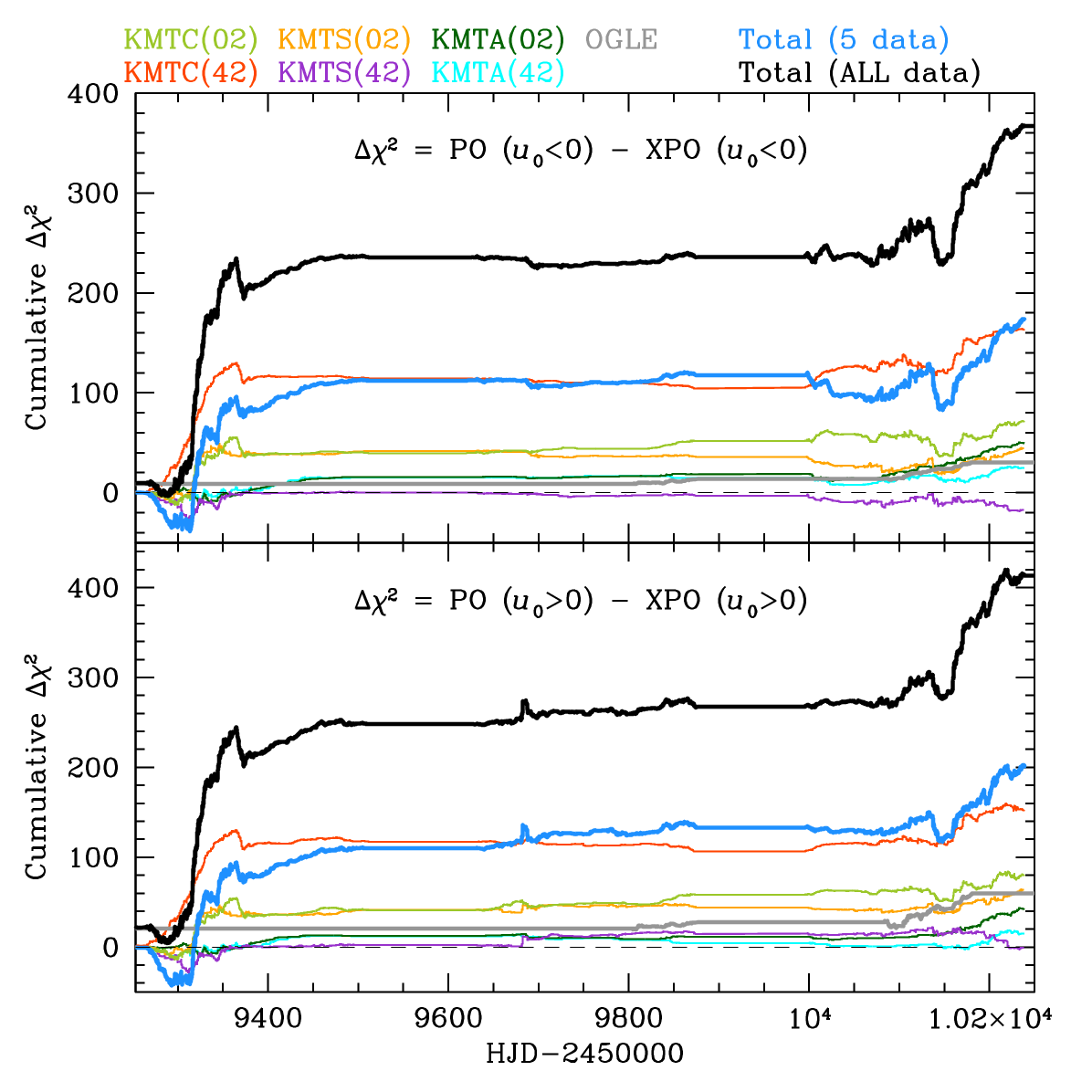}
\caption{Cumulative $\Delta\chi^2\equiv \chi^2({\rm PO})-\chi^2({\rm XPO})$
  as a function of time, for each observatory/field combination.
  Note that KMTC42 (red) shows a qualitatively similar form as the other
  curves, but with about 5 times larger ``sensitivity'', so that it
  is equal to the sum of the rest (blue).
}
\label{fig:0997poxpo}
\end{figure}

\begin{figure}
\plotone{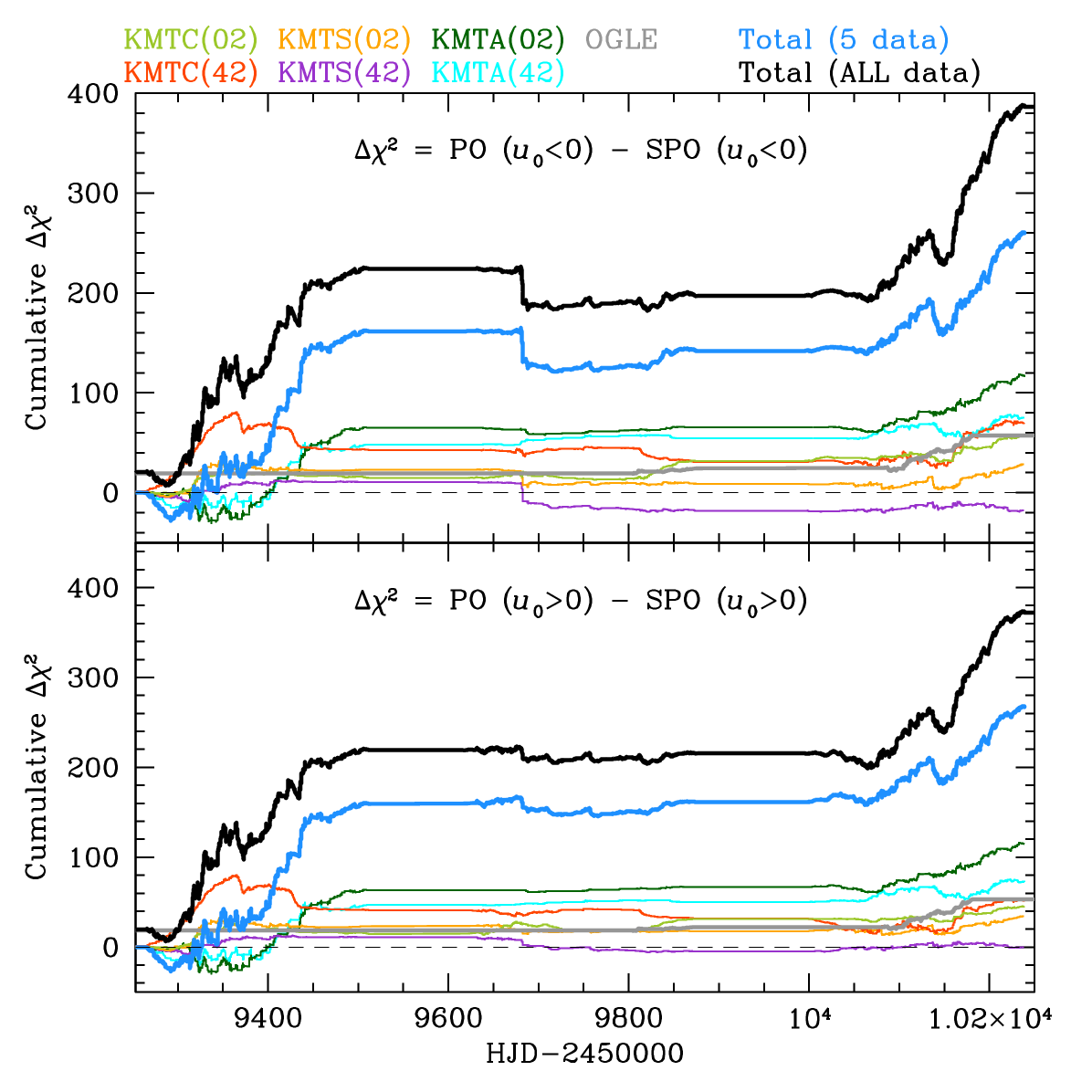}
\caption{Cumulative $\Delta\chi^2\equiv \chi^2({\rm PO})-\chi^2({\rm SPO})$
  as a function of time, for each observatory/field combination.
  Compare to Figure~\ref{fig:0997poxpo}.
  Note that in this case, KMTC42 (red) behaves like the other
  curves, and therefore lies well below the sum of the rest (blue).
}
\label{fig:0997pospo}
\end{figure}

\begin{figure}
\plotone{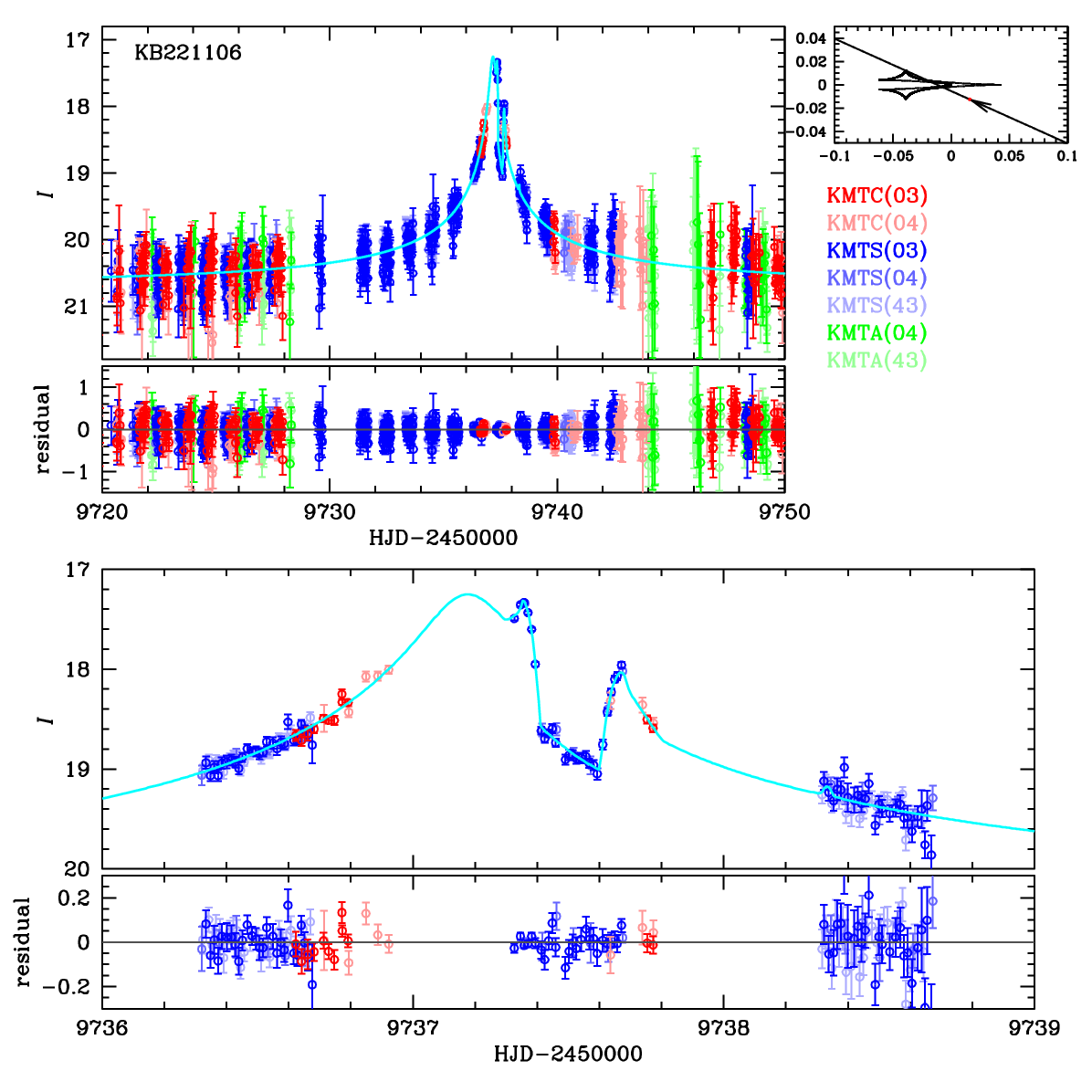}
\caption{Light curve and model for KMT-2022-BLG-1106.  
}
\label{fig:1106lc}
\end{figure}

\begin{figure}
\plotone{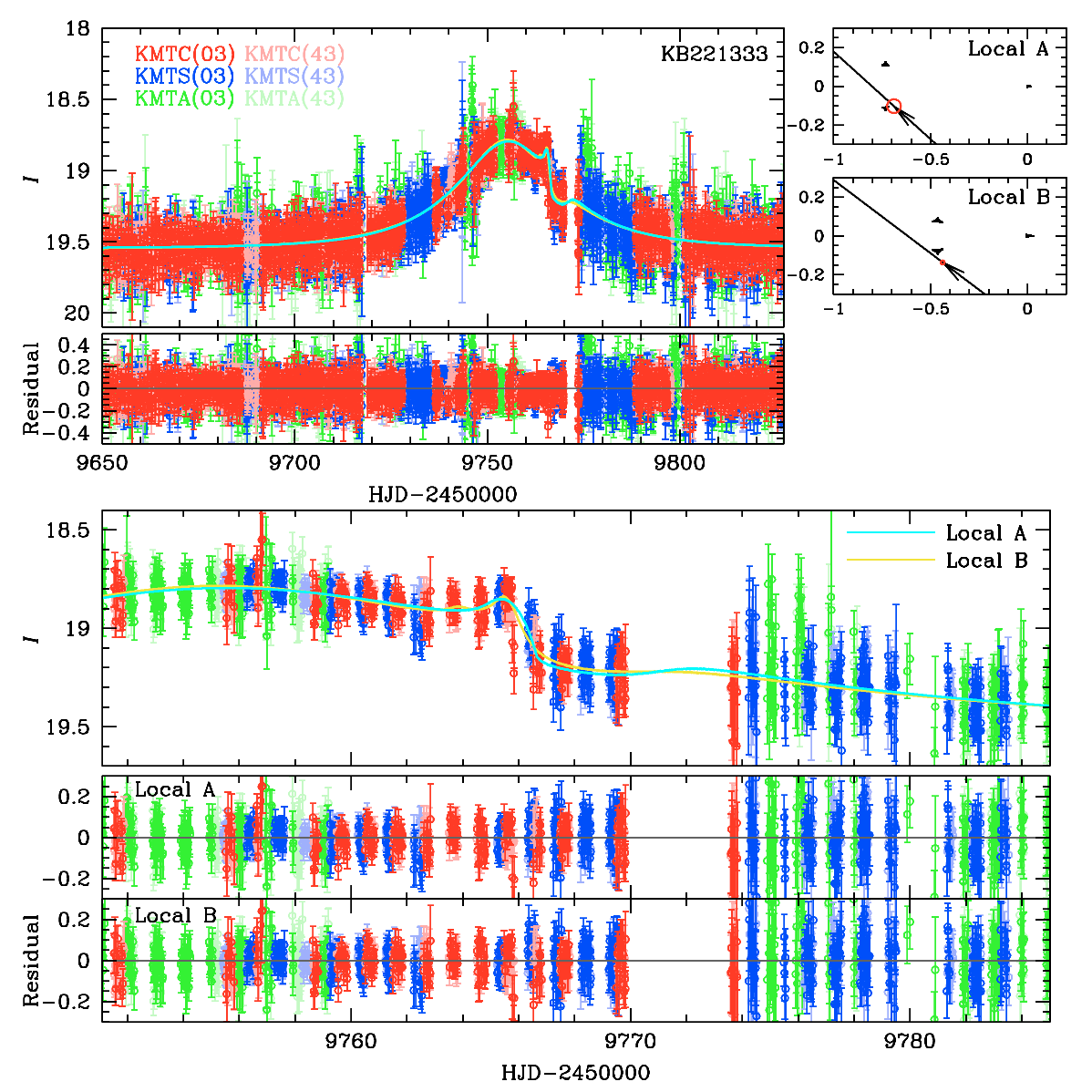}
\caption{Light curve and models for KMT-2022-BLG-1333.  Although not
  obvious from the residuals, Local A has a better fit by $\Delta\chi^2=11$.
  However, Local B represents a more likely physical system.  See
  Section~\ref{sec:phys-kb221333}.
}
\label{fig:1333lc}
\end{figure}

\begin{figure}
\plotone{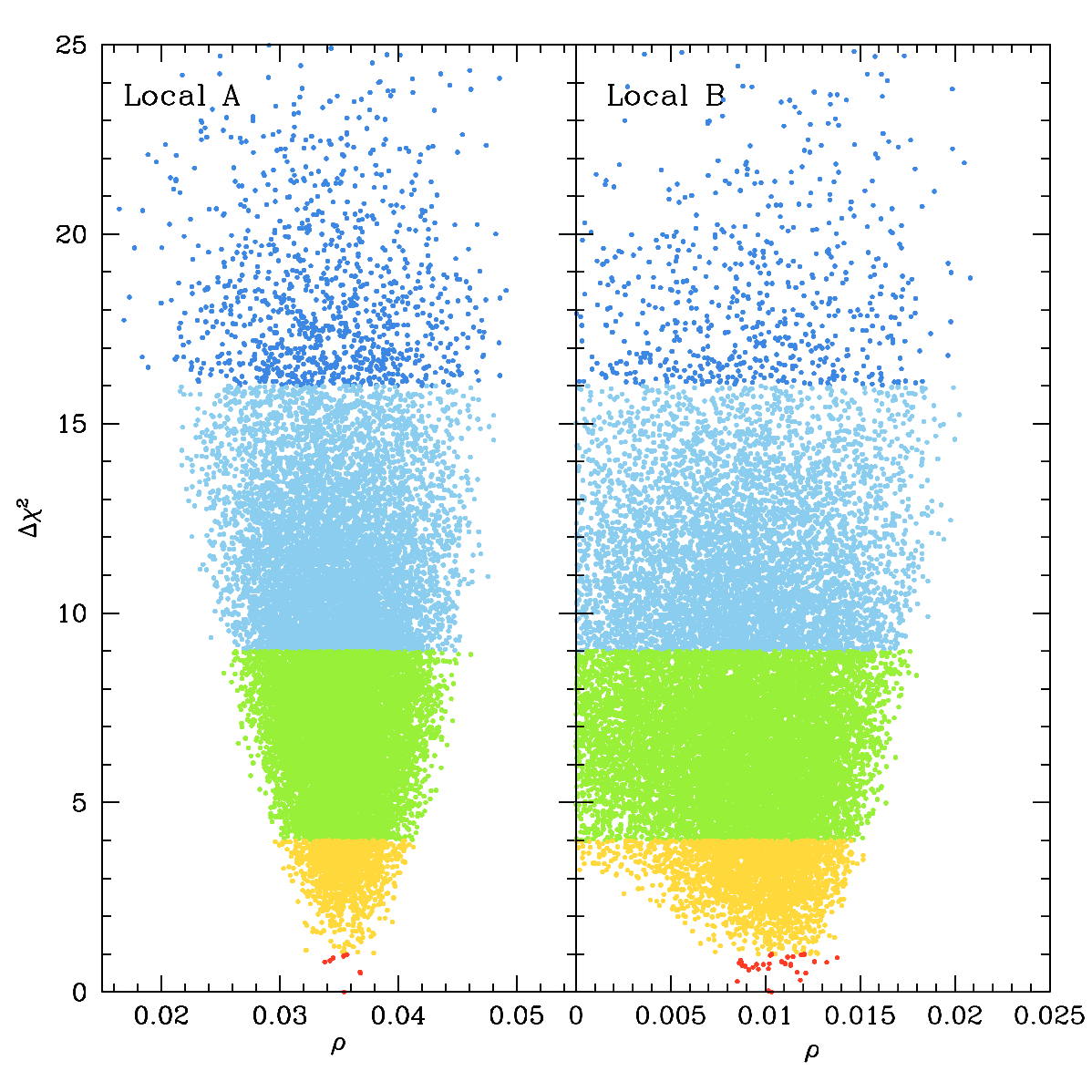}
  \caption{Scatter plots of $\Delta\chi^2$ versus $\rho$ for the
    Locals A and B of KMT-2022-BLG-1333.  
}
\label{fig:1333rho}
\end{figure}

\begin{figure}
\plotone{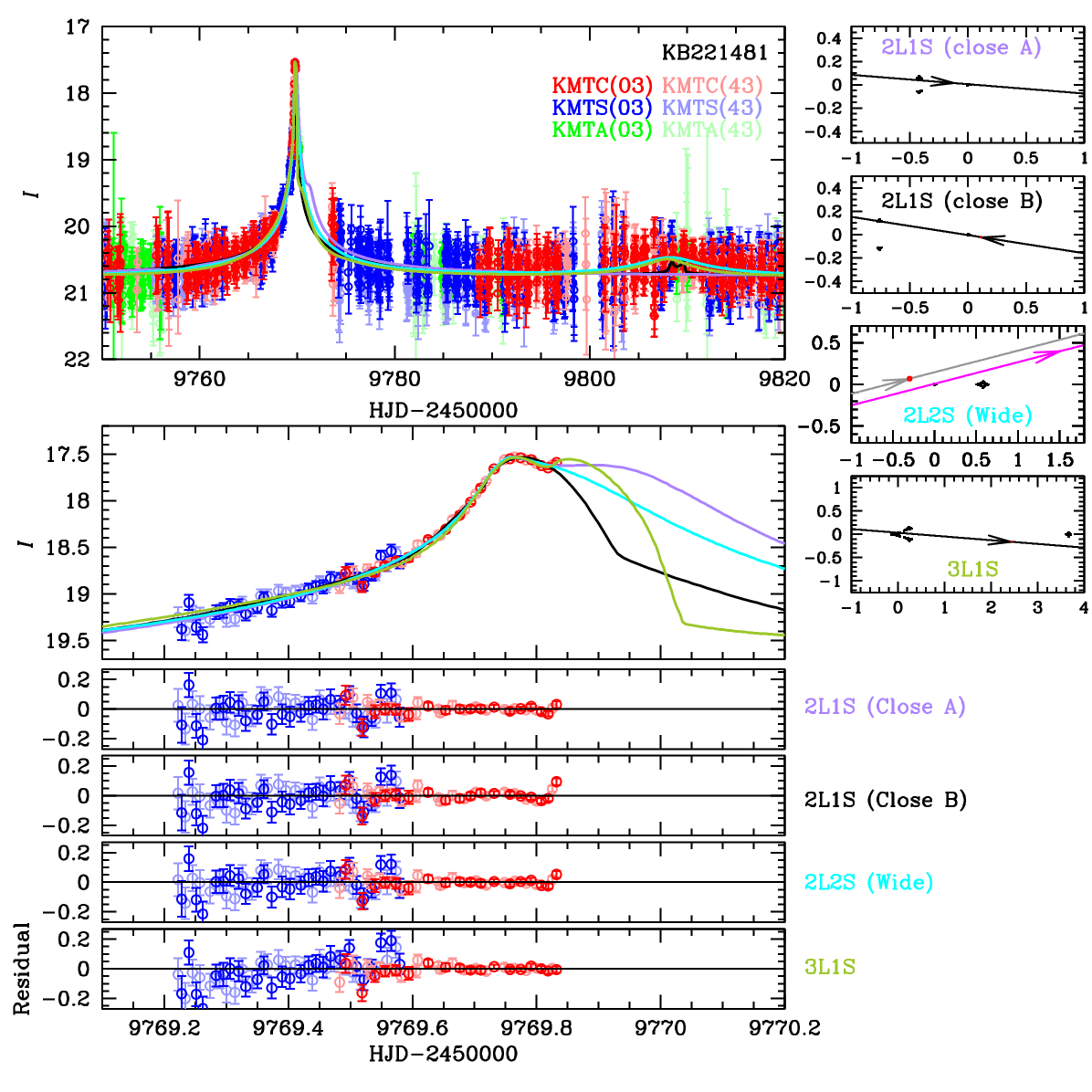}
\caption{Light curve and models for KMT-2022-BLG-1481.  The upper
  panel shows the full lightcurve, including a bump occurring $\sim
  36\,$day after peak.  The lower panel is a zoom of the peak region.
  The post-peak data gap is due to scattered light that corrupted
  nearly all of the KMTA images.  See text.  Four models are shown:
  2L1S (Close A), 2L1S (Close B), 2L2S (Wide), and 3L1S.  The first
  does not match the bump at all.  The second has a ``positive
  excursion'' near the bump but does not really match it, while the
  last two do approximately match the bump.  However, 2L2S (wide) only
  matches the bump due to its second source, whereas 2L1S (wide) (magenta)
  behaves similarly to 2L1S (Close A).
}
\label{fig:1481lc}
\end{figure}

\begin{figure}
\plotone{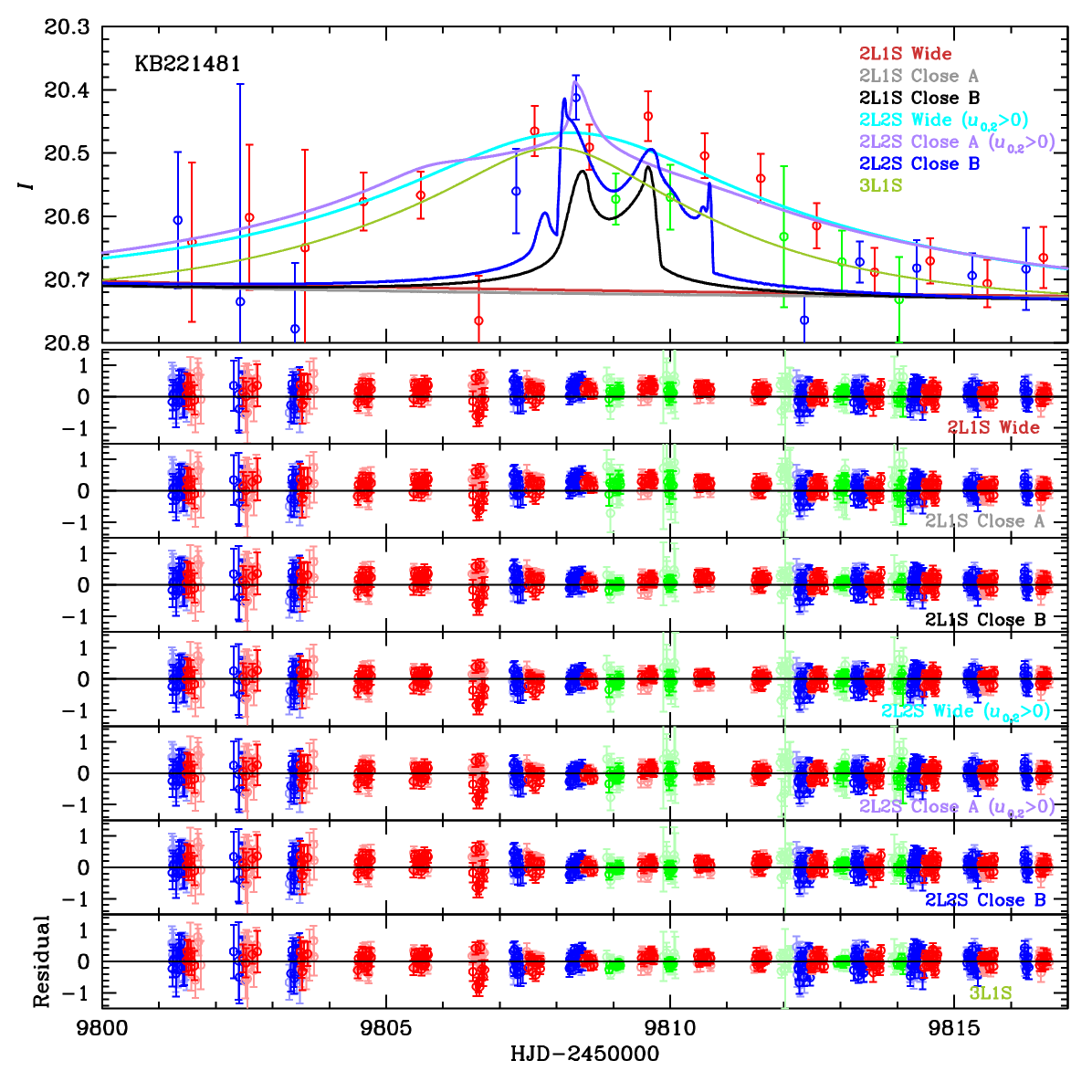}
\caption{Zoom of the late-time bump that is shown in
  Figure~\ref{fig:1481lc}.  In the main panel, the data are binned by
  day (separately for each observatory), while the individual data points
  are shown in the residuals for each model, in the lower panels.
  The binned data make clear that the bump is broad and relatively smooth,
  whereas the only 2L1S model with a positive deviation in this region is much
  more compact.
}
\label{fig:1481base}
\end{figure}

\begin{figure}
\plotone{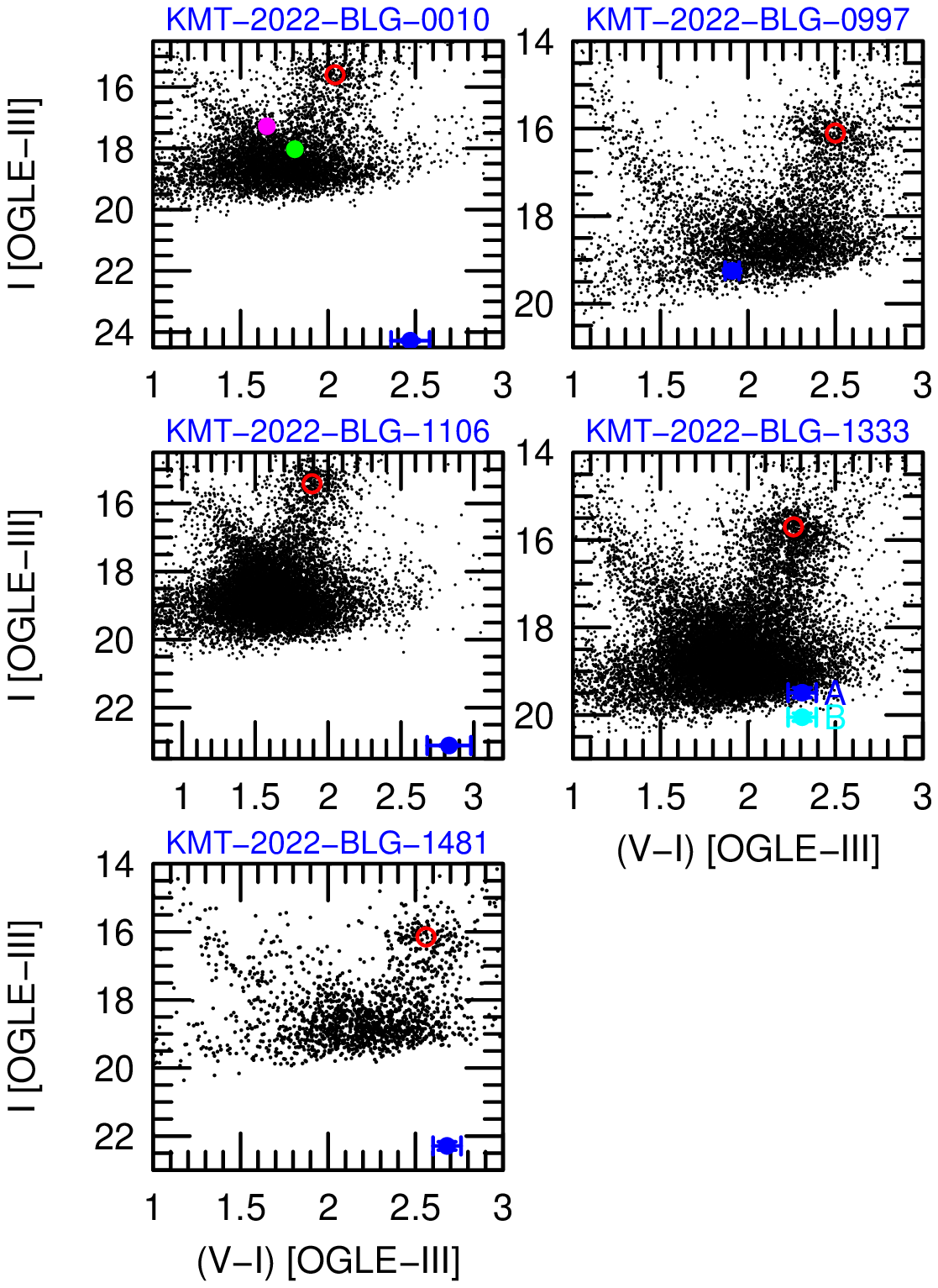}
\caption{CMDs for all five events, with the
  red-clump centroid (red) and source position (blue).
  For KMT-2022-BLG-0010, the ``baseline object'' (magenta)
  which triggered the original alert, is well-separated from the event,
   including its blended light (green), but may be a 
  companion to the host.  For KMT-2022-BLG-1333, two possible source positions
  are shown: ``A'' is preferred by the light-curve fit, while ``B'' is
  preferred by the Galactic model.
}
\label{fig:cmd}
\end{figure}

\begin{figure}
\plotone{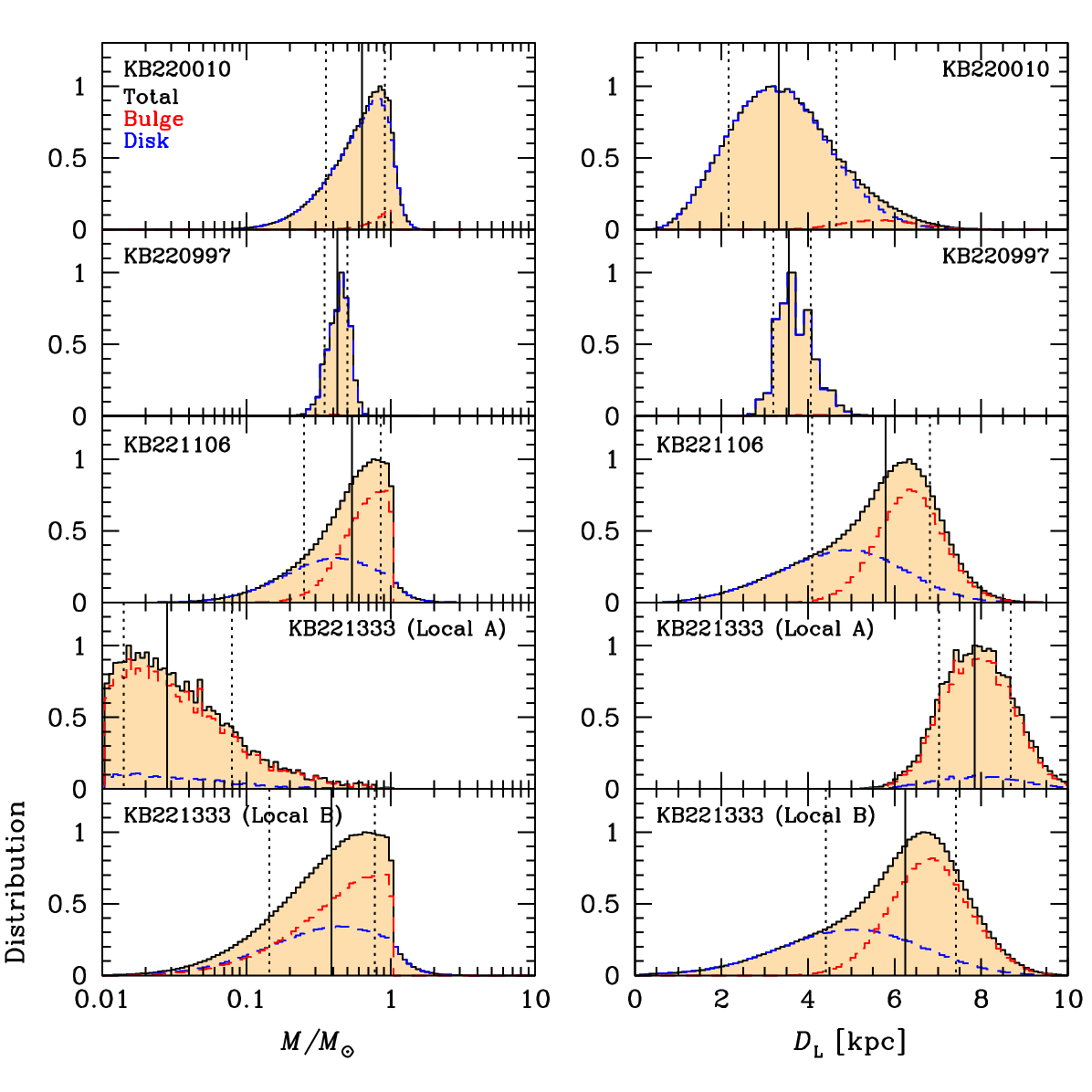}
\caption{Histograms of the Bayesian posteriors of the host mass (left) and
  system distance (right) for the four confirmed planets analyzed in this work.
  For KMT-2022-BLG-1333, the two solution, Local A and Local B are treated
  equally.  See text.}
\label{fig:hist}
\end{figure}

\begin{figure}
\plotone{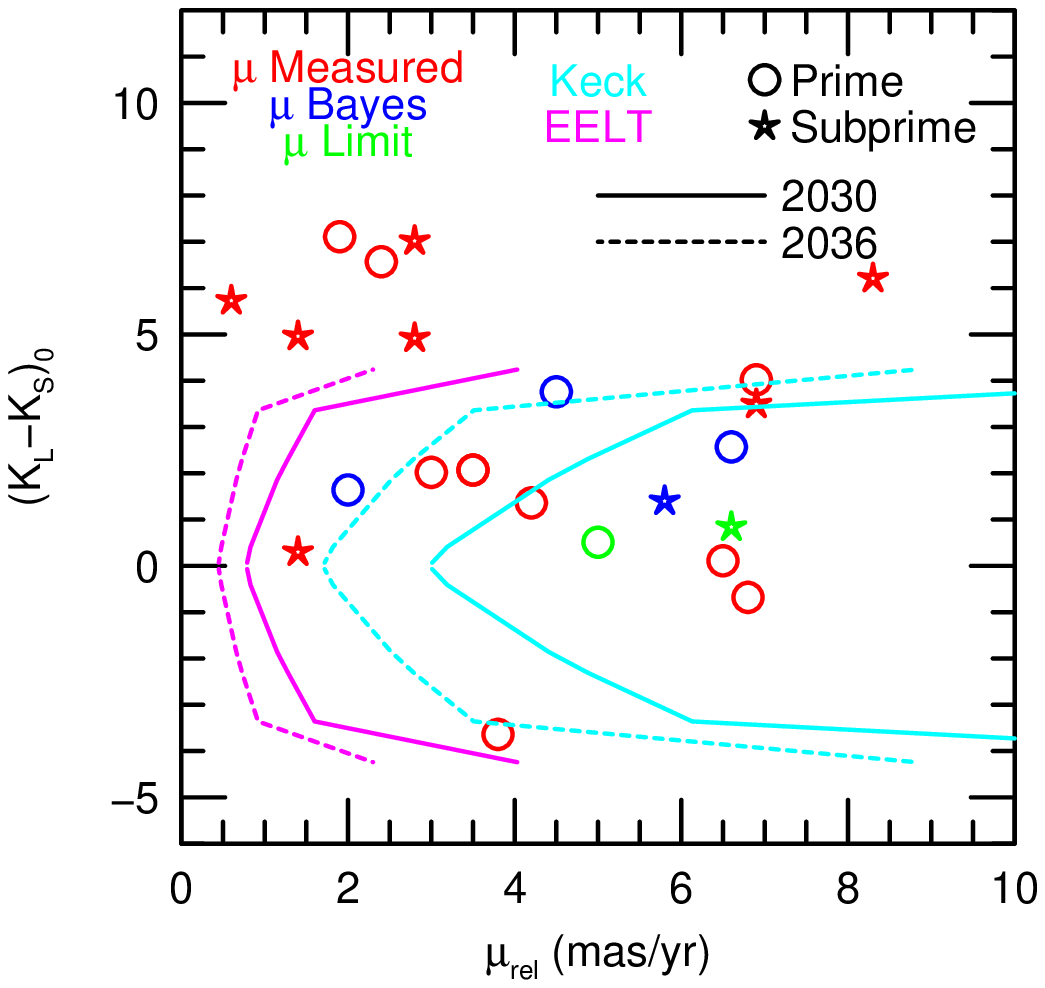}
\caption{Expected lens-source contrast ratio (in $\Delta K$
  magnitudes) versus lens-source relative proper motion $\mu_\rel$
  for all known prime (circles) and subprime (stars) 2022 KMTNet
  AnomalyFinder planets.  Measured (red), Bayesian (blue), and
  lower-limit (green) $\mu_\rel$ are indicated by color.  The
  detection ``envelope'' (derived in Figure~\ref{fig:res}) is shown by
  solid curves for 2030 observation from Keck (cyan) and EELT
  (magenta).  The dashed curves are shown for 2036 observations, but
  these also illustrate the sensitivity to a similar set of 2016 events
  observed in 2030.  }
\label{fig:muk}
\end{figure}

\begin{figure}
\plotone{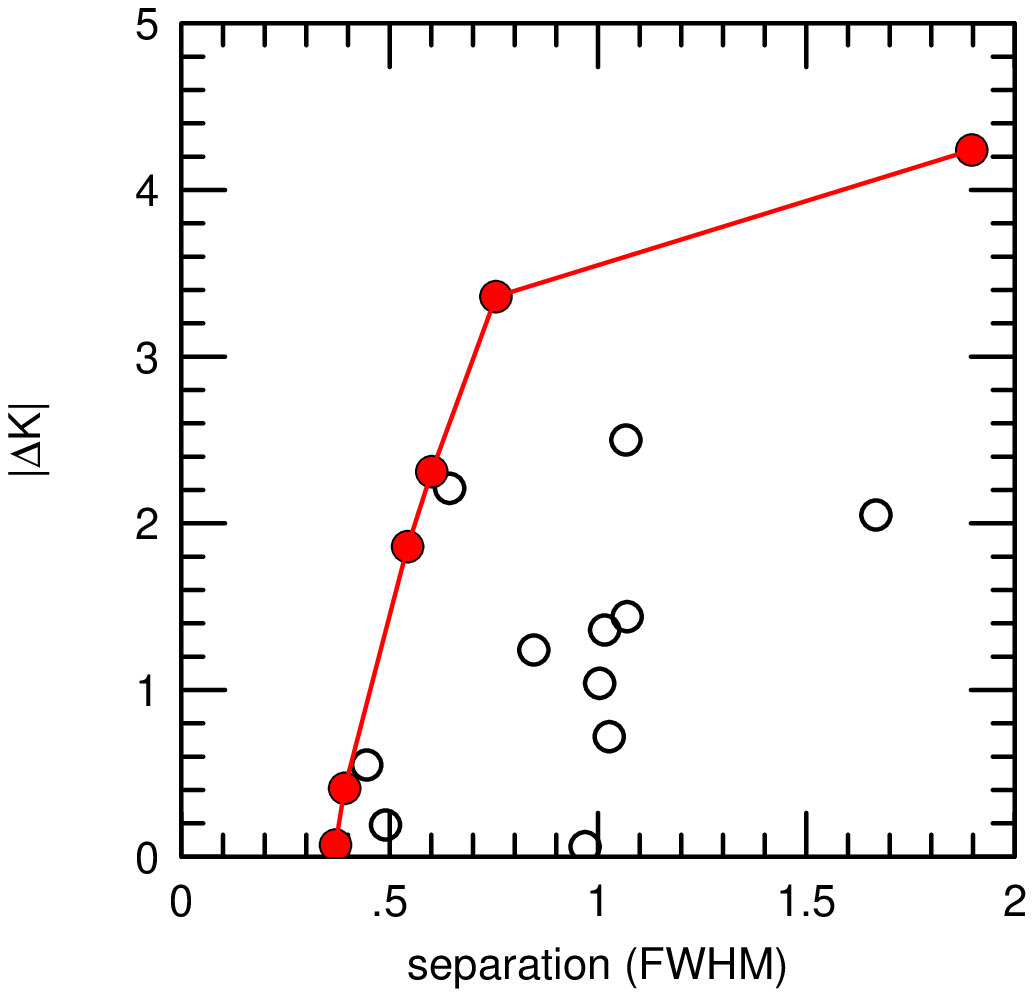}
\caption{Lens-source contrast ratio (in $K$ magnitudes) versus
  lens-source angular separation (in FWHM) for 17 host-mass
  measurements based on Keck AO observations \citep{ob05169bat}, with
  tabulated FWHM, by the
  Beaulieu-Bennett group.  The 6 red circles are identified as the ``outer
  envelope'' of this distribution, i.e., the red line is approximately
  the boundary between events that are accessible (below) or
  inaccessible (above) to such mass measurements.}
\label{fig:res}
\end{figure}

\end{document}